\documentclass[11pt,thmsb]{article}

\usepackage[longnamesfirst]{natbib}

\usepackage{booktabs}
\usepackage[latin9]{inputenc}
\usepackage[a4paper]{geometry}
\usepackage{xcolor}
\usepackage{units}
\usepackage{amsmath}
\allowdisplaybreaks
\usepackage{amsthm}
\usepackage{amssymb}
\usepackage{graphicx}
\usepackage{setspace}
\usepackage[pdfusetitle,
 bookmarks=true,bookmarksnumbered=false,bookmarksopen=false,
 breaklinks=false,pdfborder={0 0 0},pdfborderstyle={},backref=false,colorlinks=true]
 {hyperref}
\hypersetup{citecolor=blue!80!black, linkcolor=blue!80!black, urlcolor=blue!80!black}

\makeatletter
\theoremstyle{plain}
\newtheorem{thm}{\protect\theoremname}
\theoremstyle{remark}

\theoremstyle{plain}
\newtheorem{assumption}{\protect\assumptionname}
\theoremstyle{plain}

\theoremstyle{plain}
\newtheorem{lem}{\protect\lemmaname}
\theoremstyle{definition}
\newtheorem{defn}{\protect\definitionname}

\newtheorem{innercustomass}{Assumption}
\newenvironment{assumptionprime}[1]
  {\renewcommand\theinnercustomass{#1}\innercustomass}
  {\endinnercustomass}

\makeatother

\providecommand{\assumptionname}{Assumption}
\providecommand{\definitionname}{Definition}
\providecommand{\lemmaname}{Lemma}
\providecommand{\propositionname}{Proposition}
\providecommand{\remarkname}{Remark}
\providecommand{\theoremname}{Theorem}
\def \indt{\mathbin{\vbox{\baselineskip=0pt\lineskip=0pt
  \moveright2.5pt\hbox{$\|$}
  \hrule height 0.2pt width 10pt}}}

\begin{document}
\title{Specification Tests for Binary Response Panel Models\thanks{This work has benefited from comments from participants at the Aarhus Workshop in Econometrics IX and 2026 CEME Conference for Young Econometricians held at Brown University.  We thank Mengyuan Jiang and Tim Wei for excellent research assistance. Assistance from AI was used for coding and proofreading. Any errors are the responsibility of the authors.}}\author{Xinyue Bei \\
University of Texas at Austin\thanks{Address: The University of Texas at Austin, Department of Economics, 2225 Speedway, Austin, TX 78712. Email: xinyue.bei@austin.utexas.edu.}
\and Andrew Chesher \\
UCL and CeMMAP\thanks{%
Address: Department of Economics, University College
London, Gower Street, London WC1E 6BT, United Kingdom. Email:
andrew.chesher@ucl.ac.uk.} \and Adam M. Rosen \\
Duke University and CeMMAP\thanks{%
Address: Adam Rosen, Department of Economics, Duke University, 213 Social
Sciences Box 90097, Durham, NC 27708; Email: adam.rosen@duke.edu.}}
\maketitle
\begin{abstract}
This paper presents new specification tests for a class of binary response panel data models that allow for arbitrary dependence between fixed effects and observable covariates, including both the much-used linear probability (LP) model and the classical fixed effect logit (FEL) model. Exhaustive collections of the panel models' observable implications are shown to take the form of conditional moment inequalities derived from the support function of the convex hull of model-implied probabilities. The specification tests are based on a test statistic that aggregates violations of empirical versions of these implications evaluated at a point estimator for model parameters that is consistent under the null hypothesis of correct model specification. Use of the point estimator avoids a common requirement of moment inequality tests to evaluate test statistics over a set of parameter values, thereby easing implementation. Bootstrap critical values are developed using a procedure that overcomes a potential lack of differentiability of the models' moment inequality implications in order to justify use of the point estimator. The proposed test is shown to control size asymptotically and to be consistent against fixed alternatives. Performance of the tests is demonstrated in numerical simulations.
\end{abstract}

\section{Introduction}
Empirical studies that use panel data often feature binary outcome variables. The most commonly-used approach in applied research in economics is to use a linear probability (LP) model with additive fixed effects.\footnote{\citet{Davezies/DHaultfoeuille/Laage:24} report that among the 26 papers published in ``top-five'' general interest economics journals that conduct estimation of models with binary outcomes and fixed effects in the year 2022, 24 of them use \emph{only} the linear probability model to do so.} This enables consistent estimation of slope coefficients $\theta$ using linear regression after removing the fixed effects either by de-meaning or using first differences.

An alternative approach is to use the fixed effects logit (FEL) estimator introduced in \citet{rasch1960probabilistic, rasch1961general} and further studied in \citet{andersen1970asymptotic} and \citet{Chamberlain:1980}. This estimator is a conditional maximum likelihood estimator derived from a threshold-crossing model of binary response in which idiosyncratic unobservable heterogeneity is logistically distributed. Under mild conditions the estimator is consistent for the slope coefficients $\theta$ in the threshold-crossing representation.

This paper provides novel specification tests for a class of binary response panel models that can be used to test both of these focal models. The models feature two types of unobservable heterogeneity.  The first type of unobservable heterogeneity is a ``fixed effect'' specific to the observational unit and invariant across observations in the panel dimension $t$. In many applications $t$ denotes time but it can be something else such as a group or family. The second type of unobservable heterogeneity is idiosyncratic heterogeneity restricted to be independent of both the fixed effect and observable covariates. The analysis is for short panels with a small number of observations in the panel dimension, as is commonly encountered in microeconomic applications.

The LP and FEL models enable consistent estimators for $\theta$ that converge at parametric rates under mild conditions. This is a very special and appealing property. For the LP model, it is achieved by removing the fixed effects by either differencing or demeaning observations. In the FEL model, it is achieved by conditioning on the sum of outcomes of the observational units. \cite{chamberlain2010binary} shows that in a broad class of binary threshold crossing panel models in which components of idiosyncratic unobservable heterogeneity have a strictly increasing distribution function on the real line, the FEL model is in fact the only one for which a consistent estimator at the standard parametric rate is possible.\footnote{The LP model can be written as a threshold-crossing model for binary response, as will be shown, but the distribution of unobservable heterogeneity in this model is not strictly increasing on $\mathbb{R}$.}

This paper appears to be the first to provide specification tests for these fixed effect binary response panel models. The paper thus complements the prior literature on binary response panel models, which so far has focused primarily on identification and estimation. As in other nonlinear panel models with fixed effects, point identification is not easily obtained, as noted in \cite{Arellano/Bonhomme:11}. Restrictions of the random effects variety, e.g. those of the random effects probit model of \cite{Heckman/Willis:76} or the correlated random effects probit considered in \cite{Chamberlain:1980}, can deliver identification. In many applications however the required additional restrictions on the joint distribution of the observational-unit-specific unobservable and covariates may be unwarranted. The tests in this paper focus solely on fixed effects models that do not impose such restrictions.

The ability to test the class of LP and FEL model specifications developed in this paper is important because the relative ease of use of these binary response panel models does not guarantee that they provide a serviceable approximation to how data are generated or to meaningful objects of interest such as marginal effects.

The paper proceeds as follows. The remainder of the introduction further describes the relation of the analysis herein to the prior literature. Section \ref{sec:Model} sets out the class of fixed effect binary response panel models on which the paper focuses and provides  exhaustive characterizations of their observable implications. The LP and FEL models are set out as leading cases to which the analysis applies. These characterizations comprise collections of conditional moment inequalities that make use of the support function of the convex hull of model-implied probabilities. The conditional moment inequalities evaluated at a first-stage point estimator then serve as a basis for the newly-proposed specification tests. Section \ref{sec:test} describes the main ideas and implementation of the proposed test procedures. They use a test statistic that estimates the degree to which the conditional moment inequalities are violated and a critical value based on a bootstrap version of the test statistic that accounts for potential lack of differentiability in values of $\theta$ near the first stage point estimator.  Section \ref{sec:Theoretical-Results} sets out formal restrictions under which the tests are shown to control size and to be consistent against all fixed alternatives. Section \ref{simulation} provides Monte Carlo simulations that demonstrate the finite sample performance of the proposed testing procedure. For the FEL specification tests a comparison is made to the use of an information matrix test based on the conditional maximum likelihood estimator. Section \ref{conclusion} concludes.

\subsection{Related Literature}

This paper relates to two different strands of the literature, specifically papers that study fixed effect panel models for binary outcomes and those that provide specification tests for econometric models using moment inequalities. 

While there appear to be no previous papers that focus on specification tests for binary response panel models with fixed effects, several papers study identification and estimation for such models. Further to the classical results for the static FEL model of \citet{rasch1960probabilistic, rasch1961general}, \citet{andersen1970asymptotic}, and \citet{Chamberlain:1980}, papers that study identification and estimation using the logistic distributional restriction on idiosyncratic heterogeneity in more general discrete response panel data models include \citet{honore2000panel},  \citet{Muris:17}, \citet{Kitazawa:22}, \citet{Honore/Weidner:25}, \citet{Honore/Muris/Weidner:25}, \citet{Dano:23}, \citet{Davezies/DHaultfoeuille/Laage:24}, and \citet{dobronyi_identification_2024}. 

A different approach, introduced in \cite{manski1987semiparametric}, does not specify the distribution of idiosyncratic  heterogeneity and instead restricts its conditional distribution  to be invariant in the panel dimension. Further conditions on the distribution of covariates are required to achieve point identification, and the estimator introduced in \cite{manski1987semiparametric} converges more slowly than the parametric rate, with a nonstandard limit distribution.\footnote{See also \cite{Zhu:25} for a recent contribution to the study of point identification in such models.} Several further papers use conditional stationarity restrictions in various generalizations of the static binary response model, such as models allowing dynamics or multinomial response, including \cite{Abrevaya:2000}, \cite{Chernozhukov/Fernandez-Val/Hahn/Newey:09}, \cite{Shi/Song/Shum:18}, \cite{khan2021inference}, \cite{khan2023identification},  \citet{Pakes/Porter:24},  \citet{mbakop2023identification}, \cite{Pakes/Porter/Shepard/Calder-Wang:25}, \cite{Gao/Wang:24}, and \cite{Gao/Li:20}. Use of this restriction beyond the static binary case often results in partial identification.

The binary response models studied in \citet{aristodemou2021semiparametric} and in Section 5 of \citet{Chesher/Rosen/Zhang:24} require neither the logistic nor conditional stationarity restrictions on idiosyncratic heterogeneity. These models also typically result in partial identification. Those papers, as well as \cite{Chesher/Rosen/Zhang:26}, focus on models in which the joint distribution of fixed effects and idiosyncratic heterogeneity is unrestricted. Some of the analysis in \cite{Chesher/Rosen/Zhang:26} characterizes identified sets using moment inequalities derived from application of the support function to the Aumann Expectation of set-valued mappings of model variables, an approach first applied to incomplete models in \cite{Beresteanu/Molchanov/Molinari:09}. The support function plays an important role here too, but its use differs because the present models restrict $(C,X)$ and $V$ to be independent, a restriction not considered in those papers. The relationship between these different uses of the support function is discussed further following Theorem \ref{thm:IDset}.

The specification tests proposed here apply to models that invoke a known distributional restriction for unobservable heterogeneity, such as the logistic distributional restriction. They do not apply to models that employ conditional stationarity, although such restrictions may be testable. Of the aforementioned papers using logistic distributional restrictions, \citet{dobronyi_identification_2024} is the most closely related. Unlike this paper, \citet{dobronyi_identification_2024} focuses on identification analysis, and provides estimation and inference methods for point or partially identified parameters in the class of panel logit models it covers. That paper further notes (but does not implement) in Remark 4.5 the possibility of using its proposed inference method to perform a by-product specification test that rejects the hypothesis that the model is correctly specified at level $\alpha$ if a $1-\alpha$ confidence set for model parameters is empty. This brings us to the second strand of related literature on testing moment inequalities. 

Until \cite{Bugni/Canay/Shi:15}  specification tests for models whose implications comprise moment inequality characterizations of identified sets were generally by-product tests. As that paper showed, such tests, while valid, typically are  under-sized and can exhibit low power relative to tests designed specifically for specification testing rather than parameter inference.\footnote{As discussed in \cite{Bugni/Canay/Shi:15}, the conservative nature of by-product tests was also pointed out in \cite{Andrews/Guggenberger:09} and \cite{Andrews/Soares:10}.} \cite{Bugni/Canay/Shi:15} provides alternative, more powerful, approaches for performing specification tests based on a finite number of moment inequalities, but these tests are not generally sufficient for the testing problem in this paper because, as established in Theorem \ref{thm:IDset}, the observable implications of the panel models studied here generally comprise an infinite collection of conditional moment inequalities.\footnote{Even in the case in which conditioning variables are discrete, the characterization comprises infinitely many moment inequalities, for which the test of \cite{Bugni/Canay/Shi:15} is not directly applicable.} \citet{Marcoux/Russell/Wan:24} develop a  specification test for models whose observable implications comprise a \emph{continuum} of \emph{conditional} moment inequalities where the conditioning variables may be continuously distributed, and is therefore applicable using the characterization of Theorem \ref{thm:IDset}. That test is carried out by converting the collection of conditional moment inequalities to an infinity of unconditional restrictions using appropriate classes of instrument functions as in \citet{Andrews/Shi:13, Andrews/Shi:17} for the sake of conducting inference on parameter vector $\theta$, for the related but different problem of specification testing.

The two examples of binary panel models studied in this paper, the FEL and LP models, enable consistent point estimation of model parameters. This paper thus proposes novel specification tests that leverage this feature, by employing a test statistic that is a function of a first stage estimator that is consistent for model parameters under the null hypothesis. The procedure in \citet{Marcoux/Russell/Wan:24} instead minimizes over all possible values of model parameters, and can be applied to binary panel models that meet the conditions of Theorem \ref{thm:IDset} other than the focal FEL and LP models, in which no consistent first stage point estimator is available. The test statistic used here, like that of \citet{Marcoux/Russell/Wan:24}, is similar to one studied by \citet{Andrews/Shi:13, Andrews/Shi:17} for the sake of constructing parameter confidence sets, but differs in its use of a first-stage point estimator. This eases implementation, as it by-passes the need to minimize across all parameter values, but it requires additional theoretical developments because the objective function need not be smooth in a neighborhood of the probability limit of the first-stage estimator. 
\section{Model Specification and Implications\label{sec:Model}}

\subsection{Model Specification\label{subsec: model specification}}

The analysis here considers binary response panel models with $t=1,...,T$ denoting the panel index such that each observational unit's outcome $Y_t$ is determined by
\begin{equation}\label{threshold crossing specification}
    Y_t = 1\left[X_t \theta + C - V_t \geq 0 \right]\text{,}
\end{equation}
where $T \times 1$ outcome vector $Y\equiv(Y_1,...,Y_T)'$ and $T \times K$ covariate matrix $X\equiv(X_1',...,X_T')'$ are observable and variables $C$ and $V\equiv(V_1,...,V_T)'$ are not observable. The sampling process is presumed to point identify the joint distribution of $(Y,X)$, as occurs for example under random sampling across observational units. Subscripts $i$ for observational units are suppressed for ease of notation.

As stated below, the model combines \eqref{threshold crossing specification} with stochastic restrictions that cover the class of specifications that are the focus of the paper.


\noindent\textbf{Model BP} (Binary Panel Model). For some $\theta$ in parameter space $\Theta \subseteq \mathbb{R}^K$ equation \eqref{threshold crossing specification} holds for each $t = 1,...,T$, with $F_{YX}$ point identified, and unobservable variables $V_1,...,V_T$ independently and identically distributed with known CDF $F_V(\cdot):\mathbb{R}\rightarrow\mathbb{R}$. Variables $V \equiv (V_1,...,V_T)$ and $(C,X)$ are stochastically independent. $\square$

Model BP nests both the LP and FEL models that are the primary focus of this paper, as shall be demonstrated. The restriction also nests additional specifications, such as one in which $V_t$ are restricted to be standard normal and mutually independent.

Importantly, Model BP is silent regarding the joint distribution of $C$ and $X$, so that the models are of the fixed effect variety. Generalizations of the proposed test to models that incorporate dynamics and/or discrete outcomes beyond the binary case are conceptually straightforward but notationally cumbersome. These are therefore provided in Appendix \ref{Generalization}.

\subsection{Observable Implications\label{subsec: implications}}

Let $\mathcal{X}$ denote the support of $X$ and $\mathcal{Y}\equiv \{0,1\}^T = \left\{y^0,y^1,...,y^J \right\}$ denote the support of $Y$ enumerated from $0$ through $J$. For any $y \in \mathcal{Y}$ and any $q \in \mathbb{R}^T$ let
\begin{equation}\label{pi_def}
\pi(y,q;F_V)\equiv \prod_{t=1}^{T}\left(1-F_{V}\left(q_{t}\right)\right)^{1-y_{t}}F_{V}\left(q_{t}\right)^{y_{t}}
\end{equation}
denote the probability that $Y=y$ conditional on $(X,C)=(x,c)$ for any $(x,c)$ pair satisfying $q_t = x_t\theta +c$ for all $t$. Elements of vector $q$ are to be interpreted as possible values of the linear indexes $(x_1 \theta + c,...,x_T \theta + c)$. It follows that
\begin{equation}
P\left(\left.Y=y\right|X=x\right)=\int\pi(y,x\theta+c ;F_V)dF_{C|X}(c|x)\label{eq:model_implied_probabilities_given_x}
\end{equation}
for all $y \in \mathcal{Y}$ and all $x \in \mathcal{X}$,\footnote{Statements said to hold for all $x \in \mathcal{X}$ throughout are to be understood to hold for almost every $x \in \mathcal{X}$ with respect to the distribution of $X$.} where $x\theta+ c$ denotes the $T$ vector with $t$-th component $x_t \theta + c$. 

The probabilities $P\left(Y=y|X=x \right)$ are identified. In order for $\theta$ to generate these probabilities, there must exist conditional distributions $F_{C|X}$ for the unobservable individual effects $C$ given $X$ such that \eqref{eq:model_implied_probabilities_given_x} holds for all possible $y$ and $x$. To leverage this observation let
\begin{equation}\label{pi vector definition}
    \pi\left(q;F_V \right) \equiv \left(\pi(y^1,q;F_V),...,\pi(y^J,q;F_V) \right)'
\end{equation}
denote the vector of model implied probabilities $\pi(y,q;F_V)$ conditional on $X\theta + C   =q $ for each $y\in\left\{y^1,...,y^J \right\}$.\footnote{The probability $\pi(y^0,q;F_V)$ does not appear in \eqref{pi vector definition} because it is uniquely determined from the other probabilities by the law of total probability, and is therefore redundant.} Let
\begin{equation}\label{observed probabilities}
    p(x) \equiv \left( P(Y=y^1|X=x),...,P(Y=y^J|X=x)\right)'
\end{equation}
denote the identified conditional probabilities of $y^1,...,y^J$ conditional on $X=x$.

The identified set for $\theta$ is by definition the set of $\theta$ for which there exist conditional distributions $F_{C|X}$ that solve \eqref{eq:model_implied_probabilities_given_x}:

\begin{equation}\label{ID set definition}
\Theta_{I} \equiv \left\{ \theta\in\Theta:\forall x\in\mathcal{X},\exists F_{C|X}(\cdot|x)\in\mathcal{F}_{C}\text{ s.t. }p(x)=\int_{\overline{\mathbb{R}}}\pi\left(x\theta+c  ;F_V\right)\text{d}F_{C|X}(c|x) \right\}\text{,}
\end{equation}
where $\mathcal{F}_C$ denotes the collection of all distribution functions on the extended real line $\overline{\mathbb{R}}$.\footnote{The same logic applies with multivariate fixed effects with $\mathcal{F}_C$ defined accordingly. See Appendix \ref{subsec:gen multi} for an example.}
The model is refuted if there is no $\theta \in \Theta$ for which such conditional distributions $F_{C|X}$ exist, equivalently if $\Theta_I$ is empty. A brute force search for such distributions across all elements of $ \Theta$ is however infeasible. 

Theorem \ref{thm:IDset} casts this existence problem in a simpler but equivalent form which is amenable to testing using two key insights. The first insight is that for any $\theta$ the existence of $F_{C|X}(\cdot|x)$ that solves \eqref{eq:model_implied_probabilities_given_x} for all $y \in \mathcal{Y}$ implies that the identified conditional probabilities $p(x)$ lie in the closure of the convex hull of the model implied probabilities $\pi(q;F_V)$ for each $x$. This is proven in Appendix \ref{Sec:proofModel} using convex analysis and, in particular, Carath\'{e}odory's Theorem.\footnote{\citet{rockafellar_convex_2015} Theorem
17.1.} The second insight is that this characterization can be cast as a collection of moment inequalities using the support function of this convex hull.

To present this result formally, it is helpful to define some further notation, as follows.
\begin{equation}\label{Pi set definition}
\Pi(x;\theta)\equiv \text{conv}\left(\left\{ \pi(x\theta+c  ;F_V):c\in\overline{\mathbb{R}}\right\} \right),
\end{equation}
where $\text{conv}(S)$ is the convex hull of set $S$ and 
\begin{equation*}
\pi\left(x\theta-\infty  ;F_V\right)\equiv \lim_{c\rightarrow-\infty}\pi(x\theta+c  ;F_V),\quad \;\pi\left(x\theta+\infty ;F_V\right) \equiv \lim_{c\rightarrow+\infty}\pi\left(x\theta+c  ;F_V\right).
\end{equation*}
 Let $W \equiv (X,Y)$ and 
\begin{equation}
\label{MI function}
m_{I}(W,u;\theta)\equiv u^{\prime}\left(\mathbf{1}[Y=y^{1}],...,\mathbf{1}[Y=y^{J}]\right)^{\prime}-s(u,X;\theta)
\end{equation}
where $s(u,x;\theta)$ is the support function of $\overline{\Pi}(x;\theta)$,
the closure of $\Pi(x;\theta)$,
\begin{equation}
s(u,x;\theta)\equiv \sup_{\pi\in\overline{\Pi}(x;\theta)}u^{\prime}\pi=\sup_{c\in\overline{\mathbb{R}}}u^{\prime}\pi(x\theta+c  )=\sup_{c\in\mathbb{R}}u^{\prime}\pi(x\theta+c  ).\label{eq:supp}
\end{equation}
The middle equality of (\ref{eq:supp}) follows because the support function
of a set is equal to the support function of its closed convex hull.\footnote{See e.g. \citet{hiriart-urruty_fundamentals_2004} page
123.} The final equality follows from the continuity of $\pi(x\theta+c  )$
at $c=\pm\infty$. There is the following result.

\begin{thm}
\label{thm:IDset}Under Model BP, $\tilde\Theta_I$ comprises valid bounds on $\theta$. That is $\Theta_I \subseteq \tilde{\Theta}_I$ where
\begin{equation}\label{eq:Theta_I}
	\tilde{\Theta}_{I} \equiv \bigl\{ \theta\in\Theta:   E\left[ m_I(W,u;\theta)|X=x \right]\leq0,\;\forall u\in \mathbb{R}^J, \lVert u\rVert =1,\text{ } \forall x\in\mathcal{X}\bigr\}\text{.}
\end{equation}
Moreover, if $F_V(\cdot)$ is continuous, then $\Theta_I = \tilde{\Theta}_I$ so that $\tilde{\Theta}_I$ is sharp.
\end{thm}

Models commonly restrict $F_V(\cdot)$ to be continuous, as is the case in both the fixed effect logit and linear probability models.  Theorem \ref{thm:IDset} then characterizes the (sharp) identified set for $\theta$ and
\begin{equation}\label{ineq:obs implications}
	\sup_{u: \lVert u\rVert =1} E\left[ m_I(W,u;\theta)|X=x \right]\leq0,\;\text{ a.s. }P_X 
\end{equation}
comprises all observable implications of the model.

Theorem \ref{thm:IDset} uses the support function to provide conditional moment inequalities that characterize when there exist conditional distributions $F_{C|X}$ such that the identified conditional probabilities $p(x)$ are compatible with the model-implied probabilities $\pi(x\theta + c;F_V)$. This differs from application of the support function for moment inequality characterizations in \cite{Beresteanu/Molchanov/Molinari:09} because $\Pi(x;\theta)$ is not a set-valued expectation of model predictions but rather the set of feasible values of the mean of $\pi(X\theta + C;F_V)$ conditional on $X=x$. It also differs from use of the support function in \cite{Chesher/Rosen/Zhang:26} which provides sharp characterizations \textit{via} projection when no restrictions are placed on the joint distribution of $C$ and $(X,V)$. The construction here preserves the full implications of the restriction of independence of $C$ and $V$ conditional on $X$.\footnote{The derivation here also does not require tools from random set theory. The set $\Pi(x;\theta)$ can however be obtained as the Aumann Expectation of the random set $\mathcal{R}_\theta \equiv \left\{\pi(X\theta +C;F_V ): \mathrm{Supp}(C) = \overline{\mathbb{R}} \right\}$ conditional on $X=x$. The support function inequalities of Theorem \ref{thm:IDset} are then equivalent to $p(x)$ belonging to the conditional Aumann Expectation of $\mathcal{R}_\theta$ a.e. $X$.}

Asymptotically valid confidence sets for $\theta$ based on the implications \eqref{ineq:obs implications} of Theorem \ref{thm:IDset} can be constructed using any one of many available methods for parameters that satisfy a continuum of conditional moment inequalities, such as those developed in \cite{Andrews/Shi:17}, \cite{Chernozhukov/Chetverikov/Kato:19}, and \cite{Bai/Santos/Shaikh:22}, see also \cite{Shi:25} for a recent survey. If $X$ is discretely distributed, or if the researcher is content to base inference on a finite subset of the implications of \eqref{ineq:obs implications} many further methods are applicable, see e.g. those covered in the survey \cite{Canay/Illanes/Velez:26}.

This paper focuses on specification tests for binary panel models, and specifically on tests that reject the model specification with probability approaching one in large samples if there is no $\theta \in \Theta$ that satisfies all observable implications \eqref{ineq:obs implications}. Confidence sets for $\theta$ can be used to perform by-product specification tests that reject the null hypothesis of correct model specification at significance level $\alpha$ if the $1-\alpha$ confidence set is empty, but such tests routinely have lower power than specification-directed tests targeted specifically toward detecting whether
\begin{equation*}
    \inf_{\theta \in \Theta} \sup_{x \in \mathcal{X}} \sup_{u: \lVert u\rVert =1} E\left[ m_I(W,u;\theta)|X=x \right]\leq 0 \text{.}
\end{equation*}
\cite{Bugni/Canay/Shi:15} formally establish this point in specification tests for models whose implications comprise a finite number of moment inequalities.

The implications \eqref{ineq:obs implications} of Model BP comprise a continuum of conditional moment inequalities.  The rationale of \cite{Bugni/Canay/Shi:15} for tests targeted specifically to detect model misspecification to have favorable power relative to by-product tests applies equally well here.  \citet{Marcoux/Russell/Wan:24} provide a test for a continuum of conditional moment inequalities that can also be applied in the present setting to test model specification under Model BP for any $F_V$. That procedure involves sample splitting and  a multiple testing procedure, but is applicable regardless of whether $\theta$ is point-identified. In this paper, a different test is proposed that leverages a first-step point estimator for $\theta$, as is available under the FEL and LP model specifications. This eases computation considerably, and it requires neither sample splitting nor minimization of the test statistic over values in the identified set.
 
 

\subsection{Fixed Effect Logit Model}

The FEL model combines structural equation \eqref{threshold crossing specification} with the logistic distributional restriction.

\noindent\textbf{Model BP-FEL} (Fixed Effect Logit): \textit{Model BP holds with $F_V:\mathbb{R}\rightarrow \mathbb{R}$ as follows:}
\begin{equation*}
    F_V(r) \equiv \frac{\exp(r)}{1+\exp(r)}\text{.}
\end{equation*}
\begin{flushright}
$\square$
\end{flushright}
Under Model BP-FEL $\theta$ is point identified under a mild rank condition, and can be consistently estimated by the conditional maximum likelihood estimator (CMLE), as now described. The CMLE exploits the fact
that, under Model BP-FEL,
\begin{equation}
S \equiv \sum_{t=1}^T Y_t	
\end{equation}
is a sufficient statistic for the fixed effect $C$. This means that for any $y \in  \{0,1\}^T$, the probability that $Y=y$ conditional on $(C,X,S)$ does not depend on $C$. The conditional log-likelihood, which consequently also does not depend on $C$, is
\begin{equation}\label{FEL CMLE}
	\widehat{\mathcal{L}}(\theta) = \sum_{i=1}^{n}\log P_{\theta}\left(Y_{i}\mid X_{i},S_{i}\right)
\end{equation}
where 
\begin{align*}
\log P_{\theta}\left(Y_{i}\mid X_{i},S_{i}\right) & =\sum_{t=1}^{T}Y_{it}X_{it}\theta-\log\left(\sum_{d\in\mathcal{B}(S_{i})}\exp\left(\sum_{t=1}^{T}d_{t}X_{it}\theta\right)\right)\text{,}\\
\mathcal{B}(s) & =\left\{ d\in\{0,1\}^{T}:\sum_{t=1}^{T}d_t=s\right\} .
\end{align*}
Thus $\hat{\theta}$
solves the first order condition 
\[
\frac{1}{n}\sum_{i=1}^{n}m_E(W_{i};\theta)=0
\]
 where 
\begin{equation}\label{Moment equations FEL}
m_E(W;\theta)=\sum_{t=1}^{T}Y_{t}X^\prime_{t}-\frac{\sum_{d\in\mathcal{B}(S)}\left(\sum_{t=1}^{T}d_{t}X^\prime_{t}\right)\exp\left(\sum_{t=1}^{T}d_{t}X_{t}\theta\right)}{\sum_{d\in\mathcal{B}(S)}\exp\left(\sum_{t=1}^{T}d_{t}X_{t}\theta\right)}.
\end{equation}

\subsection{Linear Probability Model}

The linear probability model is obtained by setting $F_V(\cdot)$ to the uniform CDF as follows.

\noindent\textbf{Model BP-LP} (Linear Probability): \textit{Model BP holds with $F_V:\mathbb{R}\rightarrow \mathbb{R}$ as follows:}
\begin{equation*}
   F_V(r) \equiv \max \left\{0,\min \{r,1\} \right\}\text{.}
\end{equation*}
\begin{flushright}
$\square$
\end{flushright}
Model BP-LP implies that
\begin{equation*}
    E\left[Y_t|X,C \right] = P\left[Y_t = 1 |X,C \right] = \max \left\{0,\min \{X_t \theta + C,1\} \right\} \text{.}
\end{equation*}
If for all $t$ the support of $X_t\theta + C$ is a subset of $[0,1]$ then the min and max operators do not bind so that
\[
E\left[Y_{t}-Y_{t-1}|X,C\right]=F_{V}( X_{t}\theta+C)-F_{V}(X_{t-1}\theta+C)= (X_{t}-X_{t-1})\theta\text{.}
\]
This yields the moment conditions
\begin{equation}
E\left[Y_{t}-Y_{t-1}-(X_{t}-X_{t-1})\theta|X\right]=0,\;t=2,...,T\text{,}\label{eq:m_theta=LP_first_differences}
\end{equation}
as well as
\begin{equation}
E\left[Y_{t}-\frac{1}{T}\sum_{s=1}^T Y_s-\left(X_{t}-\frac{1}{T}\sum_{s=1}^T X_s\right)\theta|X\right]=0,\;t=2,...,T\text{.}\label{eq:m_theta=LP_within_estimator}
\end{equation}
Under mild conditions, these moment conditions point identify $\theta$ and yield consistent estimation of $\theta$ by linear regression using either  first-differenced or demeaned variables.

The condition that the support of $X_t \theta +C $ belongs to the unit interval for each $t$, as is needed to justify the moment conditions \eqref{eq:m_theta=LP_first_differences} and \eqref{eq:m_theta=LP_within_estimator}, is equivalently represented as
\begin{equation}\label{support limitation on C in LP}
 C \in \left[\max_{t} \left(-X_t \theta\right),\min_{t} \left(1-X_t \theta\right)\right]\text{ almost surely.}
\end{equation}
 This implication is almost never explicitly stated in applications, though it is pointed out as an unappealing requirement in Chapter 15.8 of \cite{Wooldridge:10}. Condition \eqref{support limitation on C in LP} makes plain that the conditions to justify the moment conditions \eqref{eq:m_theta=LP_first_differences} and \eqref{eq:m_theta=LP_within_estimator} impose a restriction on the joint distribution of $(X,C)$ that manifests through the structural specification of the LP model despite no further distributional restrictions placed on the joint distribution of $(X,C)$. Note that under Model BP-LP if \eqref{support limitation on C in LP} does not hold, the set $\tilde{\Theta}_I$ is the identified set, but $\theta$ is generally not point-identified. In this case, the proposed specification test can be interpreted as assessing whether the commonly used first-difference or within estimator lies inside the identified set.

\section{\label{sec:test}Specification Tests}
The goal is to test the null hypothesis that a particular Model BP holds for a specified $F_V$ against the alternative that it does not hold, that is
\begin{equation}\label{specification test}
H_0: \text{Model BP holds} \qquad \text{ against } \qquad H_1: \text{Model BP does not hold}
\end{equation}
where recall that Model BP asserts the existence of some $\theta$ satisfying the binary panel model restrictions. The tests constructed have rejection rule
\begin{equation}\label{test}
\phi_n \equiv 1\left\{T_n >c_{n,1-\alpha}^* \right\}
\end{equation}
and are designed such that if $H_0$ is true, then $\phi_n=1$ with probability no greater than $\alpha$ asymptotically, i.e. they ensure asymptotic size control. The key substantive components are then how to use the data to construct (1) the test statistic $T_n$ and (2) the critical value $c_{n,1-\alpha}^*$  to ensure the test achieves size control under the null while also having power against alternatives.

Section \ref{subsec:plug-in} describes construction of the test statistic $T_n$ using a first-stage estimator $\hat{\theta}$ as is available for testing the FEL and LP models. Section \ref{Section: FELTest} then describes the main ideas behind construction of the critical value for testing Model BP-FEL. To deal with a lack of smoothness in $\hat{\theta}$, a $\hat{\theta}$-dependent term in the representation of $T_n$ is replaced with a version that enables approximation of critical values via the bootstrap. Section \ref{Section: LP Test} presents a conceptually analogous approach for testing Model BP-LP, appropriately modified to handle the fact that in this case $F_V$ is not everywhere differentiable. Section \ref{sec: bootstrap procedure} then sets out the steps required for implementing these tests using bootstrap critical values and Section \ref{tuning} discusses the choice of tuning parameters.
 
\subsection{Plug-In Specification Tests\label{subsec:plug-in}}

By Theorem \ref{thm:IDset} the null hypothesis of correct specification of Model BP requires the existence of a parameter vector $\theta \in \Theta$ such that
\begin{equation}\label{ineq:obs implications conditional}
\sup_{x \in \mathcal{X}}\sup_{u: \lVert u\rVert =1} E\left[ m_I(W,u;\theta)|X=x \right]\leq0 \text{.}
\end{equation}
For any countable collection $\mathcal{G}$ of nonnegative instrument functions $g:\mathcal{X} \rightarrow \mathbb{R}$ the inequality \eqref{ineq:obs implications conditional} implies that
\begin{equation}\label{ineqs: instrument functions}
		\sup_{u:\lVert u\rVert =1}\sup_{g \in \mathcal{G}}E\left[ m_I(W,u;\theta)g(X) \right]\leq 0\text{.}
\end{equation}
If a sufficiently rich collection $\mathcal{G}$ is used, then  \eqref{ineq:obs implications conditional} and \eqref{ineqs: instrument functions} are equivalent. For example, if $X$ has finite support then $\mathcal{G}=\left\{ \boldsymbol{1}[X=x]:x\in\mathcal{X}\right\}$ can be used. 
If $X$ is continuous, then the class of hypercubes $\mathcal{G}=\mathcal{G}_{c-cube}$ defined in   \citet{Andrews/Shi:13,Andrews/Shi:17} on pages 621 and 279, respectively, is sufficient. 

In the two focal cases of interest here, namely the FEL and LP models, the model parameter is point-identified as the unique solution to
the equalities 
\[
E\left[m_E(W;\theta)\right]=0,
\]
for some known moment function $m_E:\mathcal{W}\times \Theta \rightarrow \mathbb{R}^d$, where $\mathcal{W}$ denotes the support of $W$. The model parameter is then consistently estimated by the generalized method of moments (GMM) estimator
$\hat{\theta}$ that solves 
\begin{equation}\label{GMM estimator}
\underset{\theta\in\Theta}{\min}\;\bar{m}_E(\theta)^{\prime}\hat{\Lambda}_{n}\bar{m}_E(\theta),\qquad \bar{m}_E(\theta)\equiv\frac{1}{n}\sum_{i=1}^{n}m_E(W_{i};\theta)\text{,}
\end{equation}
where $\hat{\Lambda}_{n}$ is a positive definite weight matrix. If the model is misspecified the moment equalities may not have a solution, and $\hat\theta$ then converges to the pseudo-true value that minimizes the population analogue of the criterion in \eqref{GMM estimator}. The probability limit, denoted $\theta_F$, is  defined in Assumption \ref{assu:m_theta} below and coincides with the model parameter when the model is correctly specified.

Test statistic $T_n$ is constructed by aggregating scaled violations of the moment inequalities \eqref{ineqs: instrument functions} evaluated at $\hat{\theta}$ as follows.
\begin{equation}
T_{n}\equiv\sup_{u\in\mathcal{U}}\int_{\mathcal{G}}\frac{\left[\sqrt{n}\bar{m}_{I}(u,g;\hat{\theta})\right]_{+}^{2}}{\tilde{\sigma}_{n}^{2}(u,g;\hat{\theta})}\text{d}Q(g)\label{eq:T_n}
\end{equation}
where $\mathcal{U}\equiv\{u\in\mathbb{R}^{J}:\lVert u\rVert=1\}$, $Q$ is a probability measure on $\mathcal{G}$ chosen by the researcher, for example the uniform distribution on $\mathcal{G}$ when $X$ has finite support or the measure of \citet{Andrews/Shi:13} on $\mathcal{G}_{c-cube}$, $\left[ \cdot \right]_{+} \equiv \max\{0,\cdot\}$,
\begin{align}
\bar{m}_{I}(u,g;\theta) & \equiv \frac{1}{n}\sum_{i=1}^{n}m_I(W_{i},u,g;\theta),\quad m_I(W_{i},u,g;\theta) \equiv m_I(W_{i},u;\theta)g(X_{i})\text{,}\label{MI definition}\\
\tilde{\sigma}_{n}^{2}(u,g;\theta) & \equiv \hat{\sigma}_{n}^{2}(u,g;\theta) + \varepsilon,\quad
\hat{\sigma}_{n}^{2}(u,g;\theta)  \equiv \frac{1}{n}\sum_{i=1}^{n} m_I(W_{i},u,g;\theta)^{2}-\bar{m}_{I}(u,g;\theta)^{2},\label{hat sigma2 definition}
\end{align}
and $\varepsilon>0$ is an arbitrarily small constant chosen by the researcher such as $\varepsilon = 10^{-3}$. If there are no violations of the sample moment inequalities $\bar{m}_{I}(u,g,\hat{\theta})$ in the numerator of \eqref{eq:T_n} then $T_n$ will be equal to zero. If some of the sample moment inequalities are violated, then $T_n$ will be positive. The question then is how large a value of the statistic is taken as sufficiently strong evidence to reject the model specification at the desired level.

The proposed tests reject the null hypothesis at no greater than user-chosen level $\alpha$, e.g. $\alpha = 0.05$, under the null hypothesis asymptotically if $T_n$ exceeds a critical value. The ideal critical value $c_{n,1-\alpha}$ is the $1-\alpha$ quantile of the finite sample distribution of $T_n$ under $H_0$. Since the value of $c_{n,1-\alpha}$ is unknown and the limit distribution of $T_n$ is difficult to characterize, a bootstrap approximation $c^{\ast}_{n,1-\alpha}$ is constructed in such a way as to ensure that a test that rejects when $T_n > c^{\ast}_{n,1-\alpha}$ controls size asymptotically.

To motivate this construction, it is helpful to decompose the term $\sqrt{n}\bar{m}_{I}(u,g;\hat{\theta})$ in the numerator of $T_n$ in \eqref{eq:T_n} as
\begin{equation}\label{asymptotic decomposition}
	\sqrt{n}\bar{m}_{I}(u,g;\hat{\theta}) = \nu_{I,n}(u,g) + \sqrt{n}E_{F}\bigl[m_I(W,u,g;\theta_F) \bigr] + A_n(u,g;\hat{\theta},\theta_F )\text{,}
\end{equation}
where
\begin{align}
	\nu_{I,n}(u,g)&\equiv \sqrt{n}\left(\bar{m}_{I}(u,g;\theta_{F})-E_{F}\left[m_I(W,u,g;\theta_{F})\right]\right),\\
	A_n(u,g;\hat{\theta},\theta_F ) &\equiv \sqrt{n}\left(\bar{m}_{I}(u,g;\hat{\theta})-\bar{m}_{I}(u,g;\theta_{F})\right)\text{.}\label{eq:An}
\end{align}
Here $\theta_F$ denotes the probability limit of $\hat\theta$, which minimizes the GMM criterion in \eqref{GMM estimator}. This is the population parameter such that $E\left[m_E(W;\theta_F) \right] = 0$ under the null hypothesis that the model is correctly specified, and otherwise it is the pseudo-true value. The analysis of \cite{Andrews/Shi:17} (AS17 hereafter) can be applied directly to the first two terms $\nu_{I,n}(u,g)$ and $\sqrt{n}E_{F}\bigl[m_I(W,u,g;\theta_F) \bigr]$ in \eqref{asymptotic decomposition}, where the first term is an asymptotically Gaussian process indexed by $u$ and $g$ and the second is a slackness term, also indexed by $u$ and $g$, which can be handled by generalized moment selection (GMS) as in AS17.

The last term $A_n(u,g;\hat{\theta},\theta_F )$ in \eqref{asymptotic decomposition} involving the first-step point estimator $\hat{\theta}$ does not appear in AS17 and requires care to handle appropriately. Specifically, the particular form of the support function, which involves maximization over $c \in \overline{\mathbb{R}}$, renders  $\bar{m}_{I}(u,g;\theta)$ only directionally differentiable in $\theta$. This complication is solved by replacing the problematic term $A_n(u,g;\hat{\theta},\theta_F )$ with the sufficiently smooth term $A_{n}^{\star}(u,g,\eta;\hat\theta,\theta_F)$  such that the quantiles of
\begin{equation}\label{bootstrap statistic}
T_n^{\star} \equiv \sup_{u\in\mathcal{U}}\int_{\mathcal{G}}\frac{\left[\nu_{I,n}(u,g) + \sqrt{n}E_{F}\bigl[m_I(W,u,g;\theta_F) \bigr] + A_n^{\star}(u,g,\eta;\hat{\theta},\theta_F )\right]_{+}^{2}}{\tilde{\sigma}_{n}^{2}(u,g;\hat{\theta})}\text{d}Q(g)
\end{equation}
are upper bounds on the quantiles of $T_n$ under $H_0$, enabling approximation \textit{via} the bootstrap. Here $\eta>0$ is a tuning parameter whose role is described in the constructions of $A_{n}^{\star}(u,g,\eta;\hat\theta,\theta_F)$ and the bootstrap procedure below. 

While the idea that underlies the construction of $A_n^{\star}(u,g,\eta;\hat{\theta},\theta_F )$ appearing in $T_n^{\star}$ is the same for testing both Model BP-FEL and Model BP-LP, the details differ due to the different properties of $F_V$ in the two cases. In sections \ref{Section: FELTest} and \ref{Section: LP Test} the specific construction for each case is provided in turn. Notation $c^{FEL\ast}_{n,1-\alpha}$ and $c^{LP\ast}_{n,1-\alpha}$ is used to denote the resulting bootstrap critical values used for $ c^{\ast}_{n,1-\alpha}$ for each case. Section \ref{tuning} provides details for implementing the proposed tests, which only differ in their specification of $F_V$ and their use of bootstrap critical value $c^{FEL\ast}_{n,1-\alpha}$ and $c^{LP\ast}_{n,1-\alpha}$  through the form of $A_n^{\star}(u,g,\eta;\hat{\theta},\theta_F )$. Section \ref{sec:Theoretical-Results} provides formal conditions that justify the procedure, and establishes that the tests control size asymptotically while remaining consistent against fixed alternatives.


\subsection{Construction of the Critical Value for Model BP-FEL}\label{Section: FELTest}
 
The construction of the critical value is motivated by the decomposition of  $\sqrt{n}\bar{m}_{I}(u,g;\hat{\theta})$ in \eqref{asymptotic decomposition} focusing on the last term $A_n(u,g;\hat{\theta},\theta_F )$, which can be expressed
\begin{equation}\label{An equivalence}
	A_n(u,g;\hat{\theta},\theta_F ) = - \frac{1}{\sqrt{n}}\sum_{i=1}^{n}g(X_{i}) \left(\sup_{c\in\mathbb{R}}u^{\prime}\pi(X_i\hat{\theta}+c  ) - \sup_{c\in\mathbb{R}}u^{\prime}\pi(X_i\theta_F+c  )\right)\text{.}
\end{equation}
Unfortunately a Taylor expansion of \eqref{An equivalence} around $\theta = \theta_F$ is infeasible because $\sup_{c\in\mathbb{R}}u^{\prime}\pi(x\theta+c )$
considered as a function of $\theta$ is not in general differentiable.

To progress, letting $d$ denote a representative value of $x\theta$, define $c(d,u):\mathbb{R}^{T}\times\mathcal{U}\rightarrow\overline{\mathbb{R}}$ to be for each $(d,u)$ any value of $c$ that solves 
\begin{equation}
u^{\prime}\pi\left(d+c(d,u)  \right)=\sup_{c\in\mathbb{R}}u^{\prime}\pi(d+c )\text{.}\label{eq:def=000020c*}
\end{equation}
There may be multiple $c$ that solve \eqref{eq:def=000020c*} but this will be handled accordingly and in this case any such solution can be used for $c(d,u)$ as they all produce the same value for \eqref{eq:def=000020c*}. Then
\begin{equation*}
u'\pi(x\hat{\theta}+c(x\hat{\theta},u)  ) \geq u'\pi(x\hat{\theta}+c(x \theta_F,u) )\text{,}
\end{equation*}
and consequently $A_n(u,g;\hat{\theta},\theta_F ) \leq \bar{A}_n(u,g;\hat{\theta},\theta_F )$, where
\begin{equation}\label{Def: ABarn}
\bar{A}_n(u,g;\hat{\theta},\theta_F ) \equiv \frac{1}{\sqrt{n}}\sum_{i=1}^{n}g(X_{i}) u^{\prime}\left(\pi(X_{i}\theta_{F}+c(X_{i}\theta_{F},u) )-\pi(X_{i}\hat{\theta}+c(X_{i}\theta_{F},u) )\right)
\end{equation}
is obtained by replacing $u'\pi(x\hat{\theta}+c(x\hat{\theta},u)  )$ in \eqref{An equivalence} with $u'\pi(x\hat{\theta}+c(x \theta_F,u)  )$. 

Suppose now that $F_V(\cdot)$ is sufficiently smooth, as will be formalized in Assumption \ref{assu:F_U} below, and as is the case under Model BP-FEL, such that $\bar{A}_n(u,g;\hat{\theta},\theta_F )$ admits the following asymptotically linear representation, obtained by expanding around $\theta_F$:
\begin{equation}\label{Abarn}
\bar{A}_n(u,g;\hat{\theta},\theta_F ) = \underbrace{\frac{1}{n}\sum_{i=1}^{n}g(X_{i})u^{\prime}\nabla\pi(X_{i}\theta_{F}+c(X_{i}\theta_F,u) )X_{i}}_{a_{n}(u,g,\theta_F)}\sqrt{n}(\theta_F-\hat{\theta})+o_{p}(1)\text{,}
\end{equation}
where $\nabla\pi(\cdot)$ is the $J \times T$ Jacobian of $\pi(\cdot)$. The term $\sqrt{n}(\theta_F-\hat{\theta})$ is asymptotically normal under standard conditions. Application of a law of large numbers to $a_{n}(u,g,\theta_F)$ and the continuous mapping theorem then delivers asymptotic normality of $\bar{A}_n(u,g;\hat{\theta},\theta_F )$ for any fixed $(u,g)$.

Of course $\theta_F$ is unknown, but it is consistently estimated by $\hat{\theta}$ under standard conditions. A natural approach to approximating $a_n(u,g,\theta_F)$ for the sake of constructing a critical value is then to replace $a_n(u,g,\theta_F)$ with $a_n(u,g,\hat{\theta})$.  Unfortunately, $a_{n}(u,g,\theta)$ can be discontinuous in $\theta$ in a neighborhood of $\theta_F$ because $\nabla\pi(X_{i}\theta+c(X_{i}\theta,u) )$ need not be continuous in $\theta$. 

To address this problem,   define the set of $\eta$-maximizers for
$\eta \geq 0$:
\begin{equation}
\mathcal{C}_{\eta}(x,u,\theta)\equiv\left\{ c\in\overline{\mathbb{R}}:u^{\prime}\pi(x\theta+c )\geq s(u,x;\theta)-\eta\right\} .\label{eq:C_eta}
\end{equation}
For any fixed $\eta>0$,
\begin{equation*}
    \mathcal{C}_{0}(X_{i},u,\theta_{F})\subseteq\mathcal{C}_{\eta}(X_{i},u,\hat{\theta})\text{ for all }X_{i},\text{ }i=1,...,n \label{C0_in_Ceta}
\end{equation*}
with probability approaching one as $n \rightarrow \infty$ under mild conditions. Thus, up to an asymptotically negligible $o_p(1)$ term in \eqref{Abarn}, $\bar{A}_n(u,g;\hat{\theta},\theta_F )$  is bounded above by  
\begin{equation}
    A_{n}^{\star}(u,g,\eta;\hat\theta,\theta_F)\equiv\frac{1}{n}\sum_{i=1}^{n}g(X_{i})\sup_{c\in\mathcal{C}_{\eta}(x,u,\hat{\theta})}u^{\prime}\nabla\pi(x\hat{\theta}+c)x\sqrt{n}(\theta_F-\hat{\theta})\label{A_n*}
\end{equation}
for any $\eta > 0$.

The corresponding critical value $ c^{FEL\ast}_{n,1-\alpha}$ in the bootstrap procedure in Section \ref{sec: bootstrap procedure} is obtained by using $A_{n}^{\star}(u,g,\eta;\hat\theta,\theta_F)$ from \eqref{A_n*} in the bootstrap analog of $T^{\star}_n$ in \eqref{bootstrap statistic}. 

\subsection{Construction of the Critical Value for Model BP-LP}\label{Section: LP Test}




In this case $F_V(q)$ is not differentiable at $q\in\{0,1\}$, so $\pi(\cdot)$ is not everywhere differentiable. In place of the Jacobian in \eqref{Abarn}, Clarke's generalized Jacobian introduced in \cite{Clarke:83} is thus used to bound local changes in $\bar{A}_n(u,g;\hat{\theta},\theta_F )$. To describe its use here, fix $x$,
$\theta$, and $c$ and let 
\begin{equation}
	F_{t} \equiv F_{V}(x_{t}\theta+c),\qquad \pi_j \equiv \pi(y^j,x \theta+c;F_V), \qquad \pi_{j,-t}\equiv\prod_{s\neq t}F_{s}^{y_{s}^{j}}(1-F_{s})^{1-y_{s}^{j}}\text{,} \label{pij-t}
\end{equation}
where $\pi(y^j,x \theta+c;F_V)$ is defined in \eqref{pi_def} and as before $y^j \in \{0,1\}^T$ denotes the $j$th element of the support of $Y$.

Call $t$ active if $x_{t}\theta+c\in\{0,1\}$, interior if $0<x_{t}\theta+c<1$,
and exterior otherwise. For interior $t$, $\partial\pi_{j}/\partial q_{t}=(2y_{t}^{j}-1)\pi_{j,-t}$ and for exterior $t$, $\partial\pi_{j}/\partial q_{t} = 0$. At active $t$, $\pi_j$ has distinct left and right derivatives. The Clarke Jacobian allows for either one to bound local changes. For this purpose let  $S_{t}=\{1\},\{0,1\},\{0\}$
for interior, active, and exterior $t$, respectively. Let $\Sigma \equiv \prod_{t=1}^{T}S_{t}\subseteq\{0,1\}^{T}$,
and for all $\sigma\in\Sigma$ let $(\Pi_{\sigma})_{jt} \equiv \sigma_{t}(2y_{t}^{j}-1)\pi_{j,-t}$.
The Clarke Jacobian is
\begin{equation*}
    \partial\pi(x\theta+ c) \equiv \text{conv}\left(\left\{ \Pi_{\sigma}:\sigma\in\Sigma\right\} \right)\text{,}
\end{equation*}
the convex hull of all combinations of directional derivatives of $\pi$ at $x \theta + c$. For any direction $\xi\in\mathbb{R}^{K}$, define
\begin{align}\label{D0}
D^{\circ}(c,x,\xi,u,\theta) \equiv & \max_{\Pi\in\partial\pi(x\theta+ c)}u^{\prime}\Pi x\xi=\sum_{t\text{ interior}}B_{t}(c,u)x_{t}\xi+\sum_{t\text{ active}}\left[B_{t}(c,u)x_{t}\xi\right]_{+},
\end{align}
where
\begin{equation*}
B_{t}(c,u)\equiv\sum_{j}u_{j}(2y_{t}^{j}-1)\pi_{j,-t}\text{,}
\end{equation*}
such that $D^{\circ}(c,x,\xi,u,\theta)$ bounds the local change in $\pi$ with respect to $\theta$ in the direction $\xi$. The equality in \eqref{D0} holds because the objective is linear in $\sigma$, so the
maximum can be applied separably across $t$ and is attained at a vertex. 
By the mean value theorem of \citet{Lebourg:75}, see also \citet{Clarke:83} Theorem 2.3.7,
there exists $\bar{\theta}$ on the segment between $\hat{\theta}$ and
$\theta_{F}$ such that
\begin{align}
\sqrt{n}\left[u^{\prime}\pi(x\theta_{F}+c )-u^{\prime}\pi(x\hat{\theta}+c )\right]\leq   \sqrt{n}D^{\circ}(c,x,(\theta_{F}-\hat{\theta}),u,\bar{\theta}).\label{eq:LP=000020diff=000020at=000020ci}
\end{align}

 Since $\bar\theta$ is unknown a conservative approach is used in determining which $t$ are potentially active when computing critical values. For this purpose define for $r \geq 0$:
\begin{align*}
D_{r}^{\circ}(c,x,\xi,u,\theta)\equiv  \sum_{t\;r\text{-interior}}B_{t}(c,u)x_{t}\xi+\sum_{t\;r\text{-active}}\left[B_{t}(c,u)x_{t}\xi\right]_{+}\text{,}
\end{align*}
where $t$ is called $r$-active if $x_{t}\theta+c\in[-r,r]\cup[1-r,1+r]$,
  $r$-interior if $x_{t}\theta+c\in(r,1-r)$, and $r$-exterior otherwise. 
 When $r=0$, $D^{\circ}_r = D^{\circ}$, and when in addition $\partial\pi$ is a singleton, it
 reduces to the usual Jacobian expression. 

Thus, combining this with \eqref{eq:LP=000020diff=000020at=000020ci}, for any positive $\eta$ and $r$, $\bar{A}_n(u,g;\hat{\theta},\theta_F )$ defined in \eqref{Def: ABarn} is bounded above, up to an $o_p(1)$ remainder, by 
\begin{equation}\label{Abar_star_LPM}
     A_{n}^{\star}(u,g,\eta;\hat{\theta},\theta_F)\equiv\frac{1}{n}\sum_{i=1}^{n}g(X_{i})\sup_{c\in\mathcal{C}_{\eta}(x,u,\hat{\theta})}D_r^{\circ}\left(c,x,\sqrt{n}(\theta_F - \hat{\theta}),u,\hat{\theta}\right)\text{.}
\end{equation}
The critical value $ c^{LP\ast}_{n,1-\alpha}$ in the bootstrap procedure in Section \ref{sec: bootstrap procedure} for Model BP-LP is thus obtained by using $A_{n}^{\star}(u,g,\eta;\hat\theta,\theta_F)$ from \eqref{Abar_star_LPM} in the bootstrap analog of $T^{\star}_n$ in \eqref{bootstrap statistic}.

\subsection{Bootstrap Test Procedure}\label{sec: bootstrap procedure}
The procedure below sets out the steps to conduct the specification test \eqref{specification test} for testing either Model BP-FEL or Model BP-LP using an estimator $\hat\theta$ consistent for $\theta$ under $H_0$. 
\begin{enumerate}
\item Compute the estimator $\hat\theta$ as described in \eqref{GMM estimator} and compute the test statistic $T_n$ from \eqref{eq:T_n}:
\begin{equation*}
T_{n}\equiv\sup_{u\in\mathcal{U}}\int_{\mathcal{G}}n\frac{\left[\bar{m}_{I}(u,g;\hat{\theta})\right]_{+}^{2}}{\tilde{\sigma}_{n}^{2}(u,g;\hat{\theta})}\text{d}Q(g)
\end{equation*} 
\item Compute the GMS function. Let $\tilde{\sigma}_{n}(u,g;\hat{\theta}) \equiv \sqrt{\tilde{\sigma}^2_{n}(u,g;\hat{\theta})}$,
\begin{align}
\varphi_{n}(u,g) & \equiv \kappa_{n}^{-1}n^{1/2}\frac{\bar{m}_{I}(u,g;\hat{\theta})}{\tilde{\sigma}_{n}(u,g;\hat{\theta})}\text{ where }\kappa_{n}=(0.3\ln n)^{1/2}\label{eq:kappa_n}\text{,}\\
\bar{\varphi}_{n}(u,g) & \equiv-\tilde{\sigma}_{n}(u,g;\hat{\theta})B_{n}\mathbf{1}\left[\varphi_{n}(u,g)<-1\right]\text{ where }B_{n}=\sqrt{\frac{0.4\ln n}{\ln\ln(n)}}.\label{eq:Bn}
\end{align}
\item Generate $B$ bootstrap samples $\{W_{i,b}^{*}:i=1,...,n\}$ for $b=1,...,B$ where each $W_{i,b}^{*}$ is an i.i.d. draw from $\{W_{i}:i=1,...,n\}$.
\item For each bootstrap sample $b=1,...,B$, compute $\hat{\theta}^{*}_b$ just as $\hat{\theta}$, using the bootstrap draws $W^*_{i,b}$ in place of $W_i$ with the same weight matrix $\hat{\Lambda}_{n}$ used to compute $\hat{\theta}$ in the original sample. For the moments used by the standard CMLE and LP estimators, this will typically be the identity matrix, but it could differ depending on the specific first-step estimator.
\item For each bootstrap sample $b=1,...,B$, compute the bootstrap test statistic $T_{n,b}^{*}$
by 
\begin{align}
T_{n,b}^{*}=\sup_{u\in\mathcal{U}} & \int_{\mathcal{G}}\frac{\left[\nu_{I,b}^{*}(u,g)+\bar{\varphi}_{n}(u,g)+A_n^{\star}\left(u,g,\eta;\hat{\theta}^{*}_b,\hat{\theta}\right)\right]_{+}^{2}}{\tilde{\sigma}_{n}^2(u,g;\hat{\theta})}\text{d}Q(g),\label{eq:T_n^b}
\end{align}
where 
\begin{align}
\bar{m}_{I,b}^{*}(u,g;\hat{\theta}) &\equiv \frac{1}{n}\sum_{i=1}^n m_I(W^{\ast}_{i,b},u,g,\hat{\theta}), \\
\nu_{I,b}^{*}(u,g) & \equiv\sqrt{n}\left(\bar{m}_{I,b}^{*}(u,g;\hat{\theta})-\bar{m}_{I}(u,g;\hat{\theta})\right),\label{eq:v^n}
\end{align}
and $A_n^{\star}\left(u,g,\eta;\hat{\theta}^{*}_b,\hat{\theta}\right)$  
is the bootstrap analog of \eqref{A_n*} for Model BP-FEL and of (\ref{Abar_star_LPM}) for Model BP-LP, in which the direction $\sqrt{n}(\theta_F-\hat{\theta})$ is replaced by $\sqrt{n}(\hat{\theta}-\hat{\theta}^{*}_b)$ while the set of $\eta$-maximizers and the Jacobian remain evaluated at $\hat{\theta}$:
\begin{align*}
A_{n}^{\star}(u,g,\eta;\hat{\theta}^{*}_b,\hat{\theta}) & \equiv\frac{1}{n}\sum_{i=1}^{n}g(X_{i})\sup_{c\in\mathcal{C}_{\eta}(X_{i},u,\hat{\theta})}u^{\prime}\nabla\pi(X_{i}\hat{\theta}+c)X_{i}\sqrt{n}(\hat{\theta}-\hat{\theta}^{*}_b)\quad\text{for Model BP-FEL,}\\
A_{n}^{\star}(u,g,\eta;\hat{\theta}^{*}_b,\hat{\theta}) & \equiv\frac{1}{n}\sum_{i=1}^{n}g(X_{i})\sup_{c\in\mathcal{C}_{\eta}(X_{i},u,\hat{\theta})}D_{r}^{\circ}\left(c,X_{i},\sqrt{n}(\hat{\theta}-\hat{\theta}^{*}_b),u,\hat{\theta}\right)\quad\text{for Model BP-LP.}
\end{align*}


\item\label{Implementation CV step} Set the bootstrap GMS critical value to 
\begin{equation}\label{eq:Q=000020eta}
c_{n,1-\alpha}^{*} \equiv q_{n,1-\alpha+\tau}^{*} + \tau,\qquad q_{n,1-\alpha+\tau}^{*}\equiv (1-\alpha +\tau)\text{-quantile of }T_{n}^{*} 
\end{equation}
where $q_{n,1-\alpha+\tau}^{*}$ is obtained from the $B$ bootstrap draws $T_{n,1}^{*},...,T_{n,B}^{*}$ and $\tau\in(0,\alpha)$ is a fixed infinitesimal positive number.\footnote{This critical value uses the $(1-\alpha+\tau)$-quantile of the conditional bootstrap distribution of $T_n^*$ based on $B$ bootstrap draws. The conclusions of Theorems \ref{thm:size}--\ref{thm:consistency}, stated for the exact $(1-\alpha+\tau)$-quantile, hold for this approximation as long as $B\rightarrow\infty$ as $n\rightarrow\infty$.} Let $c^{FEL*}_{n,1-\alpha}$ and $c^{LP*}_{n,1-\alpha}$ denote the resulting critical values from using $T^{\ast}_n$ with $A_n^{\star}\left(u,g,\eta;\hat{\theta}^{*}_b,\hat{\theta}\right)$ as defined in \eqref{A_n*} and  (\ref{Abar_star_LPM}), respectively.
\item Reject $H_0$, the hypothesis that the model is correctly specified, at level $\alpha$ if $T_n > c_{n,1-\alpha}^{*}$.
\end{enumerate}
The above algorithm requires choice of the weight function $Q(\cdot)$ in steps 1 and 5. In the Monte Carlo experiments in Section \ref{simulation}, $X$ is discrete with $\mathcal{X}=\{x_1,...,x_L\}$, so the collection of instrument functions
\begin{equation*}
\mathcal{G} = \{g_1(X),...,g_L(X)\},\qquad \forall \ell,\text{ } g_{\ell}(X) = 1\{X=x_{\ell} \}
\end{equation*}
is used, and $Q$ is specified to place equal weight on each support point. Then
\begin{equation*}
T_{n}=\sup_{u\in\mathcal{U}}\sum_{\ell=1}^L \frac{ \left[\sqrt{n} \bar{m}_{I}(u,g_{\ell};\hat{\theta})\right]_{+}^{2}}{\tilde{\sigma}_{n}^{2}(u,g_{\ell};\hat{\theta})},\quad T_{n,b}^{*}=\sup_{u\in\mathcal{U}} \sum_{\ell=1}^L\frac{\left[\nu_{I,b}^{*}(u,g_{\ell})+\bar{\varphi}_{n}(u,g_{\ell})+A_n^{\star}\left(u,g_{\ell},\eta;\hat{\theta}^{*}_b,\hat{\theta}\right)\right]_{+}^{2}}{\tilde{\sigma}_{n}^2(u,g_{\ell};\hat{\theta})}. 
\end{equation*}
If $X$ is continuous the weight function $Q$ can be specified as indicated in \cite{Andrews/Shi:13} Sections 3.4--3.5, which replaces integration with a sum whose terms increase with the sample size.

\subsection{Choice of Tuning Parameters}\label{tuning}

The tuning parameters $\kappa_n$, $B_n$, and $\tau$ all appear in AS17. The expressions for $\kappa_n$ and $B_n$ above match those of AS17, and $\tau$ can be set to an arbitrarily small positive number, or zero.\footnote{AS17 note on page 280 that $\tau$, denoted $\eta$ in that paper, is an infinitesimal positive number in the proofs, but can be set to zero in practice.} The variable $\varepsilon$ serves to bound the denominator of $T_n$ and its bootstrap analog away from zero. In the Monte Carlo experiments of Section \ref{simulation} this variable is set to $10^{-3}$. A similar variable appears for the same purpose in AS17, but with a slightly different parameterization.

The test procedures in this paper have the additional tuning parameter $\eta>0$ used as a penalty factor, and tests for Model BP-LP also require choice of $r \in (0,1/2)$ that appears in $D_{r}^{\circ}$. Theorem \ref{thm:size} establishes asymptotic uniform size control
with any fixed $\text{\ensuremath{\eta}}>0$ and $r\in(0,1/2)$. Here data dependent choices are proposed, which Theorems \ref{thm:size} and \ref{thm:consistency}
do not explicitly cover, but both choices are of order $O_{p}(n^{-1/2}\max_{i\leq n}\lVert X_{i}\rVert)=o_{p}(1)$ plus a fixed floor. Thus for large $n$ the floor binds so the tuning parameter becomes fixed and the implications of Theorems \ref{thm:size} and \ref{thm:consistency} follow. 

\subsubsection*{Tuning Parameter $\eta$.} As discussed in Section \ref{Section: FELTest}, we choose $\eta$ so that, for all $i$ and $u$, the maximizers
at $\theta_{F}$ are $\eta$-maximizers at $\hat{\theta}$, i.e. 
$\mathcal{C}_{0}(X_{i},u,\theta_{F})\subseteq\mathcal{C}_{\eta}(X_{i},u,\hat{\theta})$,  with probability approaching 1, 
where $\mathcal{C}_{0}(x,u,\theta)$ is understood on the extended
real line, so that it is non-empty.  The inclusion   holds for all $i$ and $u$ if
and only if
\begin{equation}
\sup_{u\in\mathcal{U}}\max_{i\leq n}\left(s(u,X_{i};\hat{\theta})-\inf_{c\in\mathcal{C}_{0}(X_{i},u,\theta_{F})}u^{\prime}\pi(X_{i}\hat{\theta}+ c)\right)\leq\eta.\label{eq:e_C}
\end{equation}
Thus we can choose $\eta$ based on a bootstrap analog of the left
hand side of (\ref{eq:e_C}). For bootstrap sample $b$, let
\[
\eta_{b}=\sup_{u\in\mathcal{U}}\max_{i\leq n}\left(s(u,X_{i};\hat{\theta}_{b}^{*})-\inf_{c\in\mathcal{C}_{0}(X_{i},u,\hat{\theta})}u^{\prime}\pi(X_{i}\hat{\theta}_{b}^{*}+ c)\right).
\]
The suggested choice of tuning parameter is $\eta=\max\left\{ 0.01,q^\eta_{0.5}\right\} $, where $q^\eta_{0.5}$ is the median of $\eta_1,...,\eta_B$.
Since $s(u,x;\theta)$ and $u^{\prime}\pi(x\theta+ c)$ are Lipschitz in $\theta$ with constant $\sqrt{TJ}M_{V}\lVert x\rVert$, as shown in the proof of Lemma \ref{lem:Lip_pi}.\ref{enu:diff}, $\eta_{b}\leq4\sqrt{TJ}M_{V}\max_{i\leq n}\lVert X_{i}\rVert\lVert\hat{\theta}_{b}^{*}-\hat{\theta}\rVert$.
Hence $\eta_{b}=o_{p}(1)$ under the null hypothesis, because $\hat{\theta}_{b}^{*}-\hat{\theta}=O_{p}(n^{-1/2})$ and $\max_{i\leq n}\lVert X_{i}\rVert=o_{p}(n^{1/2})$, as shown in the proof of Lemma \ref{lem:maxX}.

\subsubsection*{Tuning Parameter $r$ for Testing Model BP-LP.} For Model BP-LP there is an additional tuning parameter, $r$, that is used to account for the distance between $X_{i}\hat{\theta}$
and $X_{i}\theta_{F}$. While any fixed $r \in (0,1/2)$ can be used, the suggested construction here employs a bootstrap analog of this distance:
\[
r_{b}=\max_{i\leq n,t\leq T}\left|X_{it}\hat{\theta}_{b}^{*}-X_{it}\hat{\theta}\right|.
\]
The suggested choice of the tuning parameter is then  $r=\min\left\{ \max\left\{ 0.01,q^r_{0.5}\right\} ,0.49\right\} $, where $q^r_{0.5}$ is the median of $r_1,...,r_B$, which is guaranteed to satisfy $r\in(0,1/2)$.



\section{\protect\label{sec:Theoretical-Results}Asymptotic Properties of the BP-FEL and BP-LP Tests}

This section sets out the formal assumptions under which the proposed test is shown to have favorable properties.  Then Theorems \ref{thm:size} and  \ref{thm:consistency} establish formal guarantees regarding the size of and power of the proposed specification tests for Model BP-FEL and Model BP-LP under these maintained assumptions.

The models tested feature idiosyncratic heterogeneity $V$ that is distributed either logistic or uniform. The following restriction is implied by the logistic distributional restriction of Model BP-FEL, while also holding for many other distributions.

\begin{assumption}
\label{assu:F_U} $F_{V}(v)$ has bounded density $f_{V}(v):\mathbb{R}\rightarrow[0,M_{V}]$
and $f_{V}(v)$ is Lipschitz continuous with Lipschitz constant $L_{V}$.
\end{assumption}

Let $\mathcal{F}$ denote the set of distributions $F$ of $W=(X,Y)$
that satisfy Assumption \ref{assu:F}, \ref{assu:m_theta} and \ref{assu:fullrank=000020Lambda}
below, and let $\mathcal{F}_{0}\subset\mathcal{F}$ be the subset
that in addition satisfies the null hypothesis Assumption \ref{assu:F_0}.
All constants below, e.g., $(\delta,\bar{B},\bar{B}_{1},\bar{B}_{2},\bar{B}_{3},c,\epsilon_\Theta,\underline{e},\bar{e})$
are the same for every $F\in\mathcal{F}$, which makes the results
uniform over $\mathcal{F}_{0}$. Throughout this section the instrument class is $\mathcal{G}=\left\{ \mathbf{1}[X=x]:x\in\mathcal{X}\right\}$ with $Q(\{g\})>0$ for every $g\in\mathcal{G}$ when $X$ has finite support, in which case $\mathcal{X}$ is taken to be the same for all $F\in\mathcal{F}$, and otherwise $\mathcal{G}=\mathcal{G}_{c-cube}$ with the measure $Q$ of \cite{Andrews/Shi:13} (AS13 hereafter), whose probability mass function is positive at each cube.

\begin{assumption}
\label{assu:F_0}For any $F\in\mathcal{F}_{0}\subset\mathcal{F}$, $E\left[m_{E}(W;\theta_{F})\right]=0$, and
\begin{equation}\label{con moment inequalities}
\forall u\in\mathcal{U},\forall x\in\mathcal{X},\quad E\left[m_{I}(W,u;\theta_{F})|X=x\right]\leq0.
\end{equation} 

\end{assumption}

Under the null hypothesis $\theta_F$ is point identified by the moment equations $E_{F}\left[m_E(W;\theta_{F})\right]=0$ which are used to produce the first stage point estimator $\hat\theta$. For Model BP-FEL the moment function $m_E(W;\theta_{F})$ corresponds to the first order conditions of the CMLE estimator given in \eqref{Moment equations FEL} and in Model BP-LP these could be the first order conditions for pooled least squares of first differences in $Y$ on first differences of $X$, or for least squares applied after de-meaning all variables. The conditional moment inequalities \eqref{con moment inequalities} characterize all model observable implications, with moment function $m_{I}$ defined in \eqref{MI function} and \eqref{eq:supp}. If the model is correctly specified, then $\eqref{con moment inequalities}$ holds at $\theta_F$ satisfying the moment equalities $E_{F}\left[m_E(W;\theta_{F})\right]=0$, and $\mathcal{F}_0$ is the collection of $F \in \mathcal{F}$ for which these conditional inequalities indeed hold.

\begin{assumption}
\label{assu:F}For any $F\in\mathcal{F}$, 
\begin{enumerate}
\item \label{enu:cpt=000020Theta}$\Theta\subset\mathbb{R}^{K}$
is a compact and convex set. 
\item \label{enu:i.i.d.}$\{W_{i}:i\geq1\}$ are i.i.d. under $F$.
\item \label{enu:Ex}$E_{F}\left[\left\Vert X_{i}\right\Vert ^{2+\delta}\right]\leq\bar{B}<\infty$ for some constant $\delta>0$. 
\end{enumerate}
\end{assumption}

Assumption \ref{assu:F} imposes standard conditions. It requires that the parameter space is compact and convex, random sampling across $i$, and a bound on  $2+\delta$ moments of the norm of $X_i$.  

\begin{assumption}
\label{assu:m_theta}For any $F\in\mathcal{F}$, 
\begin{enumerate}
\item \label{enu:m=000020bdd}$\sup_{\theta\in\Theta}\left\Vert m_E(W;\theta)\right\Vert \leq B_{1}(W)$
for some measurable function $B_{1}$ and $E_{F}\left[B_{1}^{2+\delta}(W)\right]\leq\bar{B}_{1}$
for constant $\delta>0$, and $\bar{B}_{1}<\infty$. 
\item \label{enu:derivative}$m_E(w;\theta)$ is continuously differentiable
in $\theta$ on $\Theta$ and 
\[
\sup_{\theta\in\Theta}\left\Vert \frac{\partial m_E(w;\theta)}{\partial\theta^{\prime}}\right\Vert \leq B_{2}(w)
\]
for measurable $B_{2}$ with $E_{F}\left[B_{2}(W)^{2+\delta}\right]\leq\bar{B}_{2}<\infty$. 
\item \label{enu:m_theta_theta-Lipschitz}$\frac{\partial m_E(W;\theta)}{\partial\theta^{\prime}}$
is Lipschitz in $\theta$ with Lipschitz constant $B_{3}(W)$,
and $E_{F}\left[B_{3}(W)^{1+\delta}\right]\leq \bar{B}_{3}<\infty$. 
\item \label{enu:unique=000020theta0}There is unique $\theta_{F}\in\Theta^{-\epsilon_\Theta}:=\left\{ \theta\in\Theta:\left\Vert \theta-\vartheta\right\Vert \geq\epsilon_\Theta,\;\forall\vartheta\in\mathbb{R}^{K}\backslash\Theta\right\} $
such that 
\[
\theta_{F}=\arg\min_{\theta\in\Theta}E_{F}\left[m_{E}(W;\theta)^{\prime}\right]\Lambda_{F}E_{F}[m_{E}(W;\theta)].
\]
where $\Lambda_F$ satisfies Assumption \ref{assu:fullrank=000020Lambda}. In addition, for constants $c>0$ and $\epsilon_\Theta >0$, 
\[
\left\Vert E_{F}\left[m_E(W;\theta)\right]-E_{F}\left[m_E(W;\theta_{F})\right]\right\Vert \geq c\min\left\{ \epsilon_\Theta,\left\Vert \theta-\theta_{F}\right\Vert \right\} .
\]
\end{enumerate}
\end{assumption}

Assumption \ref{assu:m_theta} imposes regularity conditions on $m_E$ and its expectation. 
Part \ref{enu:unique=000020theta0} defines $\theta_F$ as the pseudo-true value under the alternative hypothesis, the unique minimizer of the population GMM criterion, and requires that it lie in the interior of $\Theta$ and that the population moment function separates $\theta_F$ from every other parameter value at a linear rate. Assumption \ref{assu:m_theta} ensures the consistency of   $\hat{\theta}$ for $\theta_F$ no matter whether the model is correctly specified.
These are easily satisfied under mild rank conditions for the standard moment functions that produce the fixed effects logit estimator and the usual  estimators used in the linear probability model under the restrictions of Model BP-FEL and Model BP-LP.

\begin{assumption}
\label{assu:fullrank=000020Lambda}Consistent and full rank $\Lambda$.
\begin{enumerate}
\item \label{enu:Lambdaconv}For all $\epsilon>0$, 
\[
\lim_{n\rightarrow\infty}\sup_{F\in\mathcal{F}}P_{F}\left(\left\Vert \hat{\Lambda}_{n}-\Lambda_{F}\right\Vert >\epsilon\right)=0.
\]
\item \label{enu:Lambda=000020eig}Let $\mathcal{S}$ denote the set of
positive definite matrices with eigenvalues bounded below by $\underline{e}>0$
and above by $\bar{e}<\infty$. For all $F\in\mathcal{F}$, $\Lambda_{F}\in\mathcal{S}$.
\end{enumerate}
\end{assumption}
The final assumption above ensures that the weight matrix $\hat{\Lambda}_n$ is consistent for a fixed matrix $\Lambda_F$ uniformly over $F$, where $\Lambda_F$ has bounded eigenvalues. In the case of the CMLE estimator, the pooled first difference estimator, and the within estimator, $\Lambda_n$ is the identity matrix for all $n$ and Assumption \ref{assu:fullrank=000020Lambda} is trivially satisfied with $\Lambda_F = I$.

Before providing theorems characterizing the properties of the proposed tests, some additional notation is necessary. Define the asymptotic covariance kernel of $$\nu_{n,F}(u,g)\equiv(\nu_{I,n,F}(u,g),\nu_{E,n,F})$$
as 
\begin{equation}
h_{2,F}(u,g,u^{\dagger},g^{\dagger}) \equiv \text{cov}_{F}\left(m(W,u,g;\theta_{F}),m(W,u^{\dagger},g^{\dagger};\theta_{F})^{\prime}\right)\label{eq:h=0000202,F}
\end{equation}
where 
\begin{align}
\nu_{I,n,F}(u,g) & \equiv n^{1/2}\left(\bar{m}_{I}(u,g;\theta_{F})-E_{F}\left[m_{I}(W,u,g;\theta_{F})\right]\right)\label{eq:nu=000020def}\\
\nu_{E,n,F}  & \equiv n^{-1/2}\sum_{i=1}^{n}(m_E(W_{i};\theta_{F})-E[m_E(W_i;\theta_F)])\nonumber \\
m(W,u,g;\theta) & \equiv \left(m_{I}(W,u,g;\theta),m_E(W;\theta)\right).
\end{align}
Define the set of feasible covariance kernels for $F \in \mathcal{F}$ as
\[
\mathcal{H}_{2} \equiv \left\{ h_{2,F}:F\in\mathcal{F}\right\} .
\]
The following Theorem establishes asymptotic size control for the proposed specification test for \eqref{specification test} for either null Model BP-FEL or Model BP-LP. Specifically, it establishes asymptotic size control uniformly across all $F \in \mathcal{F}_0$ and all compact subsets of feasible covariance kernels.\footnote{Here compactness is with respect to the metric  $d(h_{2},\tilde{h}_{2}) \equiv \sup_{\left((u,g),(\tilde{u},\tilde{g})\right)\in(\mathcal{U}\times\mathcal{G})^2}\left\Vert h_{2}(u,g,\tilde{u},\tilde{g})-\tilde{h}_{2}(u,g,\tilde{u},\tilde{g})\right\Vert$ on the space of matrix-valued covariance kernels on $(\mathcal{U}\times\mathcal{G})^2$, which is the metric $d$ used throughout the Appendix.}  

\begin{thm}
\label{thm:size}Suppose Assumptions \ref{assu:F_U}--\ref{assu:fullrank=000020Lambda}
hold. Then for any compact subset $\mathcal{H}_{2,cpt}$ of $\mathcal{H}_{2}$
\begin{equation}\label{size control}
\limsup_{n\rightarrow\infty}\sup_{F\in\mathcal{F}_{0},h_{2,F}\in\mathcal{H}_{2,cpt}}P_{F}\left(T_{n}>c_{n,1-\alpha}^{*}\right)\leq\alpha\text{,}
\end{equation}
where $c_{n,1-\alpha}^{*} = c_{n,1-\alpha}^{FEL*}$. If instead $F_V(\cdot)=\max\{0,\min\{\cdot,1\}\}$ and Assumptions \ref{assu:F_0}-- \ref{assu:fullrank=000020Lambda} hold, then \eqref{size control} holds with $c_{n,1-\alpha}^{*} = c_{n,1-\alpha}^{LP*}$.
\end{thm}
The critical values $c_{n,1-\alpha}^{FEL*}$ and $c_{n,1-\alpha}^{LP*}$ referenced in Theorem \ref{thm:size} correspond to those obtained in step \ref{Implementation CV step} of the bootstrap test procedure set out in Section \ref{sec: bootstrap procedure}. The proof uses fixed positive values of the tuning parameter $\eta$, as well as for $r$ for testing model BP-LP, but the result also goes through for the data-dependent choices with fixed floor recommended in Section \ref{tuning}.

The following Theorem further shows that the test is consistent, rejecting the null hypothesis against any fixed alternative with probability approaching one as $n \rightarrow \infty$. 
\begin{thm}
\label{thm:consistency}Let $F_{V}$ be a CDF satisfying Assumption
\ref{assu:F_U} or $F_V(\cdot)=\max\{0,\min\{\cdot,1\}\}$, and let $F\in\mathcal{F}$
satisfy Assumptions \ref{assu:F}--\ref{assu:fullrank=000020Lambda}.
If $X$ has finite support, let $\mathcal{G}=\left\{ \mathbf{1}[X=x]:x\in\mathcal{X}\right\} $
and let $Q$ satisfy $Q(\{g\})>0$ for every $g\in\mathcal{G}$. Otherwise,
let $\mathcal{G}=\mathcal{G}_{c-cube}$ with the measure $Q$ of  AS13,
whose probability mass function is positive at each cube. If $\tilde{\Theta}_{I}=\emptyset$, then
\[
\lim_{n\rightarrow\infty}P_{F}\left(T_{n}>c_{n,1-\alpha}^{*}\right)=1.
\]
\end{thm}
If the model is incorrectly specified then $\hat\theta$ converges in probability to the pseudo-true value $\theta_F$ indicated in Assumption \ref{assu:m_theta}.\ref{enu:unique=000020theta0}, but $\theta_F$ does not satisfy the  conditional moment inequalities \eqref{ineq:obs implications}, because no value of $\theta$ does. The proof of Theorem \ref{thm:consistency} shows that the violations of the conditional moment inequalities imply that $n^{-1} T_n$ converges in probability to a strictly positive constant, so that $T_n$ grows without bound as $n$ increases, yet the bootstrap critical value is of smaller order than $n$ in probability. This implies that $T_n$ exceeds the critical value and the null hypothesis is rejected with probability approaching one as $n$ increases. Thus the slackness introduced to ensure sufficient smoothness of the statistic used to produce bootstrap critical values does not sacrifice any asymptotic power against fixed alternatives.

\section{Monte Carlo Simulations}\label{simulation}

This section examines the finite sample size and power of the proposed tests in two sets of designs, one for Model BP-FEL and one for a dynamic version of Model BP-LP. 

In all cases outcomes are generated by
\begin{equation}\label{eq:MC DGP}
Y_{t}=\mathbf{1}\left[X_{t} \theta +C+\gamma_{1}Y_{t-1}+\gamma_{2}Y_{t-2}-V_{t}\geq0\right],\qquad t=1,2,3,
\end{equation}
with $Y_{-1}=Y_{0}=0$. 
Notation $Y^{t-1}$ is used to denote outcomes up to $t-1$ so that $Y^{t-1}\equiv(Y^{t-1},Y^{t},...,Y^{-1})$. The covariates $X=(X_{1},X_{2},X_{3})$ take one of the six permutations of $\{0,1,2\}$, each with equal probability. Their realizations are held fixed across replications. The class of instrument functions is $\mathcal{G}=\{\mathbf{1}[X=x]:x\in\mathcal{X}\}$ and $Q$ places mass $1/6$ on each. Designs with $T=2$ use only the first two periods. The fixed effect $C$ has two support points $\{c_{L},c_{H}\}$, with a conditional distribution given $X$ that differs across designs as specified below. In every design $C$ is correlated with $X$, so that random effects restrictions are violated. Serial dependence in the idiosyncratic unobservables is generated through a Gaussian copula with $Z\equiv (Z_{1},Z_{2},Z_{3})\sim N(0,R_{\rho})$, $Z \indt X$, $R_{\rho}\equiv(1-\rho)I_{3}+\rho\iota_{3}\iota_{3}^{\prime}$, where $\iota_3$ is a $3\times1$ vector of ones, and $V_{t}=F_{V}^{-1}\left(\Phi(Z_{t})\right)$ where $\Phi(\cdot)$ is the standard normal CDF with $F_V$ as specified in Sections \ref{subsec:MC FEL} and \ref{subsec:MC LP}. Under the null hypothesis $\rho=0$.

Test statistics and bootstrap critical values are computed as described in Section \ref{sec: bootstrap procedure}, with $\varepsilon=10^{-3}$, $\kappa_{n}$ and $B_{n}$ as in \eqref{eq:kappa_n} and \eqref{eq:Bn}, and $B=999$ bootstrap draws. The tuning parameters $\eta$ and $r$ are chosen by the data-dependent rules of Section \ref{tuning}. The nominal level is $\alpha=0.05$ throughout, and rejection frequencies are computed from $1001$ Monte Carlo replications.  

\subsection{Fixed Effect Logit}\label{subsec:MC FEL}

Under the null hypothesis $\rho=\gamma_{1}=\gamma_{2}=0$ and $F_{V}$ is the standard logistic CDF. The population parameter is $\theta=1$, $(c_{L},c_{H})=(-2,0)$, and
\begin{equation*}
P\left(C=c_{H}\mid X\right)=\begin{cases}
0.9 & \text{if }X_{1}>X_{2},\\
0.1 & \text{if }X_{1}<X_{2}.
\end{cases}
\end{equation*}
Four alternatives are considered. The first two retain the logistic distribution but introduce serial correlation, $\rho=-0.35$, or state dependence, $\gamma_{1}=-0.65$. The other two retain $\rho=\gamma_{1}=0$ but alter the distribution of $V$. Under the skewed logit alternative, $V$ is a location-scale transformation of $\tilde{V}$ with CDF $F_{\tilde{V}}(v;a)=1-(1+\exp(v))^{-a}$, $a=0.15$, standardized to have mean zero and standard deviation $\pi/\sqrt{3}$. The value $a=1$ recovers the logistic distribution.\footnote{Specifically $V=\frac{\pi/\sqrt{3}}{\sqrt{\pi^{2}/6+\psi_{1}(a)}}\left(\tilde{V}-(\psi(1)-\psi(a))\right)$, where $\psi$ and $\psi_{1}$ denote the digamma and trigamma functions.} Under the mixture logit alternative, $V\sim\frac{1}{2}\text{Logistic}(-\mu,s)+\frac{1}{2}\text{Logistic}(\mu,s)$ with $\mu=\varrho\pi/\sqrt{3}$, $s=\sqrt{1-\varrho^{2}}$ and $\varrho=0.97$, which again has mean zero and standard deviation $\pi/\sqrt{3}$ but is bimodal.

The first-step estimator $\hat{\theta}$ is the CMLE of Section \ref{sec:Model}, and $\theta^{\ast}$ denotes its population limit. Thus $\theta^{\ast}=1$ for DGPs in which the null is true, and $\theta^{\ast}$ is the pseudo-true value under alternative DGPs. The information matrix (IM) test of \citet{White:82} compares the outer-product and Hessian estimates of the information matrix of the conditional likelihood, and rejects when the resulting quadratic form exceeds the $1-\alpha$ quantile of its asymptotic chi-square distribution.

\begin{table}[t]
\caption{Rejection frequencies (\%) for Model BP-FEL, $n=1000$, $\alpha=0.05$}\label{tab:MC FEL}
\centering{}%
\begin{tabular}{lccccc}
\toprule
DGP & $T$ & Switchers (\%) & $\theta^{\ast}$ & SF & IM\tabularnewline
\midrule
Logistic null & 2 & 44.1 & 1.00 & 1.2 & 5.2\tabularnewline
 & 3 & 66.2 & 1.00 & 2.6 & 6.0\tabularnewline
\addlinespace
Serial correlation, $\rho=-0.35$ & 2 & 50.4 & 0.84 & 21.8 & 6.6\tabularnewline
 & 3 & 75.5 & 0.84 & 93.8 & 6.0\tabularnewline
\addlinespace
State dependence, $\gamma_{1}=-0.65$ & 2 & 51.4 & 1.01 & 31.6 & 5.8\tabularnewline
 & 3 & 73.4 & 0.98 & 83.2 & 7.2\tabularnewline
\addlinespace
Skewed logit, $a=0.15$ & 2 & 43.7 & 1.16 & 66.4 & 3.8\tabularnewline
 & 3 & 65.6 & 1.16 & 88.2 & 6.8\tabularnewline
\addlinespace
Mixture logit, $\varrho=0.97$ & 2 & 49.5 & 0.86 & 65.8 & 14.0\tabularnewline
 & 3 & 74.2 & 0.82 & 89.2 & 96.0\tabularnewline
\bottomrule
\end{tabular}
\par
\begin{minipage}[t]{0.95\columnwidth}%
{\footnotesize Notes: SF is the proposed support function test with the data-dependent choice of $\eta$ from Section \ref{tuning} and $B=999$ bootstrap draws. IM is the information matrix test applied to the conditional likelihood with an asymptotic critical value. The variable $\theta^{\ast}$ is the population limit of the CMLE. Rejection frequencies are based on $1001$ replications. Switchers is the percentage of units whose outcome changes over the panel.}%
\end{minipage}
\end{table}

Table \ref{tab:MC FEL} reports the results for $n=1000$ and $T\in\{2,3\}$.   First, the proposed test controls size in both panel lengths, with rejection rate below the nominal level when the null hypothesis is true. The IM test is close to its nominal level, with a slight tendency to over-reject. Second, the proposed test has substantial power against all four alternatives, and its power increases sharply from $T=2$ to $T=3$. The longer panel raises both the proportion of individuals whose outcomes change over the panel, or ``switchers'', and the number of restrictions implied by the model since $J=2^{T}-1$ grows from three to seven. With $T=3$ the rejection frequency exceeds 83\% under every alternative. Third, the IM test has essentially no power against serial correlation, state dependence, or skewness in $F_{V}$, and detects only the bimodal mixture alternative with $T=3$. The IM test examines a finite set of moment equalities implied by the conditional likelihood, which may be satisfied, or nearly so, under misspecification. Our test instead exploits the full set of observable implications of the model in Theorem \ref{thm:IDset}.

\subsection{Dynamic Linear Probability Model}\label{subsec:MC LP}

The second design tests a dynamic version of Model BP-LP in which $T=3$ and the index includes one lag of the outcome, so that $\rho=\gamma_{2}=0$ and $\theta$ in Model BP-LP is replaced by $(\theta,\gamma_{1})$ and $\pi(y,q;F_{V})$ is evaluated at the index $q_{t}=\theta x_{t}+c+\gamma_{1}y_{t-1}$ with $y_{0}=0$.

The conditional probability of $Y=(Y_1,Y_2,Y_3)$ given $(X=x,C=c)$ is known, so Theorem \ref{thm:IDset} can be adapted with minor modification, see Appendix \ref{Generalization}. Under the null hypothesis $F_{V}(v)=\max\{0,\min\{v,1\}\}$. The data-generating parameters are $\theta=0.2$, $\gamma_{1}=0.15$, $(c_{L},c_{H})=(0.05,0.4)$, and $P\left(C=c_{H}\mid X=x\right)=\Phi\left(\tfrac{1}{2}(x_{1}-x_{2}-1)\right)$. The four alternatives are (i) serial correlation, $\rho=-0.4$, (ii) a second lag, $\gamma_{2}=-0.15$, (iii) $V\sim N(0.4,0.2^{2})$, and (iv) $V$ distributed mixed normal $\frac{1}{2}N(\frac{1}{2}-\mu,\sigma^{2})+\frac{1}{2}N(\frac{1}{2}+\mu,\sigma^{2})$ with $\mu=\varrho/\sqrt{12}$, $\sigma=\sqrt{1-\varrho^{2}}/\sqrt{12}$ and $\varrho=0.98$, which matches the mean and variance of the uniform distribution on $[0,1]$.

With this specification $E[ Y_t|Y^{t-1}=y^{t-1},X=x,C=c] = x_{t}\theta+c+\gamma_{1}y_{t-1} \subseteq [0,1]$ for every realization, so that first-differencing to produce moment equalities is justified under the null hypothesis. First-differencing \eqref{eq:MC DGP} gives   $E[\Delta Y_{t}-\Delta X_{t}\theta-\gamma_{1}\Delta Y_{t-1}\mid Y^{t-2},X,C]=0$, so $(\Delta X_{t},Y_{t-2})$ are valid instruments for $(\Delta X_{t},\Delta Y_{t-1})$. Using the resulting moment equations for each of the six covariate sequences produces 18 moment equalities. These are used to estimate $(\theta,\gamma_{1})$ by two stage GMM with the identity matrix as the initial weight matrix. The sample size is $n=5000$. The pseudo-true values $(\theta^{\ast},\gamma_{1}^{\ast})$ are the population limits of the GMM estimator. To illustrate the consequences of misspecification for objects of interest we also report average partial effects. The average partial effect of $X$ is
\begin{equation*}
APE^{X}=\frac{1}{T}\sum_{t=1}^{T}E\left[f_{V}\left(\theta X_{t}+C+\gamma_{1}Y_{t-1}+\gamma_{2}Y_{t-2}\right)\theta\right],
\end{equation*}
and the average partial effect of the lagged outcome is
\begin{equation*}
APE^{Y}=\frac{1}{T}\sum_{t=1}^{T}E\left[F_{V}\left(\theta X_{t}+C+\gamma_{1}+\gamma_{2}Y_{t-2}\right)-F_{V}\left(\theta X_{t}+C+\gamma_{2}Y_{t-2}\right)\right],
\end{equation*}
where $f_{V}$ is the density of $V$. Alongside each the range over $(t,x)$ of the corresponding conditional partial effects given $X=x$ is reported in brackets. Under the null both average effects equal the coefficients $APE^{X}=\theta$ and $APE^{Y}=\gamma_{1}$ and the conditional effects are constant at these values. Table \ref{tab:MC LP} reports the results.

\begin{table}[t]
\caption{Rejection frequencies (\%) for the dynamic LP model, $T=3$, $n=5000$, $\alpha=0.05$}\label{tab:MC LP}
\centering{}%
{\small
\begin{tabular}{lccccccc}
\toprule
DGP & Switchers (\%) & $\theta^{\ast}$ & $APE^{X}$ & $\gamma_{1}^{\ast}$ & $APE^{Y}$ & SF\tabularnewline
\midrule
LP null & 60.1 & 0.20 & 0.20 [0.20, 0.20] & 0.15 & 0.15 [0.15, 0.15] & 0.0\tabularnewline
Serial correlation, $\rho=-0.4$ & 70.8 & 0.20 & 0.20 [0.20, 0.20] & 0.12 & 0.15 [0.15, 0.15] & 93.2\tabularnewline
Second lag, $\gamma_{2}=-0.15$ & 63.3 & 0.21 & 0.20 [0.17, 0.20] & 0.17 & 0.15 [0.13, 0.15] & 95.6\tabularnewline
$N(0.4,0.2^{2})$ & 55.3 & 0.25 & 0.24 [0.11, 0.36] & 0.20 & 0.19 [0.09, 0.26] & 95.6\tabularnewline
Normal mixture, $\varrho=0.98$ & 66.9 & 0.23 & 0.23 [0.01, 0.54] & 0.15 & 0.11 [0.01, 0.18] & 87.8\tabularnewline
\bottomrule
\end{tabular}}
\par
\begin{minipage}[t]{0.95\columnwidth}%
{\footnotesize Notes: SF is the proposed support function test with the data-dependent choices of $(\eta,r)$ from Section \ref{tuning} and $B=999$ bootstrap draws. $(\theta^{\ast},\gamma_{1}^{\ast})$ are the population limits of the two-step GMM estimator using the 18 conditional first-difference moments. $APE^{X}$ and $APE^{Y}$ are the true average partial effects of $X_{t}$ and $Y_{t-1}$, and brackets give the range of the conditional partial effects over $(t,x)$. Rejection frequencies are based on $1001$ replications. Switchers is the percentage of units whose outcome changes over the panel.}%
\end{minipage}
\end{table}

The test controls size, with no rejections under the null in $1001$ replications, and has power between 88\% and 96\% against all four alternatives. The zero rejection frequency under the null indicates that the test is conservative in this design. The alternatives illustrate different channels through which misspecification matters. Under serial correlation the slope $\theta^{\ast}$ and both average partial effects are unaffected, but $\gamma_{1}^{\ast}=0.12$ is biased because $Y_{t-2}$ is no longer a valid instrument when $V_{t}$ is serially dependent. The test rejects with frequency 93\%.  Under the normal and mixture alternatives the average partial effects remain close to the coefficients, but the conditional partial effects vary widely across $(t,x)$, from $0.11$ to $0.36$ for $X$ under the normal alternative and from $0.01$ to $0.54$ under the mixture. The LP model imposes that these effects are constant, so its fitted partial effects are quite inaccurate for some groups even when the average is approximately correct. The test detects both alternatives with frequency above 87\%.

\section{Conclusion}\label{conclusion}
This paper provides novel specification tests for fixed effect panel models for binary response based on a collection of conditional moment inequalities that fully capture all of the models' observable implications. The conditional moment inequalities were derived from application of the support function to the insight that feasible conditional probabilities of outcomes given observable covariates must lie in the closure of the convex hull model-implied probabilities that condition on both covariates and the unobservable fixed effect. These conditional moment inequalities characterize the identified set of model parameters for all fixed effect binary response panel models characterized by Model BP, and the idea straightforwardly extends to other fixed effect models with discrete outcomes, and can allow for dynamics and multi-dimensional fixed effects as demonstrated in Appendix \ref{Generalization}. 

The paper focused on specification tests that feature a first step estimator of model parameters, focusing primarily on the fixed effects logit and linear probability models. The first step estimator, which is consistent under the null hypothesis, was incorporated in a test statistic that measured aggregate violations of the model-implied conditional moment inequalities. Use of the first stage estimator eases computation relative to moment inequalities tests that rely on a first-step set estimator, which is attractive for implementation, but it required overcoming the possible lack of differentiability of the inequalities in the model parameter. This was done by developing a bootstrap procedure to approximate quantiles of a statistic that provided a smooth relaxation of a first-step-estimator-dependent term in the expansion of the empirical test statistic. The test using these resulting bootstrap critical values was shown to achieve size control under the null hypothesis, while also being consistent against fixed alternatives. Monte Carlo experiments testing both the fixed effects logit and a dynamic linear probability successfully demonstrated both properties in a sequence of designs.
\newpage{}

\bibliographystyle{econometrica}
\bibliography{MyLibrary}

\appendix
\section{Generalized Model BP}\label{Generalization}
There are two essential features of model BP used in Theorem \ref{thm:IDset}. The first requirement is that $P(Y=y|X=x,C=c)$ is a known function of $(x,c)$ and a finite-dimensional parameter. The second is that the model imposes no restriction on the distribution of finite-dimensional $C$ given $X$. In any model with these two features, the identified conditional probability vector $p(x)$  lies in the closed convex hull of the model-implied probability vectors as $C$ ranges over its support. Moreover, this containment is equivalent to a continuum of conditional moment inequalities indexed by the unit sphere,  as in \eqref{eq:Theta_I}. This appendix provides two generalizations  of practical interest, namely dynamic models with lagged outcomes and  models with a multi-dimensional fixed effect. The proof of Theorem \ref{thm:IDset} then applies with $\pi$, $\Pi$ and $s$ replaced by the objects defined below.

Let $\mathcal{Y}=\{y^{0},y^{1},...,y^{J}\}$ denote the finite support of $Y$, let $\vartheta$ denote the finite-dimensional parameter of the model, and let $\mathcal{C}$ denote the support of the unobservable $C$, which may now be a subset of $\mathbb{R}^{d_{C}}$ with $d_{C}\geq1$. Suppose the model specifies,  for some known function $\pi$,
\begin{equation}\label{eq:gen pi}
P\left(Y=y\mid X=x,C=c\right)=\pi(y,x,c;\vartheta),\qquad y\in\mathcal{Y},
\end{equation}
and let $\pi(x,c;\vartheta)\equiv\left(\pi(y^{1},x,c;\vartheta),...,\pi(y^{J},x,c;\vartheta)\right)^{\prime}$. Define
\begin{equation}\label{eq:gen Pi s}
\Pi(x;\vartheta)\equiv\text{conv}\left(\overline{\left\{ \pi(x,c;\vartheta):c\in\mathcal{C}\right\} }\right),\qquad s(u,x;\vartheta)\equiv\sup_{c\in\mathcal{C}}u^{\prime}\pi(x,c;\vartheta),
\end{equation}
where the bar denotes closure in $\mathbb{R}^{J}$. Since the set $\{\pi(x,c;\vartheta):c\in\mathcal{C}\}$ is bounded, its closure is compact. Thus $\Pi(x;\vartheta)$ is a compact convex set and $s(u,x;\vartheta)$ is its support function. Let $m_{I}(W,u;\vartheta)\equiv u^{\prime}(\mathbf{1}[Y=y^{1}],...,\mathbf{1}[Y=y^{J}])^{\prime}-s(u,X;\vartheta)$. Then the set
\begin{equation*}
\tilde{\Theta}_{I}\equiv\left\{ \vartheta:E\left[m_{I}(W,u;\vartheta)\mid X=x\right]\leq0,\;\forall u\in\mathcal{U},\;\forall x\in\mathcal{X}\right\}
\end{equation*}
contains the identified set for $\vartheta$, and coincides with it when $F_{C|X}$ is allowed to place mass on limit points of the range of $c\mapsto\pi(x,c;\vartheta)$, and $c\mapsto\pi(x,c;\vartheta)$ is continuous on $\mathcal{C}$ for every $x$. The specification tests of Section \ref{sec:test} apply with $\theta$ replaced by $\vartheta$ and $\mathcal{U}$ the unit sphere in $\mathbb{R}^{J}$. The only computational change is that computing the support function now requires maximization over $d_{C}$ variables for each $(u,x)$.

\subsection{Dynamic Models}\label{subsec:gen dynamic}
 Suppose that outcomes depend on $p\geq1$ lags,
\begin{equation}\label{eq:dynamic model}
Y_{t}=\mathbf{1}\left[X_{t}\theta+\sum_{k=1}^{p}\gamma_{k}Y_{t-k}+C-V_{t}\geq0\right],\qquad t=1,...,T,
\end{equation}
where the pre-sample outcomes $Y^{0}\equiv(Y_{1-p},...,Y_{0})$ are observed, $V\equiv(V_{1},...,V_{T})$ is independent of $(C,X,Y^{0})$, and $V_{1},...,V_{T}$ are i.i.d. with known CDF $F_{V}$. The parameter is $\vartheta=(\theta,\gamma)$ with $\gamma=(\gamma_{1},...,\gamma_{p})^{\prime}$. The analysis now conditions on $(X,Y^{0})$ rather than just $X$ throughout. For an outcome history $y\in\{0,1\}^{T}$ write $y_{t-1:t-p}\gamma\equiv\sum_{k=1}^{p}\gamma_{k}y_{t-k}$. 
 Since $V_{t}$ is independent of   past outcomes given $(C,X,Y^{0})$, successive conditioning gives
\begin{equation}\label{eq:dynamic pi}
\pi(y,x,c;\vartheta)=\prod_{t=1}^{T}F_{V}\left(x_{t}\theta+y_{t-1:t-p}\gamma+c\right)^{y_{t}}\left(1-F_{V}\left(x_{t}\theta+y_{t-1:t-p}\gamma+c\right)\right)^{1-y_{t}}.
\end{equation}
Note that (\ref{eq:dynamic pi}) has the same   form as $\pi(y,q;F_V)$ in Section \ref{subsec: implications}, except that the index for pattern $y$ in period $t$ is shifted by $y_{t-1:t-p}\gamma$. The key difference from the static case is that the shift depends on the pattern $y$ through its lag history. With $\mathcal{C}=\overline{\mathbb{R}}$ and the endpoint values defined as limits, we have 
\begin{equation*}
\Pi(x;\vartheta)=\text{conv}\left(\left\{ \pi(x,c;\vartheta):c\in\overline{\mathbb{R}}\right\} \right),\qquad s(u,x;\vartheta)=\sup_{c\in\mathbb{R}}u^{\prime}\pi(x,c;\vartheta),
\end{equation*}
so evaluating the support function remains a one-dimensional maximization.  As for the first step, in  Model BP-FEL with lags, the first-step estimator can be the conditional likelihood estimator of \citet{honore2000panel} or the moment-based estimators of \citet{Honore/Weidner:25}. In Model BP-LP, it is the first-difference instrumental variables estimator described in Section \ref{subsec:MC LP}, which uses $Y_{t-2}$ as an instrument for $\Delta Y_{t-1}$. This estimator is valid under the null hypothesis because $V$ is serially independent. The simulations of Section \ref{subsec:MC LP} use this extension with $p=1$.

\subsection{Multi-Dimensional Fixed Effects}\label{subsec:gen multi}
Let the outcome in each period take one of $K_Y\geq2$ values, $Y_{t}\in\{0,1,...,K_Y-1\}$, determined by
\begin{equation}\label{eq:mnl model}
Y_{t}=\underset{k\in\{0,...,K_Y-1\}}{\arg\max}\;U_{kt},\qquad U_{kt}=X_{kt}\theta_{k}+C_{k}+V_{kt},\qquad U_{0t}=V_{0t},
\end{equation}
where $X_{kt}$ is the covariate vector for alternative $k$ in period $t$, $C\equiv(C_{1},...,C_{K_Y-1})^{\prime}$ is a vector of alternative-specific fixed effects, and $V\equiv(V_{kt})$ is independent of $(C,X)$, with $V_{kt}$ i.i.d. across $k$ and $t$ with known CDF $F_{V}$. The binary case corresponds to $K_Y=2$. When $F_{V}$ is the type I extreme value distribution, (\ref{eq:mnl model}) is the fixed effect multinomial logit model of \citet{Chamberlain:1980}. The outcome history $Y=(Y_{1},...,Y_{T})$ has $K_Y^{T}$ possible values, so that $J=K^{T}_Y-1$, and $\vartheta=(\theta_{1},...,\theta_{K_Y-1})$. By the independence of $V$ across $t$,
\begin{equation}\label{eq:mnl pi}
\pi(y,x,c;\vartheta)=\prod_{t=1}^{T}P_{V}\left(y_{t}\mid x_{t},c;\vartheta\right),\qquad P_{V}\left(k\mid x_{t},c;\vartheta\right)\equiv P\left(U_{kt}\geq U_{jt}\;\forall j\mid X=x,C=c\right),
\end{equation}
which in the extreme value case takes the form
\begin{equation*}
P_{V}\left(k\mid x_{t},c;\vartheta\right)=\frac{\exp(x_{kt}\theta_{k}+c_{k})}{1+\sum_{j=1}^{K_Y-1}\exp(x_{jt}\theta_{j}+c_{j})},\qquad\text{with }x_{0t}\theta_{0}+c_{0}\equiv0.
\end{equation*}
Here $\mathcal{C}=\mathbb{R}^{K_Y-1}$, and it follows from \eqref{eq:gen Pi s} that,
\begin{equation*}
\Pi(x;\vartheta)=\text{conv}\left(\overline{\left\{ \pi(x,c;\vartheta):c\in\mathbb{R}^{K_Y-1}\right\} }\right),\qquad s(u,x;\vartheta)=\sup_{c\in\mathbb{R}^{K_Y-1}}u^{\prime}\pi(x,c;\vartheta).
\end{equation*}
The closure is taken because the limits of $\pi(x,c;\vartheta)$ as $\lVert c\rVert\rightarrow\infty$ depend on the direction in which $c$ diverges. Hence, different from the scalar case,  there is no single pair of endpoint values. The closure collects all such limits, which corresponds to allowing $F_{C|X}$ to place mass on alternatives that are chosen with probability one in every period. Evaluation of the support function is now   maximization over $K_Y-1$ variables for each $(u,x)$. The objective is smooth and bounded but not concave in $c$, so a global optimization routine is required, although   the dimension $K_Y-1$ is typically small in applications. The conditional maximum likelihood estimator of \citet{Chamberlain:1980}, which conditions on the vector of alternative counts $\left(\sum_{t}\mathbf{1}[Y_{t}=k]\right)_{k=1}^{K_Y-1}$, serves as the first-step estimator of $\vartheta$ in the extreme value case.

\section{Proofs for Section \ref{sec:Model}}\label{Sec:proofModel}
\textbf{Proof of Theorem \ref{thm:IDset}.}
\begin{proof}
First it is shown that $\Theta_{I}\subseteq\tilde{\Theta}_{I}$. Let $x\in\mathcal{X}$ and $\theta\in\Theta_{I}$, so that $p(x)=\int_{\overline{\mathbb{R}}}\pi(x\theta+ c;F_{V})\text{d}F_{C|X}(c|x)$ for some $F_{C|X}(\cdot|x)\in\mathcal{F}_{C}$. The map $c\mapsto\pi(x\theta+ c;F_{V})$ is Borel measurable on $\overline{\mathbb{R}}$ and
\[
\int_{\overline{\mathbb{R}}}\left\Vert \pi(x\theta+ c;F_{V})\right\Vert \text{d}F_{C|X}(c|x)\leq1,
\]
so it is Bochner integrable with respect to $F_{C|X}(\cdot|x)$. By \citet{diestel_vector_1977} Chapter 2 Corollary 8,
\begin{equation}
p(x)=\int_{\overline{\mathbb{R}}}\pi(x\theta+ c;F_{V})\text{d}F_{C|X}(c|x)\in\overline{\Pi}(x;\theta).\label{eq:p(w)=000020in=000020H}
\end{equation}
By Theorem 13.1 in \citet{rockafellar_convex_2015}, (\ref{eq:p(w)=000020in=000020H}) holds if and only if
\[
\sup_{u\in\mathcal{U}}\left(u^{\prime}p(x)-s(u,x;\theta)\right)\leq0,
\]
or equivalently $E\left[\left.m_{I}(W,u;\theta)\right|X=x\right]\leq0$ for all $u\in\mathcal{U}$. Thus $\theta\in\tilde{\Theta}_{I}$.

Second, it is shown that if $F_{V}$ is continuous then $\tilde{\Theta}_{I}\subseteq\Theta_{I}$. Let $\theta\in\tilde{\Theta}_{I}$ and $x\in\mathcal{X}$. Then $E\left[m_{I}(W,u;\theta)|X=x\right]\leq0$ for all $u\in\mathcal{U}$, so $p(x)\in\overline{\Pi}(x;\theta)$ by Theorem 13.1 in \citet{rockafellar_convex_2015}.  Because $F_{V}$ is continuous, $c\mapsto\pi(x\theta+ c;F_{V})$ is continuous on the compact set $\overline{\mathbb{R}}$, with the endpoint values $\pi(x\theta\pm\infty;F_{V})$ defined as limits, so the set $\{\pi(x\theta+c;F_V):c\in\overline{\mathbb{R}}\}$ is compact. By \citet{Aliprantis/Border:06} Corollary 5.33, the convex hull of a compact subset of a finite-dimensional vector space is compact, so $\Pi(x;\theta)$ is compact, $\overline{\Pi}(x;\theta)=\Pi(x;\theta)$ and $p(x)\in\Pi(x;\theta)$. By Carath\'{e}odory's theorem (\citet{rockafellar_convex_2015} Theorem 17.1), there exist $(\lambda_{1},...,\lambda_{J+1})\in[0,1]^{J+1}$ with $\sum_{j=1}^{J+1}\lambda_{j}=1$ and $c_{1}^{\ast},...,c_{J+1}^{\ast}\in\overline{\mathbb{R}}$ such that
\[
p(x)=\sum_{j=1}^{J+1}\lambda_{j}\pi(x\theta+c_{j}^{\ast};F_{V}).
\]
Let $F_{C|X}(\cdot|x)\in\mathcal{F}_{C}$ put mass $\lambda_{j}$ on $c_{j}^{\ast}$ for $j=1,...,J+1$. Then
\[
P\left(Y=y|X=x\right)=\int_{\overline{\mathbb{R}}}\pi(y,x\theta+ c;F_{V})\text{d}F_{C|X}(c|x)
\]
for $y\in\{y^{1},...,y^{J}\}$, and also for $y^{0}$ because both sides sum to one over $\mathcal{Y}$. Hence $\theta\in\Theta_{I}$.
\end{proof}

\section{Proofs for Section \ref{sec:Theoretical-Results}}
The first subsection of this Appendix introduces a penalized supremum in place of an embedded maximization in $A_n(u,g;\hat\theta,\theta_F)$ to obtain the sufficiently smooth replacement $A^{\star}_n(u,g;\hat\theta,\theta_F)$ for distributional approximation via the bootstrap, as described informally in Section \ref{subsec:plug-in}. Appendix \ref{Sec: Appendix Notation} defines further notation and Appendix \ref{Sec: Appendix Inference Proofs} then provides proofs of Theorems in Section \ref{sec:Theoretical-Results} and supporting lemmas. Throughout the appendix, the uniform specification of $F_{V}$ in Model BP-LP is referred to as Assumption \ref{assu:fV=LP}.
\begin{assumptionprime}{1'}
\label{assu:fV=LP}$F_{V}(v)=\max\{0,\min\{v,1\}\}$.
\end{assumptionprime}
\subsection{Penalized Supremum}\label{app:penalized}
Under Assumption \ref{assu:F_U}, recall that  $\nabla\pi(x\theta+c(x\theta,u) )$ is not continuous in $\theta$, so neither is 
\begin{equation}\label{psi term}
\psi(x,\xi,u,\theta)\equiv  	u^{\prime}\nabla\pi(x\theta+c(x\theta,u) )x\xi\text{.} 
\end{equation}
Let $\overline{\psi}$ denote the penalized supremum
\begin{equation}
	\overline{\psi}(x,\xi,u,\theta) \equiv\sup_{c\in\mathbb{R}}\left[u^{\prime}\nabla\pi(x\theta+c )x\xi-\lambda_{\eta}(c,x,\xi,u,\theta)\right]\label{eq:phi_Logit}
\end{equation}
where
\begin{align}
\lambda_{\eta}(c,x,\xi,u,\theta) & \equiv\frac{4M(x,\xi)}{\eta}\left[s(u,x;\theta)-u^{\prime}\pi(x\theta+c )-\eta/2\right]_{+}\nonumber \\
M(x,\xi) & \equiv C_{\Pi}\left\Vert x\xi\right\Vert ,\qquad C_{\Pi}\equiv\sup_{q}\left\Vert \nabla\pi(q)\right\Vert \text{,}\nonumber 
\end{align}
and $\eta > 0$ is the tuning parameter in (\ref{eq:C_eta}).  Lemma \ref{lem:penalized} below shows that $\overline{\psi}$ gives an upper bound for $\psi$ and is Lipschitz continuous in $(u,\xi)$ and in $\theta$. Let $\iota_{m}$ denote the $m$-dimensional vector of ones, let $\Xi\equiv\{\xi\in\mathbb{R}^{K}:\lVert\xi\rVert=1\}$ denote the unit sphere in $\mathbb{R}^{K}$, and fix an arbitrary $\xi_{0}\in\Xi$.

\begin{lem}
\label{lem:penalized}Suppose Assumption \ref{assu:F_U} holds. 
\begin{enumerate}
\item \label{enu:(Sandwich)-}(Sandwich) ${\displaystyle \sup_{c\in\mathcal{C}_{\eta/2}(x,u,\theta)}u^{\prime}\nabla\pi(x\theta+c )x\xi\leq\overline{\psi}(x,\xi,u,\theta) \leq\sup_{c\in\mathcal{C}_{\eta}(x,u,\theta)}u^{\prime}\nabla\pi(x\theta+c )x\xi.}$ 
\item \label{enu:(Lipschitz)--is}(Lipschitz in $(u,\xi)$) $\overline{\psi}(x,\xi,u,\theta)$
is Lipschitz in $(u,\xi)$ on $\mathcal{U}\times\Xi$ with constant
\[
\sqrt{2}\bigl(1+\tfrac{8}{\eta}\bigr)\sup_{q}\left\Vert \nabla\pi(q)\right\Vert \left\Vert x\right\Vert .
\]
\item \label{enu:(Lipschitz-in-theta)}(Lipschitz in $\theta$) $\overline{\psi}(x,\xi,u,\theta)$
is Lipschitz in $\theta$ on $\Theta$ with constant $L\|x\|^{2}$
for some $L<\infty$ that only depends on $\eta$, $T$, $J$,
$M_{V}$ and $L_{V}$. 
\end{enumerate}
\end{lem}

For $\upsilon\in\mathbb{R}^{K}$ define
\begin{equation*}
\bar{A}_n^{\star}(u,g;\upsilon)\equiv \bar{A}_n^{\star}(u,g)(\upsilon)\equiv\lVert\upsilon\rVert \frac{1}{n}\sum_{i=1}^{n}g(X_{i})\overline{\psi}(X_{i},\upsilon/\lVert\upsilon\rVert,u,\hat\theta)\text{ if }\upsilon\neq0,\qquad\bar{A}_n^{\star}(u,g;0)\equiv0,
\end{equation*}
which is the correction term $A_n^{\star}$ of Section \ref{Section: FELTest},  evaluated as in the bootstrap statistic \eqref{eq:T_n^b} at $\hat{\theta}$ and in the direction $\upsilon=\sqrt{n}(\hat{\theta}-\hat{\theta}^{*})$, with the supremum over $\mathcal{C}_{\eta}(X_{i},u,\hat{\theta})$ replaced by the penalized supremum $\overline{\psi}$. Let $\underline{T}_{n}^{*}$ and $\underline{c}^*_{n,1-\alpha}$ be the bootstrap statistic and critical value defined in Section \ref{sec: bootstrap procedure} with $A_n^\star$ replaced by
\begin{equation}\label{Abarnstar definition}
\bar{A}_n^{\star}(u,g;\hat{\theta}^*,\hat\theta ) \equiv \bar{A}_n^{\star}\bigl(u,g;\sqrt{n}(\hat\theta-\hat{\theta}^*)\bigr).
\end{equation}
By Lemma \ref{lem:penalized}.\ref{enu:(Sandwich)-} (Lemma \ref{lem:LP}.\ref{enu:(Sandwich)LP} in the LP case) applied with $\xi\equiv \upsilon/\lVert\upsilon\rVert$ and $\upsilon=\sqrt{n}(\hat{\theta}-\hat{\theta}^{*})$, $\bar{A}_n^\star(u,g;\hat{\theta}^*,\hat{\theta})\leq A^\star_n(u,g,\eta;\hat{\theta}^*,\hat{\theta})$, thus $\underline{T}_{n}^{*}\leq T_{n}^{*}$ and  $\underline{c}^*_{n,1-\alpha}\leq c^{*}_{n,1-\alpha}$. Hence $P_{F}(T_{n}>c^{*}_{n,1-\alpha})\leq P_{F}(T_{n}>\underline{c}^*_{n,1-\alpha})$, and it suffices to prove Theorem \ref{thm:size} with $\underline{c}^*_{n,1-\alpha}$ in place of $c^{*}_{n,1-\alpha}$. This reduction does not apply to Theorem \ref{thm:consistency}, the proof of which bounds $c^{*}_{n,1-\alpha}$ directly (see Step 3 of the proof).

Similarly, for the LP case, let 
\begin{align}
\overline{\psi}_{r}(x,\xi,u,\theta) & \equiv\sup_{c\in\mathbb{R}}\left[D_{r}^{\circ}(c,x,\xi,u,\theta)-\lambda_{\eta}(c,x,\xi,u,\theta)\right]\label{eq:phi_LP}
\end{align}
where $\lambda_{\eta}$ is the penalty defined below \eqref{eq:phi_Logit}, now with $M(x,\xi)\equiv C_{\Pi}\|x\xi\|$ and $C_{\Pi}\equiv\sqrt{T+1}$.
The constant $\sqrt{T+1}$ is $\sup_{q\in\mathbb{R}^{T},a\in[0,1]^{T}}\|\Pi_{a}(q)\|$
from Lemma \ref{enu:sqrt(T+1)bd}.\ref{enu:sqrt(T+1)1} for $T\geq2$,
so $\left|D_{r}^{\circ}(c,x,\xi,u,\theta)\right|\leq M(x,\xi)$ for
every $r\in[0,1/2)$. 

\begin{lem}
\label{lem:LP}Suppose $F_V(\cdot)=\max\{0,\min\{\cdot,1\}\}$.
Let $\mathcal{C}_{\eta}(x,u,\theta)$ be defined as in (\ref{eq:C_eta}),
and let $r\in[0,1/2)$. Then:
\begin{enumerate}
\item \label{enu:(Sandwich)LP}(Sandwich) ${\displaystyle \sup_{c\in\mathcal{C}_{\eta/2}(x,u,\theta)}D_{r}^{\circ}(c,x,\xi,u,\theta)\leq\overline{\psi}_{r}(x,\xi,u,\theta)\leq\sup_{c\in\mathcal{C}_{\eta}(x,u,\theta)}D_{r}^{\circ}(c,x,\xi,u,\theta).}$ 
\item \label{enu:(Lipschitz)LP}(Lipschitz) $\overline{\psi}_{r}(x,\xi,u,\theta)$
is Lipschitz in $(u,\xi)$ on $\mathcal{U}\times\Xi$ with constant
\[
\sqrt{2}\bigl(1+\tfrac{8}{\eta}\bigr)\sqrt{T+1}\left\Vert x\right\Vert .
\]
\end{enumerate}
\end{lem}

\subsection{Notation}\label{Sec: Appendix Notation}

For a vector or matrix $A$, let $|A|$ denote the matrix whose entries
are the absolute values of the corresponding entries of $A$. For
a vector $A$, let $||A|| \equiv \sqrt{A^{\prime}A}$ be the Euclidean norm,
and for a matrix $A$, let $||A|| \equiv \sup_{||x||=1}||Ax||$ denote the
spectral norm. For two matrix-valued covariance kernels $h_{2},\tilde{h}_{2}$ on $(\mathcal{U}\times\mathcal{G})^{2}$, let $d(h_{2},\tilde{h}_{2})\equiv\sup_{((u,g),(\tilde{u},\tilde{g}))\in(\mathcal{U}\times\mathcal{G})^{2}}\lVert h_{2}(u,g,\tilde{u},\tilde{g})-\tilde{h}_{2}(u,g,\tilde{u},\tilde{g})\rVert$ denote the metric used in Theorem \ref{thm:size}.

The proofs use the notation of Section \ref{sec:test}, with two conventions. First, bootstrap quantities are indexed by the sample size $n$ rather than by the bootstrap replication $b$: $\hat{\theta}^{*}$ and $T_{n}^{*}$ stand for $\hat{\theta}_{b}^{*}$ and $T_{n,b}^{*}$, $\bar{m}_{I}^{*}(u,g;\theta)$ and $\bar{m}_{E}^{*}(\theta)$ denote the bootstrap sample averages of $m_{I}(W_{i,b}^{*},u,g;\theta)$ and $m_{E}(W_{i,b}^{*};\theta)$, and $\nu_{I,n}^{*}(u,g)$ stands for $\nu_{I,b}^{*}(u,g)$ in (\ref{eq:v^n}). Second,  $P^{*}$ and $E^{*}$ denote probability and expectation under the bootstrap distribution conditional on the data.

Let 
\begin{align*}
\sigma_{F}^{2}(u,g) & \equiv E_{F}\left[m_{I}(W_{i},u,g;\theta_{F})^{2}\right]-\left(E_{F}\left[m_{I}(W_{i},u,g;\theta_{F})\right]\right)^{2}\\
M_{E,F} & \equiv E_{F}\left[\frac{\partial m_E(W_{i};\theta_{F})}{\partial\theta^{\prime}}\right]
\end{align*}
By Lemma \ref{lem:Tn=000020bd}, an asymptotic upper bound of $T_{n}$
can be written as 
\begin{align}
\bar{T}_{n,F} \equiv \sup_{u\in\mathcal{U}} & \int_{\mathcal{G}}\frac{\left[\nu_{I,n,F}(u,g)+h_{1,n,F}(u,g)+A_{h_{3,F}}(u,g)(h_{4,F}\nu_{E,n,F})\right]_{+}^{2}}{\sigma_{F}^{2}(u,g)+\varepsilon}\text{d}Q(g),\label{eq:T_n,F=000020bar}
\end{align}
where $\nu_{I,n,F}(u,g)$ and $\nu_{E,n,F}$ are defined
in (\ref{eq:nu=000020def}), 
\begin{align*}
h_{1,n,F}(u,g) & \equiv n^{1/2}E_{F}\left[m_{I}(W_{i},u,g;\theta_{F})\right]\\
h_{3,F}(u,g)(\xi) &  \equiv E_{F}\left[g(X_{i})\overline{\psi}(X_{i},\xi,u,\theta_{F})\right]\\
h_{4,F} &  \equiv \left[M_{E,F}^{\prime}\Lambda_{F}M_{E,F}\right]^{-1}M_{E,F}^{\prime}\Lambda_{F}\\
A_{h_{3}}(u,g;\upsilon) &  \equiv \begin{cases}
\left\Vert \upsilon\right\Vert h_{3}(u,g)\left(\upsilon/\left\Vert \upsilon\right\Vert \right) & \text{if }\left\Vert \upsilon\right\Vert \neq0\\
0 & \text{if }\left\Vert \upsilon\right\Vert =0
\end{cases}
\end{align*}
Let $\bar{T}_{n,F}^{*}$ be a bootstrap analog of $\bar{T}_{n,F}$,
\begin{equation}
\bar{T}_{n,F}^{*} \equiv \sup_{u\in\mathcal{U}}\int_{\mathcal{G}}\frac{\left[\nu_{I,n}^{*}(u,g)+\bar{\varphi}_{n}(u,g)+A_{h_{3,F}}(u,g)\left(h_{4,F}\nu_{E,n}^{*}\right)\right]_{+}^{2}}{\sigma_{h_{2,F}}^{2}(u,g)+\varepsilon}\text{d}Q(g)\label{eq:T=000020bar=000020b}
\end{equation}
with $\nu_{I,n}^{*}(u,g)$ defined in (\ref{eq:v^n}) and 
\begin{equation}
\nu_{E,n}^{*} \equiv \sqrt{n}\left(\bar{m}_{E}^{*}(\hat{\theta})-\bar{m}_{E}(\hat{\theta})\right).\label{eq:v^*=000020theta}
\end{equation}
 Let
\[
h_{n,F} \equiv (h_{1,n,F}(u,g),h_{-1,F}),\;\quad h_{-1,F} \equiv (h_{2,F},h_{3,F},h_{4,F}).
\]
Next, we define the asymptotic analog of $\bar{T}_{n,F}$ 
\begin{align}
\bar{T}(h) & \equiv\sup_{u\in\mathcal{U}}\int_{\mathcal{G}}\frac{\left[\nu_{I,h_{2}}(u,g)+h_{1}(u,g)+A_{h_{3}}(u,g;h_{4}\nu_{E,h_{2}})\right]_{+}^{2}}{\sigma_{h_{2}}^{2}(u,g)+\varepsilon}\text{d}Q(g),\label{eq:T(h)}
\end{align}
where $\left\{ (\nu_{I,h_{2}}(u,g),\nu_{E,h_{2}}):(u,g)\in\mathcal{U}\times\mathcal{G}\right\} $
is a mean zero $\mathbb{R}^{d+1}$-valued Gaussian process with covariance
kernel $h_{2}(\cdot,\cdot)$ on $(\mathcal{U}\times\mathcal{G})^{2}$,
$h_{1}(\cdot)$ is a function from $\mathcal{U}\times\mathcal{G}$
to $\mathbb{R}\cup\{-\infty\}$, and 
\[
\sigma_{h_{2}}^{2}(u,g)\equiv\left[h_{2}((u,g),(u,g))\right]_{11}.
\]
The sample paths of the Gaussian process $\nu_{h_{2}}(\cdot)$ are
bounded and uniformly $\rho$-continuous a.s. Let $cv_{0}(h,1-\alpha)$
denote the $1-\alpha$ quantile of $\bar{T}(h)$. For a function $\varphi\leq0$ on $\mathcal{U}\times\mathcal{G}$, $cv_{0}(\varphi,h_{-1},1-\alpha)$ denotes $cv_{0}(h,1-\alpha)$ with $h=(\varphi,h_{-1})$, that is, with $h_{1}$ replaced by $\varphi$.

The pseudo-metric $\rho$ on $\mathcal{U}\times\mathcal{G}$ is a
pseudo-metric commonly used in the empirical process literature:
\[
\rho^{2}(u,g,\tilde{u},\tilde{g})\equiv\text{tr}\left(h_{2}(u,g,u,g)-h_{2}(u,g,\tilde{u},\tilde{g})-h_{2}(\tilde{u},\tilde{g},u,g)+h_{2}(\tilde{u},\tilde{g},\tilde{u},\tilde{g})\right).
\]
In the LP case, where Assumption \ref{assu:F_U} is replaced with
Assumption \ref{assu:fV=LP}, the proofs use 
\[
h_{3,F}(u,g)(\xi) \equiv E_{F}\left[g(X_{i})\overline{\psi}_{r/2}(X_{i},\xi,u,\theta_{F})\right]
\]
where $\bar{A}^\star_{n}$ uses the $\overline{\psi}_{r}$ defined in (\ref{eq:phi_LP}).
In Lemmas that use only the Lipschitz property of $F_{V}$, set $M_{V}=1$. 

For a set $S\subseteq\mathbb{R}^{n}$ and $\epsilon>0$, the packing
number $D(\epsilon,S)$ is the largest $m$ for which there exist
$s_{1},\dots,s_{m}\in S$ with $\left\Vert s_{k}-s_{l}\right\Vert >\epsilon$
for all $k\neq l$. For vectors $\alpha,v\in\mathbb{R}^{n}$, $\alpha\odot v$
denotes the coordinatewise product, and for $S\subseteq\mathbb{R}^{n}$,
$\alpha\odot S=\{\alpha\odot v:v\in S\}$. Following \cite{Pollard:90} 
Definition 7.9 and AS13, a triangular array of functions $\{f_{n,i}(\tau):\tau\in\mathcal{T},\,i\leq n,\,n\geq1\}$
is manageable with respect to the envelopes $\{F_{n,i}:i\leq n,n\geq1\}$,
where $|f_{n,i}(\tau)|\leq F_{n,i}$ for all $\tau$, if there is
a deterministic function $\lambda$ on $(0,1]$ with $\int_{0}^{1}\sqrt{\log\lambda(\zeta)}\,d\zeta<\infty$
such that, for all $n$, all $\zeta\in(0,1]$ and all $\alpha\in[0,\infty)^{n}$,
\[
D\left(\zeta\left\Vert \alpha\odot F_{n}\right\Vert ,\alpha\odot\mathcal{F}_{n}\right)\leq\lambda(\zeta),\qquad\mathcal{F}_{n}\equiv\left\{ (f_{n,i}(\tau))_{i\leq n}:\tau\in\mathcal{T}\right\} ,
\]
where $F_{n}=(F_{n,1},\dots,F_{n,n})^{\prime}$. When $f_{n,i}$ is
vector-valued, the requirement is imposed coordinate wise.

\begin{defn}
\label{def:SubSeq=000020h2}$\text{SubSeq}(h_{2})$: $\text{SubSeq}(h_{2})$
is the set of subsequences $\left\{ F_{a_{n}}:n\geq1\right\} $, where
$\{a_{n}\}$ is some subsequence of $\{n\}$ for which 
\[
\lim_{n\rightarrow\infty}d\left(h_{2,F_{a_{n}}},h_{2}\right)=0.
\]
\end{defn}

\subsection{Proofs}\label{Sec: Appendix Inference Proofs}

\textbf{Proof of Theorem \ref{thm:size}.}
\begin{proof}
Note that for $\epsilon\in(0,\tau)$, we have 
\begin{align*}
 & \limsup_{n\rightarrow\infty}\sup_{F\in\mathcal{F}_{0},h_{2,F}\in\mathcal{H}_{2,cpt}}P_{F}\left(T_{n}>c_{n,1-\alpha}^{*}\right)\\
\leq & \limsup_{n\rightarrow\infty}\sup_{F\in\mathcal{F}_{0},h_{2,F}\in\mathcal{H}_{2,cpt}}P_{F}\left(T_{n}>cv_{0}(h_{n,F},1-\alpha+\epsilon)+\epsilon\right)\\
 & +\limsup_{n\rightarrow\infty}\sup_{F\in\mathcal{F}_{0},h_{2,F}\in\mathcal{H}_{2,cpt}}P_{F}\left(cv_{0}(h_{n,F},1-\alpha+\epsilon)+\epsilon>cv_{0}(\bar{\varphi}_{n},h_{-1,F},1-\alpha+\epsilon)+\epsilon\right)\\
 & +\limsup_{n\rightarrow\infty}\sup_{F\in\mathcal{F}_{0},h_{2,F}\in\mathcal{H}_{2,cpt}}P_{F}\left(cv_{0}(\bar{\varphi}_{n},h_{-1,F},1-\alpha+\epsilon)+\epsilon\geq c_{n,1-\alpha}^{*}\right).
\end{align*}
The first term is bounded by $\alpha$ by Lemma \ref{lem:Tn=000020<cv0=000020h},
since quantiles are nondecreasing in the level and hence $cv_{0}(h_{n,F},1-\alpha+\epsilon)\geq cv_{0}(h_{n,F},1-\alpha)$.
The second term is zero by Lemma \ref{lem:cv=000020xi=000020h1} applied
with level $p=1-\alpha+\epsilon$. The third term is zero by Lemma
\ref{lem:cv=000026>cv0=000020xi=000020}. 
\end{proof}
\noindent\textbf{Proof of Theorem \ref{thm:consistency}.}
\begin{proof}
Throughout this proof, $F$ is fixed, all limits are as $n\rightarrow\infty$.
$o_{p}(1)$ and $O_{p}(1)$ refer to the joint law of the data and
the bootstrap draws. We provide proof under Assumption \ref{assu:F_U}.  The proof under Assumption \ref{assu:fV=LP} follows the same argument,
with $M_V=1$ and the Jacobian expression in $A_n^\star$ replaced by
$D_r^\circ$, and using Lemma \ref{lem:LP}.\ref{enu:(Sandwich)LP}
in place of Lemma \ref{lem:penalized}.\ref{enu:(Sandwich)-}.  

\noindent\underline{Step 1}: We show that $T_{F}>0$ where
\[
T_{F}\equiv\sup_{u\in\mathcal{U}}\int_{\mathcal{G}}\frac{\left[E_{F}\left[m_{I}(W,u,g;\theta_{F})\right]\right]_{+}^{2}}{\sigma_{F}^{2}(u,g)+\varepsilon}\text{d}Q(g).
\]
Since $\theta_{F}\not\in\tilde{\Theta}_{I}$, there is $u_{0}\in\mathcal{U}$
such that the set $\mathcal{B}=\left\{ x\in\mathcal{X}:E_{F}\left[\left.m_{I}(W,u_{0};\theta_{F})\right|X=x\right]>0\right\} $
has $P_{F}(X\in\mathcal{B})>0$. Therefore, there is $g_{0}\in\mathcal{G}$
with 
\[
E_{F}\left[m_{I}(W,u_{0},g_{0};\theta_{F})\right]=E_{F}\left[g_{0}(X)E_{F}\left[\left.m_{I}(W,u_{0};\theta_{F})\right|X\right]\right]>0.
\]
To see this, if $\mathcal{X}$ is finite, pick $x_{0}\in\mathcal{B}$
with $P_{F}(X=x_{0})>0$ and let $g_{0}=\boldsymbol{1}[X=x_{0}]$.
Otherwise, when $\mathcal{G}=\mathcal{G}_{c-cube}$, the existence of $g_0$ follows from Assumption CI
of AS13, and Assumption
CI holds for $\mathcal{G}_{c-cube}$ by AS13 Lemma 3. The moment condition
required by Assumption CI holds because $\left|m_{I}\right|\leq2$.
Since $\left|m_{I}\right|\leq2$, $\sigma_{F}^{2}(u,g)\leq4$
for all $(u,g)$, and therefore
\[
T_{F}\geq Q(\{g_{0}\})\frac{\left(E_{F}\left[m_{I}(W,u_{0},g_{0};\theta_{F})\right]\right)^{2}}{4+\varepsilon}>0.
\]
\noindent\underline{Step 2}: We show  $n^{-1}T_{n}-T_{F}=o_{p}(1)$. By Lemma \ref{lem:hat=000020theta=000020dist} applied with $F_n=F$,
$\hat{\theta}-\theta_{F}=o_{p}(1)$. By the uniform law of large numbers
established in the proof of Lemma \ref{lem:nu=000020conv=000020d}.\ref{enu:signahat=000020conv}
(AS13 Lemma E2 applied to the manageable array $\{m_{I}(W_{i},u,g;\theta)\}$
indexed by $(u,g,\theta)\in\mathcal{U}\times\mathcal{G}\times\Theta$),
\[
\sup_{(u,g,\theta)\in\mathcal{U}\times\mathcal{G}\times\Theta}\left|\bar{m}_{I}(u,g;\theta)-E_{F}\left[m_{I}(W,u,g;\theta)\right]\right|\xrightarrow{p}0.
\]
By Lemma \ref{lem:Lip_pi}.\ref{enu:mDelta=000020-=000020mDelta}
and $g\in[0,1]$, the map $\theta\mapsto E_{F}[m_{I}(W,u,g;\theta)]$
is Lipschitz with constant $\sqrt{TJ}M_{V}E_{F}\left\Vert X\right\Vert $
for all $(u,g)$. Hence 
\begin{align*}
 & \sup_{(u,g)\in\mathcal{U}\times\mathcal{G}}\left|\bar{m}_{I}(u,g;\hat{\theta})-E_{F}[m_{I}(W,u,g;\theta_{F})]\right|\\
  \leq&\sup_{(u,g,\theta)\in\mathcal{U}\times\mathcal{G}\times\Theta}\left|\bar{m}_{I}(u,g;\theta)-E_{F}[m_{I}(W,u,g;\theta)]\right|\\
  &+\sup_{(u,g)\in\mathcal{U}\times\mathcal{G}}\left|E_{F}[m_{I}(W,u,g;\hat{\theta})]-E_{F}[m_{I}(W,u,g;\theta_{F})]\right|\\
  \leq & o_{p}(1)+\sqrt{TJ}M_{V}E_{F}\left\Vert X\right\Vert \left\Vert \hat{\theta}-\theta_{F}\right\Vert =o_{p}(1).
\end{align*}
Similarly, Lemma \ref{lem:nu=000020conv=000020d}.\ref{enu:sigmahat=000020hat=000020conv}
with $F_{n}=F$ gives $\sup_{(u,g)}\left|\hat{\sigma}_{n}^{2}(u,g;\hat{\theta})-\sigma_{F}^{2}(u,g)\right|=o_{p}(1)$,
because $\hat{\sigma}_{n}^{2}(u,g;\hat{\theta})$ and $\sigma_{F}^{2}(u,g)$
are the $(1,1)$ element of $\hat{h}_{2,n}(u,g,u,g;\hat{\theta})$
and $h_{2,F}(u,g,u,g)$. For reals $a_{n},a$ with $\left|a_{n}\right|,\left|a\right|\leq2$
and $s_{n},s\geq0$,
\[
\left|\frac{[a_{n}]_{+}^{2}}{s_{n}+\varepsilon}-\frac{[a]_{+}^{2}}{s+\varepsilon}\right|\leq\frac{\left|[a_{n}]_{+}^{2}-[a]_{+}^{2}\right|}{\varepsilon}+[a]_{+}^{2}\frac{\left|s_{n}-s\right|}{\varepsilon^{2}}\leq\frac{4\left|a_{n}-a\right|}{\varepsilon}+\frac{4\left|s_{n}-s\right|}{\varepsilon^{2}}.
\]
Therefore 
\begin{align*}
\left|n^{-1}T_{n}-T_{F}\right|\leq & \frac{4}{\varepsilon}\sup_{(u,g)\in\mathcal{U}\times\mathcal{G}}\left|\bar{m}_{I}(u,g;\hat{\theta})-E_{F}\left[m_{I}(W,u,g;\theta_{F})\right]\right|\\
 & +\frac{4}{\varepsilon^{2}}\sup_{(u,g)\in\mathcal{U}\times\mathcal{G}}\left|\hat{\sigma}_{n}^{2}(u,g;\hat{\theta})-\sigma_{F}^{2}(u,g)\right|=o_{p}(1).
\end{align*}

\noindent\underline{Step 3}: $n^{-1}c_{n,1-\alpha}^{*}=o_{p}(1)$. Since $\bar{\varphi}_{n}\leq0$,
the denominators in (\ref{eq:T_n^b}) are at least $\varepsilon$,
and $[a+b]_{+}^{2}\leq2a^{2}+2b^{2}$. Denote $A_{n}^{\star}(u,g)(\upsilon)$ for the bootstrap correction term in (\ref{eq:T_n^b})  as a function of the direction $\upsilon$, so that $A_{n}^{\star}(u,g,\eta;\hat{\theta}^{*},\hat{\theta})=A_{n}^{\star}(u,g)(\sqrt{n}(\hat{\theta}-\hat{\theta}^{*}))$,
\begin{equation}
T_{n}^{*}\leq\frac{2}{\varepsilon}\sup_{(u,g)\in\mathcal{U}\times\mathcal{G}}\left|\nu_{I,n}^{*}(u,g)\right|^{2}+\frac{2}{\varepsilon}\sup_{(u,g)\in\mathcal{U}\times\mathcal{G}}\left|A^\star_{n}(u,g)\left(\sqrt{n}(\hat{\theta}-\hat{\theta}^{*})\right)\right|^{2}.\label{eq:Tn*Op1}
\end{equation}
For the second term, Lemma \ref{enu:sqrt(T+1)bd}.\ref{enu:sqrt(T+1)2} gives $\left| u^\prime \nabla\pi(x\theta+c)x\xi\right|\leq\sqrt{T+1}M_{V}\left\Vert x\right\Vert $ for all $c$ and all unit vectors $u$ and $\xi$,
so that for every $\upsilon\in\mathbb{R}^{K}$, 
\[
\sup_{(u,g)\in\mathcal{U}\times\mathcal{G}}\left|A^\star_{n}(u,g)(\upsilon)\right|\leq\left\Vert \upsilon\right\Vert \sqrt{T+1}M_{V}\frac{1}{n}\sum_{i=1}^{n}\left\Vert X_{i}\right\Vert .
\]
By Assumption \ref{assu:F}.\ref{enu:Ex}, $n^{-1}\sum_{i}\left\Vert X_{i}\right\Vert =O_{p}(1)$.
Moreover, $\hat{\theta}^{*}-\hat{\theta} = o_{p}(1)$
by Lemma \ref{lem:nu*}, applied with $F_n=F$, so that
\[
\frac{1}{n}\sup_{(u,g)\in\mathcal{U}\times\mathcal{G}}\left|A_n^{\star}(u, g)\left(\sqrt{n}\left(\hat{\theta}-\hat{\theta}^*\right)\right)\right|^2 \leq(T+1) M_V^2\left\|\hat{\theta}-\hat{\theta}^*\right\|^2\left(\frac{1}{n} \sum_{i=1}^n\left\|X_i\right\|\right)^2=o_p(1) .
\]
Therefore the second term in (\ref{eq:Tn*Op1}) is $o_p(n)$.

For the first term, Let $S=\sup_{(u,g)\in\mathcal{U}\times\mathcal{G}}\left|\nu_{I,h_{2,F}}(u,g)\right|$,
$S_{n}^{*}=\sup_{(u,g)\in\mathcal{U}\times\mathcal{G}}\left|\nu_{I,n}^{*}(u,g)\right|$,
we show that $S_{n}^{*}=O_{p}(1)$. It suffices to show that for every
$z>0$ that is a continuity point of the distribution of $S$, 
\begin{equation}
\lim_{n\rightarrow\infty}P(S_{n}^{*}>z)=P(S>z),\label{eq:S_n*}
\end{equation}
because $P(S>z)\rightarrow0$ as $z\rightarrow\infty$. Fix such a
$z$. It is enough to show that every subsequence of $\{n\}$ has
a further subsequence $\{a_{n}\}$ along which $P(S_{a_{n}}^{*}>z)\rightarrow P(S>z)$.
Given a subsequence, Lemma \ref{lem:nu=000020conv=000020d}.\ref{enu:sigmahat=000020hat=000020conv}
gives $d(\hat{h}_{2,n}(\cdot;\hat{\theta}),h_{2,F})\xrightarrow{p}0$,
and, as in the proof of Lemma \ref{lem:cv=000026>cv0=000020xi=000020} around (\ref{Psi(W)}),
AS13 Lemma E2 gives (\ref{eq:Psi=000020conv}) in probability with
$F_{a_{n}}=F$. Convergence in probability implies almost sure convergence
along a further subsequence, so there are a further subsequence $\{a_{n}\}$
and a set $\bar{\Omega}$ with $P_{F}(\bar{\Omega})=1$ such that
for every $\omega\in\bar{\Omega}$ the hypotheses (a) and (b) of Lemma
\ref{lem:nu*=000020conv=000020d=000020PS5}.\ref{enu:v*} hold along
$\{a_{n}\}$ with $h_{2,0}=h_{2,F}$. For $\omega\in\bar{\Omega},$
Lemma \ref{lem:nu*=000020conv=000020d=000020PS5}.\ref{enu:v*} gives
$\nu_{a_{n}}^{*}\Rightarrow\nu_{h_{2,F}}$ conditional on $\omega$,
and since the supremum norm is continuous with respect to the uniform
metric, the continuous mapping theorem gives $P^{*}(\left.S_{a_{n}}^{*}>z\right|\omega)\rightarrow P(S>z)$.
As $P^{*}(\left.S_{a_{n}}^{*}>z\right|\omega)\in[0,1]$ and $P_{F}(\bar{\Omega})=1$,
the bounded convergence theorem gives $P(S_{a_{n}}^{*}>z)=E_{F}\left[P^{*}(\left.S_{a_{n}}^{*}>z\right|\omega)\right]\rightarrow P(S>z)$,
which proves (\ref{eq:S_n*}). Hence, by (\ref{eq:Tn*Op1}), $T_{n}^{*}=O_{p}(1)+o_p(n)=o_p(n) $ under the joint law.

Finally, fix  $z>0$. If $n^{-1}q^*_{n,1-\alpha+\tau}>z$, then $P^{*}(\left.T_{n}^{*}\leq nz\right|\omega)<1-\alpha+\tau$,
i.e. $P^{*}(\left.T_{n}^{*}>nz\right|\omega)\geq\alpha-\tau$. By Markov's
inequality
\begin{align*}
P_{F}\left(n{^-1}q^*_{n,1-\alpha+\tau}>z\right) & \leq P\left(P^{*}(\left.T_{n}^{*}>nz\right|\omega)\geq\alpha-\tau\right)\\
 & \leq\frac{E_{F}\left[P^{*}(\left.T_{n}^{*}>nz\right|\omega)\right]}{\alpha-\tau}=\frac{P(n^{-1}T_{n}^{*}>z)}{\alpha-\tau}\rightarrow0,
\end{align*}
because $T_{n}^{*}=o_{p}(n)$ under the joint
law. Since $c_{n,1-\alpha}^*=q^*_{n,1-\alpha+\tau}+\tau$, it follows that $n^{-1}c_{n,1-\alpha}^*=o_p(1)$.

\noindent\underline{Step 4}: By Steps 2 and 3, $n^{-1}T_{n}\xrightarrow{p}T_{F}>0$ and
$n^{-1}c_{n,1-\alpha}^{*}\xrightarrow{p}0$. Hence 
\begin{equation*}
P_{F}\left(T_{n}>c_{n,1-\alpha}^{*}\right)\geq  P_{F}\left(n^{-1}T_{n}>T_{F}/2 > n^{-1}c_{n,1-\alpha}^{*}\right)\rightarrow1.
\end{equation*}
\end{proof}
\noindent\textbf{Proof of Lemmas \ref{lem:penalized} and \ref{lem:LP}.}
\begin{proof}
We first prove  Lemma \ref{lem:LP}. Fix $r\in[0,1/2)$. The proof
uses two properties of the map $c\mapsto D_{r}^{\circ}(c,x,\xi,u,\theta)$: (1) 
for fixed $c$, $D_{r}^{\circ}(c,x,\xi,u,\theta)$ is a maximum of finitely many functions of the form
$u^{\prime}\Pi x\xi$ over matrices $\Pi=\Pi_{a}(x\theta+c )$
with $\left\Vert \Pi\right\Vert \leq C_\Pi$, where $C_\Pi=\sqrt{T+1}$ by
Lemma \ref{enu:sqrt(T+1)bd}.\ref{enu:sqrt(T+1)1}; (2) $M(x,\xi)=C_\Pi\left\Vert x\xi\right\Vert $.
Under Assumption \ref{assu:F_U} the map $c\mapsto u^{\prime}\nabla\pi(x\theta+c )x\xi$
has the same two properties with the   matrix $\nabla\pi(x\theta+c )$
and $C_\Pi=\sup_{q}\left\Vert \nabla\pi(q)\right\Vert \leq\sqrt{T+1}M_{V}$,
so the same argument applies to Lemma \ref{lem:penalized}.

Lemma \ref{lem:LP}.\ref{enu:(Sandwich)LP}. To establish $\overline{\psi}_{r}(x,\xi,u,\theta)\leq\sup\limits_{c\in\mathcal{C}_{\eta}(x,u,\theta)}D_{r}^{\circ}(c,x,\xi,u,\theta)$, note that from \eqref{eq:phi_LP}
\begin{align*}
    \overline{\psi}_{r}(x,\xi,u,\theta) &= \sup_{c \in \mathbb{R}} [D_{r}^{\circ}(c,x,\xi,u,\theta)-\lambda_{\eta}(c,x,\xi,u,\theta)] \\ &= \max\left\{\sup_{c \in \mathcal{C}_\eta} D_{r}^{\circ}(c,x,\xi,u,\theta)-\lambda_{\eta}(c,x,\xi,u,\theta),\sup_{c \notin \mathcal{C}_\eta} D_{r}^{\circ}(c,x,\xi,u,\theta)-\lambda_{\eta}(c,x,\xi,u,\theta)\right\}\text{.}
\end{align*}
For $c\in\mathcal{C}_{\eta}(x,u,\theta)$, since $\lambda_{\eta}(c,x,\xi,u,\theta) \geq 0$,
\[
D_{r}^{\circ}(c,x,\xi,u,\theta)-\lambda_{\eta}(c,x,\xi,u,\theta)\leq D_{r}^{\circ}(c,x,\xi,u,\theta)\leq\sup_{c\in\mathcal{C}_{\eta}(x,u,\theta)}D_{r}^{\circ}(c,x,\xi,u,\theta)\text{.}
\]
For $c\not\in\mathcal{C}_{\eta}(x,u,\theta)$, $s(u,x;\theta) - u' \pi(x\theta+c) > \eta$. It follows that
\[
\lambda_{\eta}(c,x,\xi,u,\theta)\geq\frac{4M(x,\xi)}{\eta}\frac{\eta}{2}=2M(x,\xi),
\]
so 
\[
D_{r}^{\circ}(c,x,\xi,u,\theta)-\lambda_{\eta}(c,x,\xi,u,\theta)\leq M(x,\xi)-2M(x,\xi)=-M(x,\xi)\leq\sup_{c\in\mathcal{C}_{\eta}(x,u,\theta)}D_{r}^{\circ}(c,x,\xi,u,\theta),
\]
using $|D_{r}^{\circ}(c,x,\xi,u,\theta)|\leq\sqrt{T+1}\left\Vert x\xi\right\Vert =M(x,\xi)$.

For the lower bound on $ \overline{\psi}_{r}(x,\xi,u,\theta)$, note that   $c\in\mathcal{C}_{\eta/2}(x,u,\theta) \implies s(u,x;\theta)-u^{\prime}\pi(x\theta+c )\leq\eta/2 \implies \lambda_{\eta}(c,x,\xi,u,\theta) = 0$ and therefore 
\[
\sup_{c \in \mathcal{C}_{\eta/2}(x,u,\theta)}D_{r}^{\circ}(c,x,\xi,u,\theta)\leq\overline{\psi}_{r}(x,\xi,u,\theta).
\]

Lemma \ref{lem:LP}.\ref{enu:(Lipschitz)LP}. Let $C_\Pi=\sqrt{T+1}$,
so that $\left\Vert \Pi_{a}(q)\right\Vert \leq\sqrt{T+1}$ for all
$q$ and $a\in[0,1]^{T}$ by Lemma \ref{enu:sqrt(T+1)bd}.\ref{enu:sqrt(T+1)1},
and write $\partial_{r}(c)=\left\{ \Pi_{a}(x\theta+c ):a_{t}\in I_{r}(x_{t}\theta+c)\right\} $
for the set over which $D_{r}^{\circ}$ maximizes, where
\[
I_{r}(z)=\begin{cases}
\{1\} & \text{if }z\in(r,1-r)\\
\{0,1\} & \text{if }z\in[-r,r]\cup[1-r,1+r]\\
\{0\} & \text{otherwise}
\end{cases}
\]
For fixed $c$,
\begin{align*}
 & \left|\left(D_{r}^{\circ}(c,x,\xi,u,\theta)-\lambda_{\eta}(c,x,\xi,u,\theta)\right)-\left(D_{r}^{\circ}(c,x,\tilde{\xi},\tilde{u},\theta)-\lambda_{\eta}(c,x,\tilde{\xi},\tilde{u},\theta)\right)\right|\\
\leq & \left|D_{r}^{\circ}(c,x,\xi,u,\theta)-D_{r}^{\circ}(c,x,\xi,\tilde{u},\theta)\right|+\left|D_{r}^{\circ}(c,x,\xi,\tilde{u},\theta)-D_{r}^{\circ}(c,x,\tilde{\xi},\tilde{u},\theta)\right|\\
 & +\left|\lambda_{\eta}(c,x,\xi,u,\theta)-\lambda_{\eta}(c,x,\xi,\tilde{u},\theta)\right|+\left|\lambda_{\eta}(c,x,\xi,\tilde{u},\theta)-\lambda_{\eta}(c,x,\tilde{\xi},\tilde{u},\theta)\right|\\
\leq & \max_{\Pi\in\partial_{r}(c)}\left|(u-\tilde{u})^{\prime}\Pi x\xi\right|+\max_{\Pi\in\partial_{r}(c)}\left|\tilde{u}^{\prime}\Pi x(\xi-\tilde{\xi})\right|\\
 & +\frac{4M(x,\xi)}{\eta}\left(\left|s(u,x;\theta)-s(\tilde{u},x;\theta)\right|+\left|(u-\tilde{u})^{\prime}\pi(x\theta+c )\right|\right)+\frac{8}{\eta}\left|M(x,\xi)-M(x,\tilde{\xi})\right|\\
\leq & \bigl(1+\tfrac{8}{\eta}\bigr)\sqrt{T+1}\left\Vert x\right\Vert \left(\left\Vert u-\tilde{u}\right\Vert +\left\Vert \xi-\tilde{\xi}\right\Vert \right)
\end{align*}
where the second inequality follows from $\left|\max_{\Pi}f(\Pi)-\max_{\Pi}g(\Pi)\right|\leq\max_{\Pi}\left|f(\Pi)-g(\Pi)\right|$,
$\left|[a]_{+}-[b]_{+}\right|\leq\left|a-b\right|$ and $0\leq\left[s-u^{\prime}\pi-\eta/2\right]_{+}\leq2$,
and the third inequality follows from $\mathrm{Lip}(s)\leq\sup_{c}\|\pi(x\theta+ c)\|\leq1$,
$\left|M(x,\xi)-M(x,\tilde{\xi})\right|\leq\sqrt{T+1}\left\Vert x\right\Vert \left\Vert \xi-\tilde{\xi}\right\Vert $,
and $\left|\left\Vert a\right\Vert -\left\Vert b\right\Vert \right|\leq\left\Vert a-b\right\Vert $.
A supremum of uniformly Lipschitz functions is Lipschitz with the
same constant, and by the Cauchy-Schwarz inequality $\left\Vert u-\tilde{u}\right\Vert +\left\Vert \xi-\tilde{\xi}\right\Vert \leq\sqrt{2}\left\Vert (u,\xi)-(\tilde{u},\tilde{\xi})\right\Vert $,
thus $\overline{\psi}_{r}(x,\xi,u,\theta)$ is Lipschitz continuous in $(u,\xi)\in\mathcal{U}\times\Xi$
with constant $\sqrt{2}\bigl(1+\tfrac{8}{\eta}\bigr)\sqrt{T+1}\left\Vert x\right\Vert $.

Lemma \ref{lem:penalized}.\ref{enu:(Lipschitz-in-theta)}. Note that
$M(x,\xi)$ does not depend on $\theta$, so $\theta$ enters $\lambda_{\eta}$
only through $s(u,x;\theta)$ and $u^{\prime}\pi(x\theta+ c)$.
Note that by Lemma \ref{enu:sqrt(T+1)bd}.\ref{enu:sqrt(T+1)2},
\[
\left\Vert \frac{\partial u^{\prime}\pi(x\theta+ c)}{\partial\theta}\right\Vert =\left\Vert u^{\prime}\nabla\pi(x\theta+ c)x\right\Vert \leq\sqrt{T+1}M_{V}\left\Vert x\right\Vert .
\]
Hence, $s(u,x;\theta)$ and $u^{\prime}\pi(x\theta+ c)$ are
Lipschitz in $\theta$ with constant $\sqrt{T+1}M_{V}\left\Vert x\right\Vert $,
uniformly in $c$ and $u$. Since $t\mapsto[t]_{+}$ is 1-Lipschitz
and $M(x,\xi)\leq\sqrt{T+1}M_{V}\left\Vert x\right\Vert $, 
\begin{align*}
 & \sup_{c}\left|\lambda_{\eta}(c,x,\xi,u,\theta)-\lambda_{\eta}(c,x,\xi,u,\tilde{\theta})\right|\\
\leq & \frac{4M(x,\xi)}{\eta}\sup_{c}\left|s(u,x;\theta)-s(u,x;\tilde{\theta})-u^{\prime}\left(\pi(x\theta+ c)-\pi(x\tilde{\theta}+ c)\right)\right|\\
\leq & \frac{8}{\eta}(T+1)M_{V}^{2}\left\Vert x\right\Vert ^{2}\left\Vert \theta-\tilde{\theta}\right\Vert 
\end{align*}
 Next, by Lemma \ref{lem:Lip_pi}.\ref{enu:D=000020pi},
\begin{align*}
 & \overline{\psi}(x,\xi,u,\theta)-\overline{\psi}(x,\xi,u,\tilde{\theta})\\
\leq & \sup_{c}\left|u^{\prime}\left(\nabla\pi(x\theta+ c)-\nabla\pi(x\tilde{\theta}+ c)\right)x\xi\right|+\sup_{c}\left|\lambda_{\eta}(c,x,\xi,u,\theta)-\lambda_{\eta}(c,x,\xi,u,\tilde{\theta})\right|\\
\leq & \left(\sqrt{TJ}(\sqrt{T-1}M_{V}^{2}+L_{V})+\frac{8}{\eta}(T+1)M_{V}^{2}\right)\left\Vert x\right\Vert ^{2}\left\Vert \theta-\tilde{\theta}\right\Vert 
\end{align*}
is Lipschitz with constant $L||x||^{2}$ and $L$ only depends on $\eta$,
$T$, $J$, $M_{V}$, $L_{V}$. 
\end{proof}
\begin{lem}
\label{lem:Tn=000020<cv0=000020h}Suppose Assumptions \ref{assu:F_U}--\ref{assu:fullrank=000020Lambda}
hold. Then for every compact subset $\mathcal{H}_{2,cpt}$ of $\mathcal{H}_{2}$
and all $\epsilon>0$, 
\[
\limsup_{n\rightarrow\infty}\sup_{F\in\mathcal{F}_{0},h_{2,F}\in\mathcal{H}_{2,cpt}}P_{F}\left(T_{n}>cv_{0}(h_{n,F},1-\alpha)+\epsilon\right)\leq\alpha.
\]
The same conclusion holds if Assumption \ref{assu:F_U} is replaced
with \ref{assu:fV=LP}.
\end{lem}
\begin{proof}
Let $\left\{ F_{n}\in\mathcal{F}_{0}:n\geq1\right\} $ be a sequence
for which $h_{2,F_{n}}\in\mathcal{H}_{2,cpt}$ and the probability
in the statement of the lemma evaluated at $F_{n}$ differs from its
supremum over $F\in\mathcal{F}_{0}$ with $h_{2,F}\in\mathcal{H}_{2,cpt}$
by $\epsilon_{n}$ or less, where $0<\epsilon_{n}\rightarrow0$ as
$n\rightarrow\infty$. Such a sequence always exists. By the compactness
of $\mathcal{H}_{2,cpt}$, given any subsequence $\left\{ k_{n}:n\geq1\right\} $
of $\{n\}$, there exists a subsubsequence $\left\{ a_{n}:n\geq1\right\} $
for which $d\left(h_{2,F_{a_{n}}},h_{2,0}\right)\rightarrow0$ as
$a_{n}\rightarrow\infty$, for some $h_{2,0}\in\mathcal{H}_{2,cpt}$.
This and $F_{n}\in\mathcal{F}$ for all $n\geq1$ imply that $\left\{ F_{a_{n}}:n\geq1\right\} \in\operatorname{SubSeq}\left(h_{2,0}\right)$.
Hence, it suffices to show that 
\[
\limsup_{n\rightarrow\infty}P_{F_{a_{n}}}\left(T_{a_{n}}>cv_{0}(h_{a_{n},F_{a_{n}}},1-\alpha)+\epsilon\right)\leq\alpha
\]
for $\left\{ F_{a_{n}}:n\geq1\right\} \in\operatorname{SubSeq}(h_{2,0})$.
To simplify notation, we use subscript $n$ instead of $a_{n}$. 

For all $\epsilon>0$, we have 
\begin{align*}
 & \limsup_{n\rightarrow\infty}P_{F_{n}}\left(T_{n}>cv_{0}(h_{n,F_{n}},1-\alpha)+\epsilon\right)\\
\leq & \limsup_{n\rightarrow\infty}P_{F_{n}}\left(\bar{T}_{n,F_{n}}>cv_{0}(h_{n,F_{n}},1-\alpha)+\epsilon/2\right)\\
\leq & \limsup_{n\rightarrow\infty}\left[P_{F_{n}}\left(\bar{T}_{n,F_{n}}>cv_{0}(h_{n,F_{n}},1-\alpha)+\epsilon/2\right)-P\left(\bar{T}(h_{n,F_{n}})>cv_{0}(h_{n,F_{n}},1-\alpha)+\epsilon/4\right)\right]\\
 & +\limsup_{n\rightarrow\infty}P\left(\bar{T}(h_{n,F_{n}})>cv_{0}(h_{n,F_{n}},1-\alpha)+\epsilon/4\right)\\
\leq & 0+\alpha,
\end{align*}
where the first inequality follows from Lemma \ref{lem:Tn=000020bd},
and the last inequality holds by Lemma \ref{lem:barT} with $x_{h_{n,F}}=cv_{0}(h_{n,F},1-\alpha)+\epsilon/2$,
$\epsilon=\frac{\epsilon}{4}$, and by the definition that $cv_{0}(h_{n,F},1-\alpha)$
is the $1-\alpha$ quantile of $\bar{T}(h_{n,F})$. 
\end{proof}
\begin{lem}
\label{lem:cv=000020xi=000020h1}Suppose Assumptions \ref{assu:F_U}--\ref{assu:fullrank=000020Lambda}
hold. Then for every compact subset $\mathcal{H}_{2,cpt}$ of $\mathcal{H}_{2}$
and every level $p\in(0,1)$,
\begin{equation}
\limsup_{n\rightarrow\infty}\sup_{F\in\mathcal{F}_{0},h_{2,F}\in\mathcal{H}_{2,cpt}}P_{F}\left(cv_{0}(\bar{\varphi}_{n},h_{-1,F},p)<cv_{0}(h_{n,F},p)\right)=0.\label{eq:cv=000020xi=000020bar=000020<=000020cv0}
\end{equation}
The same conclusion holds if Assumption \ref{assu:F_U} is replaced
with \ref{assu:fV=LP}.
\end{lem}
\begin{proof}
Similar to Lemma \ref{lem:Tn=000020<cv0=000020h}, we only need to
show that (\ref{eq:cv=000020xi=000020bar=000020<=000020cv0}) holds
along all $\left\{ F_{n}\in\mathcal{F}_{0}:n\geq1\right\} \in\text{SubSeq}\left(h_{2,0}\right)$
with $h_{2,0}\in\mathcal{H}_{2,cpt}$. The proof is similar to the
Proof of Lemma A3 in AS13. 

\noindent\underline{Step 1}: By Lemma \ref{lem:nu=000020conv=000020d}.\ref{enu:nu=000020conv},
we have
\begin{equation}
\sup_{(u,g)\in\mathcal{U}\times\mathcal{G}}\left|\nu_{I,n,F_{n}}\left(u,g\right)\right|=O_{p}(1).\label{eq:nu=000020Op1}
\end{equation}
The process $\nu_{I,n,F_{n}}$ is evaluated at $\theta_{F_{n}}$.
Let 
\[
\varpi_{n,F_{n}}(u,g)=\frac{\sqrt{n}}{n}\sum_{i=1}^{n}\left(s(u,X_{i};\theta_{F_{n}})-s(u,X_{i};\hat{\theta})\right)g(X_{i}).
\]
By Lemma \ref{lem:s=000020theta=000020-=000020s=000020thetahat},
\begin{equation}
\sup_{(u,g)\in\mathcal{U}\times\mathcal{G}}\left|\varpi_{n,F_{n}}(u,g)\right|\leq\frac{\sqrt{n}}{n}\sup_{u\in\mathcal{U}}\sum_{i=1}^{n}\left|s(u,X_{i};\theta_{F_{n}})-s(u,X_{i};\hat{\theta})\right|=O_{p}(1).\label{eq:upsilon=000020Op1}
\end{equation}

\noindent\underline{Step 2}: Let $\kappa_{n}$ and $B_{n}$ as defined in (\ref{eq:kappa_n})
and (\ref{eq:Bn}), we have
\[
\begin{aligned} & P_{F_{n}}\left(cv_{0}(\bar{\varphi}_{n},h_{-1,F_{n}},p)<cv_{0}(h_{n,F_{n}},p)\right)\\
\leq & P_{F_{n}}\left(\bar{\varphi}_{n}(u,g)<h_{1,n,F_{n}}(u,g)\text{, for some }(u,g)\in\mathcal{U}\times\mathcal{G}\right)\\
\leq & P_{F_{n}}\left(\varphi_{n}\left(u,g\right)<-1\&h_{1,n,F_{n}}(u,g)>-\sqrt{\hat{\sigma}_n(u,g;\hat{\theta})^{2}+\varepsilon}B_{n}\text{, for some }(u,g)\in\mathcal{U}\times\mathcal{G}\right)\\
= & P_{F_{n}}\left(\frac{n^{1/2}\bar{m}_{I}(u,g;\hat{\theta})}{\sqrt{\hat{\sigma}_n(u,g;\hat{\theta})^{2}+\varepsilon}}<-\kappa_{n}\&\frac{h_{1,n,F_{n}}(u,g)}{\sqrt{\hat{\sigma}_n(u,g;\hat{\theta})^{2}+\varepsilon}}>-B_{n}\text{, for some }(u,g)\in\mathcal{U}\times\mathcal{G}\right)\\
= & P_{F_{n}}\Biggl(\frac{\nu_{I,n,F_{n}}(u,g)+h_{1,n,F_{n}}(u,g)+\varpi_{n,F_{n}}(u,g)}{\sqrt{\hat{\sigma}_n(u,g;\hat{\theta})^{2}+\varepsilon}}<-\kappa_{n}\&\frac{h_{1,n,F_{n}}(u,g)}{\sqrt{\hat{\sigma}_n(u,g;\hat{\theta})^{2}+\varepsilon}}>-B_{n},\\
 & \qquad\text{for some }(u,g)\in\mathcal{U}\times\mathcal{G}\Biggr)\\
\leq & P_{F_{n}}\left(\nu_{I,n,F_{n}}(u,g)+\varpi_{n,F_{n}}(u,g)<\sqrt{\varepsilon}(B_{n}-\kappa_{n})\text{for some }(u,g)\in\mathcal{U}\times\mathcal{G}\right)\\
= & o(1).
\end{aligned}
\]
where the first inequality follows from the monotonicity of $cv_{0}$
in $h_{1}$, and the second inequality by the construction of $\bar{\varphi}_{n}$,
the second equality follows from (\ref{eq:three=000020elements}),
and the last equality follows from (\ref{eq:nu=000020Op1}), (\ref{eq:upsilon=000020Op1}),
and $\sqrt{\varepsilon}(B_{n}-\kappa_{n})\rightarrow-\infty$. 
\end{proof}
\begin{lem}
\label{lem:cv=000026>cv0=000020xi=000020}Suppose Assumptions \ref{assu:F_U}--\ref{assu:fullrank=000020Lambda}
hold. Then, for every compact subset $\mathcal{H}_{2,cpt}$ of $\mathcal{H}_{2}$,
for all $\epsilon\in(0,\tau)$, where $\tau$ is defined in (\ref{eq:Q=000020eta}),
it holds that 
\begin{equation}
\lim_{n\rightarrow\infty}\sup_{F\in\mathcal{F}_{0},h_{2,F}\in\mathcal{H}_{2,cpt}}P_{F}\left(c_{n,1-\alpha}^{*}\leq cv_{0}(\bar{\varphi}_{n},h_{-1,F},1-\alpha+\epsilon)+\epsilon\right)=0.\label{eq:cv*}
\end{equation}
The same conclusion holds if Assumption \ref{assu:F_U} is replaced
with \ref{assu:fV=LP}.
\end{lem}
\begin{proof}
 By Lemma \ref{lem:penalized}.\ref{enu:(Sandwich)-} and \ref{lem:LP}.\ref{enu:(Sandwich)LP}, $\underline{c}^*_{n,1-\alpha}\leq c^*_{n,1-\alpha}$, thus it suffices to show (\ref{eq:cv*}) with $\underline{c}^*_{n,1-\alpha}$ in place of $c^*_{n,1-\alpha}$. 
Similar to Lemma \ref{lem:cv=000020xi=000020h1}, 
we focus on a subsequence
$a_{n}$ such that 
\begin{align}
\limsup_{n\rightarrow\infty}\sup_{F\in\mathcal{F}_{0},h_{2,F}\in\mathcal{H}_{2,cpt}}P_{F}\left(\underline{c}_{n,1-\alpha}^{*}\leq cv_{0}(\bar{\varphi}_{n},h_{-1,F},1-\alpha+\epsilon)+\epsilon\right)   =\lim_{a_{n}\rightarrow\infty}P_{F_{a_{n}}}\left(E_{a_n}\right)\label{En}
\end{align}
and $\{F_{a_{n}}:n\geq1\}\in\text{SubSeq}(h_{2,0})$ with $h_{2,0}\in\mathcal{H}_{2,cpt}$, where

\[
E_n=\left\{ \underline{c}_{n,1-\alpha}^{*}\leq cv_{0}(\bar{\varphi}_{n},h_{-1,F_{n}},1-\alpha+\epsilon)+\epsilon\right\}.
\]
Then we verify the conditions in Lemma \ref{lem:nu*=000020conv=000020d=000020PS5}.\ref{enu:v*}.
First, by Lemma \ref{lem:nu=000020conv=000020d}.\ref{enu:sigmahat=000020hat=000020conv},
$d\left(\hat{h}_{2,a_{n}}(\cdot;\hat{\theta}),h_{2,0}\right)\xrightarrow{p}0$,
where $\hat{h}_{2,a_{n}}(\cdot;\hat{\theta})$ is the sample covariance
kernel at $\hat{\theta}$ defined before Lemma \ref{lem:nu=000020conv=000020d}, which is the conditional covariance kernel
of the bootstrap process $\nu_{n}^{*}$. Second, let $\Psi$ be the
envelope in (\ref{eq:envelop}) and let $\bar{\eta}=\delta/(4+\delta)$
one has $(2+\delta/2)(1+\bar{\eta})=2+\delta$, so the envelope $\Psi^{2+\delta/2}$
has a finite $(1+\bar{\eta})$-th moment uniformly in $F\in\mathcal{F}$
by Assumption \ref{assu:F}.\ref{enu:Ex} and \ref{assu:m_theta}.
Then apply AS13 Lemma E2 with a trivial index set, we have
\begin{equation}
    \frac{1}{a_{n}}\sum_{i\leq a_{n}}\Psi(W_{a_{n},i})^{2+\delta/2}-E_{F_{a_{n}}}\left[\Psi(W)^{2+\delta/2}\right]\xrightarrow{p}0.\label{Psi(W)}
\end{equation}
Convergence in probability implies almost sure convergence along a
further subsequence $k_{n}$. Let $\bar{\Omega}$ be the set of sample
paths with these properties, so that $P(\bar{\Omega})=1$. Since $\{k_{n}\}$
is a further subsequence of $\{a_{n}\}$ and $\{F_{a_{n}}\}\in\text{SubSeq}(h_{2,0})$,
we have $\{F_{k_{n}}\}\in\text{SubSeq}(h_{2,0})$ with the same $h_{2,0}$,
so Lemmas \ref{lem:nu*=000020conv=000020d=000020PS5}.\ref{enu:v*}
and \ref{lem:Tn*=000020-=000020Tnbar} apply on $\bar{\Omega}$. For
simplicity, below we use subscript $n$ instead of $k_{n}$. 

Write $\underline{q}_{n}^{*}(\omega)$ for the $(1-\alpha+\tau)$-quantile
of the conditional bootstrap law of $\underline{T}_{n}^{*}$, so that $\underline{c}_{n,1-\alpha}^{*}=\underline{q}_{n}^{*}+\tau$,
and write $c_{n}(\omega)=cv_{0}(\bar{\varphi}_{n},h_{-1,F_{n}},1-\alpha+\epsilon)$.
Let $\gamma=\frac{\tau-\epsilon}{2}$. Note that on $E_{n}$, 
\begin{align*}
1-\alpha+\tau & \leq P^{*}\left(\left.\underline{T}_{n}^{*}\leq \underline{q}_{n}^{*}\right|\omega\right)\leq P^{*}\left(\left.\underline{T}_{n}^{*}\leq c_{n}-2\gamma\right|\omega\right)\\
 & \leq P^{*}\left(\left.\bar{T}_{n,F_{n}}^{*}<c_{n}-\gamma\right|\omega\right)+P^{*}\left(\left.\bar{T}_{n,F_{n}}^{*}-\gamma \geq \underline{T}_{n}^{*}\right|\omega\right).
\end{align*}
where the first inequality is by definition of the quantile, the second one uses the
definition of $E_{n}$, which gives $\underline{q}_n^*\leq c_n-(\tau-\epsilon)=c_n-2\gamma$ and the last one follows from $\left\{ \underline{T}_{n}^{*}\leq c_{n}-2\gamma\right\} \subseteq\left\{ \bar{T}_{n,F_{n}}^{*}<c_{n}-\gamma\right\} \cup\left\{ \bar{T}_{n,F_{n}}^{*}-\gamma\geq \underline{T}_{n}^{*}\right\} $.
Therefore, for any fixed $\epsilon_{0}\in(0,\tau-\epsilon)$, 
\begin{align*}
(\ref{En})\leq & \limsup_{n\rightarrow\infty}P_{F_{n}}\left(1-\alpha+\tau\leq P^{*}\left(\left.\bar{T}_{n,F_{n}}^{*}<c_{n}-\gamma\right|\omega\right)+P^{*}\left(\left.\bar{T}_{n,F_{n}}^{*}-\gamma\geq \underline{T}_{n}^{*}\right|\omega\right)\right)\\
\le & \limsup_{n\rightarrow\infty}P_{F_{n}}\left(1-\alpha+\tau-\epsilon_{0}\leq P^{*}\left(\left.\bar{T}_{n,F_{n}}^{*}<c_{n}-\gamma\right|\omega\right)\right)\\
 & +\limsup_{n\rightarrow\infty}P_{F_{n}}\left(\epsilon_{0}\leq P^{*}\left(\left.\bar{T}_{n,F_{n}}^{*}-\gamma\geq \underline{T}_{n}^{*}\right|\omega\right)\right)\\
= & \limsup_{n\rightarrow\infty}P_{F_{n}}\left(1-\alpha+\tau-\epsilon_{0}\leq P^{*}\left(\left.\bar{T}_{n,F_{n}}^{*}<c_{n}-\gamma\right|\omega\right)\right)
\end{align*}
where the last line follows from Lemma \ref{lem:Tn^*>=00003DTnbar*}
and Markov's inequality: the $o_{p}(1)$ in Lemma \ref{lem:Tn^*>=00003DTnbar*}
is under the joint law of the data and the bootstrap draws, denoted
$P_{F_{n}}\otimes P^{*}$, so 
\[
E_{F_{n}}\left[P^{*}\left(\left.\bar{T}_{n,F_{n}}^{*}-\gamma\geq \underline{T}_{n}^{*}\right|\omega\right)\right]=P_{F_{n}}\otimes P^{*}\left(\bar{T}_{n,F_{n}}^{*}-\underline{T}_{n}^{*}\geq \gamma\right)\rightarrow0,
\]
and hence 
\[
P_{F_{n}}\left(\epsilon_{0}\leq P^{*}\left(\left.\bar{T}_{n,F_{n}}^{*}-\gamma\geq \underline{T}_{n}^{*}\right|\omega\right)\right)\leq\epsilon_{0}^{-1}E_{F_{n}}\left[P^{*}\left(\left.\bar{T}_{n,F_{n}}^{*}-\gamma\geq \underline{T}_{n}^{*}\right|\omega\right)\right]\rightarrow0.
\]

It remains to show that 
\begin{equation}
\lim_{n\rightarrow\infty}P_{F_{n}}\left(1-\alpha+\tau-\epsilon_{0}\leq P^{*}\left(\left.\bar{T}_{n,F_{n}}^{*}<c_{n}-\gamma\right|\omega\right)\right)=0.\label{eq:PP*}
\end{equation}
To see this, for every $\omega\in\bar{\Omega}$ and any $\epsilon_1\in(0,\gamma)$,
\begin{align*}
\limsup_{n\rightarrow\infty}P^{*}\left(\left.\bar{T}_{n,F_{n}}^{*}<c_{n}-\gamma\right|\omega\right)\leq & \limsup_{n\rightarrow\infty}P\left(\left.\bar{T}(\bar{\varphi}_{n},h_{-1,F_{n}})<c_{n}-\gamma+\epsilon_1\right|\omega\right)\\
\leq & \limsup_{n\rightarrow\infty}P\left(\left.\bar{T}(\bar{\varphi}_{n},h_{-1,F_{n}})<c_{n}\right|\omega\right)\leq1-\alpha+\epsilon.
\end{align*}
The first inequality follows from (\ref{eq:Tn*=000020-=000020Tnbat})
in Lemma \ref{lem:Tn*=000020-=000020Tnbar} with $x_{n}=c_{n}(\omega)-\gamma$,
the second from $c_{n}-\gamma+\epsilon_1<c_{n}$, and the third from the
definition of $c_{n}$ as the $1-\alpha+\epsilon$ quantile. Because
$1-\alpha+\epsilon<1-\alpha+\tau-\epsilon_{0}$, for every $\omega\in\bar{\Omega}$
there is $n_{0}(\omega)$ with 
\[
\mathbf{1}\left\{ P^{*}\left(\left.\bar{T}_{n,F_{n}}^{*}<c_{n}-\gamma\right|\omega\right)\geq1-\alpha+\tau-\epsilon_{0}\right\} =0
\]
for all $n\geq n_{0}(\omega).$ Since $P(\bar{\Omega})=1$, the bounded
convergence theorem gives (\ref{eq:PP*}) holds. 
\end{proof}
\begin{lem}
\label{lem:barT}Suppose Assumptions \ref{assu:F_U}--\ref{assu:fullrank=000020Lambda}
hold. Then, for all compact subsets $\mathcal{H}_{2,cpt}$ of $\mathcal{H}_{2}$,
for all constants $x_{h_{n,F}}\in\mathbb{R}$ that may depend on $F$
and $n$ through $h_{n,F}$, and all $\epsilon>0$, we have 
\begin{equation}
\limsup_{n\rightarrow\infty}\sup_{F\in\mathcal{F}_{0},h_{2,F}\in\mathcal{H}_{2,cpt}}\left[P_{F}\left(\bar{T}_{n,F}>x_{h_{n,F}}\right)-P\left(\bar{T}(h_{n,F})+\epsilon>x_{h_{n,F}}\right)\right]\leq0.\label{eq:lembarT}
\end{equation}
The same conclusion holds if Assumption \ref{assu:F_U} is replaced
with \ref{assu:fV=LP}.
\end{lem}
\begin{proof}
Similar to Lemma \ref{lem:Tn=000020<cv0=000020h}, we focus on a subsequence
$a_{n}$ such that 
\begin{align*}
\text{lhs of }(\ref{eq:lembarT}) & =\lim_{a_{n}\rightarrow\infty}\left[P_{F_{a_{n}}}\left(\bar{T}_{a_{n},F_{a_{n}}}>x_{h_{a_{n},F_{a_{n}}}}\right)-P\left(\bar{T}(h_{a_{n},F_{a_{n}}})+\epsilon>x_{h_{a_{n},F_{a_{n}}}}\right)\right]
\end{align*}
and $\{F_{a_{n}}:n\geq1\}\in\text{SubSeq}(h_{2,0})$ with $h_{2,0}\in\mathcal{H}_{2,cpt}$.
To simplify notation, in the rest of this proof, we use subscript
$n$ for $a_{n}$. 

By Lemma \ref{lem:nu=000020conv=000020d}.\ref{enu:nu=000020conv},
we have $\nu_{n,F_{n}}\Rightarrow\nu_{h_{2,0}}$, and $d(h_{2,F_{a_{n}}},h_{2,0})\rightarrow0$
implies that $\nu_{h_{2,F_{n}}}\Rightarrow\nu_{h_{2,0}}$. For the
latter, a Gaussian to Gaussian statement, see the proof of Lemma A5
in AS13, immediately below their equation (12.32). Given this, by
the almost sure representation theorem, e.g., see \cite{Pollard:90}  Theorem 
9.4, there exists a probability space and random quantities $\tilde{\nu}_{n}$,
$\tilde{\nu}_{h_{2,F_{n}}}$ and $\tilde{\nu}_{0}$ defined on it
such that (i) $\tilde{\nu}_{n}(\cdot,\cdot),$ has the same distribution
as $\nu_{n,F_{n}}(\cdot,\cdot)$; (ii) $\tilde{\nu}_{h_{2,F_{n}}}(\cdot,\cdot)$
has the same distribution as $\nu_{h_{2,F_{n}}}(\cdot,\cdot)$; (iii)
$\tilde{\nu}_{0}(\cdot)$ has the same distribution as $\nu_{h_{2,0}}(\cdot)$,
and (iv)
\begin{equation}
\sup_{(u,g)\in\mathcal{U}\times\mathcal{G}}\left\Vert \left(\begin{array}{c}
\tilde{\nu}_{n}(u,g)\\
\tilde{\nu}_{h_{2,F_{n}}}(u,g)
\end{array}\right)-\left(\begin{array}{c}
\tilde{\nu}_{0}(u,g)\\
\tilde{\nu}_{0}(u,g)
\end{array}\right)\right\Vert \rightarrow0\text{ as }n\rightarrow\infty,\text{ a.s.}\label{eq:D.9}
\end{equation}
Let $\tilde{P}$ and $\tilde{E}$ denote probability and expectation
on this common probability space. Define 
\begin{align*}
\tilde{T}_{n} & =\sup_{u\in\mathcal{U}}\int_{\mathcal{G}}\frac{\left[\tilde{\nu}_{I,n}(u,g)+h_{1,n,F_{n}}(u,g)+A_{h_{3,F_{n}}}(u,g)\left(h_{4,F_{n}}\tilde{\nu}_{E,n}\right)\right]_{+}^{2}}{\sigma_{h_{2,F_{n}}}^{2}(u,g)+\varepsilon}\text{d}Q(g),\\
\tilde{T}_{n,F_{n}} & =\sup_{u\in\mathcal{U}}\int_{\mathcal{G}}\frac{\left[\tilde{\nu}_{I,h_{2,F_{n}}}(u,g)+h_{1,n,F_{n}}(u,g)+A_{h_{3,F_{n}}}(u,g)\left(h_{4,F_{n}}\tilde{\nu}_{E,h_{2,F_{n}}}\right)\right]_{+}^{2}}{\sigma_{h_{2,F_{n}}}^{2}(u,g)+\varepsilon}\text{d}Q(g).
\end{align*}
By construction, $\tilde{T}_{n}$ and $\bar{T}_{n,F_{n}}$ have the
same distribution, and $\tilde{T}_{n,F_{n}}$ and $\bar{T}(h_{n,F_{n}})$
have the same distribution.

Hence, it suffices to show that
\begin{equation}
\limsup_{n\rightarrow\infty}\left[\tilde{P}\left(\tilde{T}_{n}>x_{h_{n,F_{n}}}\right)-\tilde{P}\left(\tilde{T}_{n,F_{n}}+\epsilon>x_{h_{n,F_{n}}}\right)\right]\leq0.\label{eq:tildeT=000020tildeT_h}
\end{equation}
Below we show that 
\begin{equation}
\tilde{T}_{n}-\tilde{T}_{n,F_{n}}\rightarrow0\text{ as }n\rightarrow\infty\text{ a.s.}\label{eq:diff=000020T}
\end{equation}
Given (\ref{eq:diff=000020T}), let
\begin{align*}
\tilde{\Delta}_{n} & =1\left(\tilde{T}_{n,F_{n}}+\tilde{T}_{n}-\tilde{T}_{n,F_{n}}>x_{h_{n,F_{n}}}\right)-1\left(\tilde{T}_{n,F_{n}}+\epsilon>x_{h_{n,F_{n}}}\right)\\
 & =\tilde{\Delta}_{n}^{+}-\tilde{\Delta}_{n}^{-},\text{ where}\\
\tilde{\Delta}_{n}^{+} & =\max\left\{ \tilde{\Delta}_{n},0\right\} \in[0,1]\text{ and}\\
\tilde{\Delta}_{n}^{-} & =\max\left\{ -\tilde{\Delta}_{n},0\right\} \in[0,1].
\end{align*}
By (\ref{eq:diff=000020T}) and $\epsilon>0$, $\lim_{n\rightarrow\infty}\tilde{\Delta}_{n}^{+}=0$
a.s. Hence, by the bounded convergence theorem, 
\begin{align*}
\lim_{n\rightarrow\infty}\tilde{E}\left[\tilde{\Delta}_{n}^{+}\right] & =0,\\
\text{lhs of }(\ref{eq:tildeT=000020tildeT_h})=\limsup_{n\rightarrow\infty} & \tilde{E}\left[\tilde{\Delta}_{n}\right]=\limsup_{n\rightarrow\infty}\left[\tilde{E}\left[\tilde{\Delta}_{n}^{+}\right]-\tilde{E}\left[\tilde{\Delta}_{n}^{-}\right]\right]\leq0.
\end{align*}
Hence, the proof is complete. 

It remains to show (\ref{eq:diff=000020T}). Fix a sample path $\omega$
at which $\tilde{\nu}_{n}(u,g)(\omega)$ and $\tilde{\nu}_{h_{2,F_{n}}}(u,g)(\omega)$
converge to $\tilde{\nu}_{0}(u,g)(\omega)$ uniformly over $(u,g)\in\mathcal{U}\times\mathcal{G}$
as $n\rightarrow\infty$ and $\sup_{(u,g)\in\mathcal{U}\times\mathcal{G}}\left\Vert \tilde{\nu}_{0}(u,g)(\omega)\right\Vert <\infty$.
Let $\tilde{\Omega}$ be the collection of such sample paths. By (\ref{eq:D.9}),
$\tilde{P}(\tilde{\Omega})=1$. For a fixed $\omega\in\tilde{\Omega}$,
\begin{align*}
 & \left|\tilde{T}_{n}(\omega)-\tilde{T}_{n,F_{n}}(\omega)\right|\\
\leq & \sup_{(u,g)\in\mathcal{U}\times\mathcal{G}}\left|\frac{\left[\tilde{\nu}_{I,n}(u,g)+h_{1,n,F_{n}}(u,g)+A_{h_{3,F_{n}}}(u,g)\left(h_{4,F_{n}}\tilde{\nu}_{E,n}\right)\right]_{+}^{2}}{\sigma_{h_{2,F_{n}}}^{2}(u,g)+\varepsilon}\right.\\
 & -\left.\frac{\left[\tilde{\nu}_{I,h_{2,F_{n}}}(u,g)+h_{1,n,F_{n}}(u,g)+A_{h_{3,F_{n}}}(u,g)\left(h_{4,F_{n}}\tilde{\nu}_{E,h_{2,F_{n}}}\right)\right]_{+}^{2}}{\sigma_{h_{2,F_{n}}}^{2}(u,g)+\varepsilon}\right|\\
\leq & \sup_{(u,g)\in\mathcal{U}\times\mathcal{G}}\left|\frac{\tilde{\nu}_{I,n}(u,g)-\tilde{\nu}_{I,h_{2,F_{n}}}(u,g)+A_{h_{3,F_{n}}}(u,g)\left(h_{4,F_{n}}\tilde{\nu}_{E,n}\right)-A_{h_{3,F_{n}}}(u,g)\left(h_{4,F_{n}}\tilde{\nu}_{E,h_{2,F_{n}}}\right)}{\sigma_{h_{2,F_{n}}}^{2}(u,g)+\varepsilon}\right|\\
 & \times\left|\left[\tilde{\nu}_{I,n}(u,g)+A_{h_{3,F_{n}}}(u,g)\left(h_{4,F_{n}}\tilde{\nu}_{E,n}\right)\right]_{+}+\left[\tilde{\nu}_{I,h_{2,F_{n}}}(u,g)+A_{h_{3,F_{n}}}(u,g)\left(h_{4,F_{n}}\tilde{\nu}_{E,h_{2,F_{n}}}\right)\right]_{+}\right|\\
\rightarrow & 0\text{ as }n\rightarrow\infty.
\end{align*}
where the second inequality follows from 
\[
\left|[a]_{+}^{2}-[b]_{+}^{2}\right|=\left|[a]_{+}+[b]_{+}\right|\left|[a]_{+}-[b]_{+}\right|\leq\left|[a]_{+}+[b]_{+}\right|\left|a-b\right|
\]
and $h_{1,n,F_{n}}(u,g)\leq0$. The last line follows from (\ref{eq:D.9})
together with three uniform bounds: $A_{h_{3,F_{n}}}(u,g)(\upsilon)$
is Lipschitz continuous in $\upsilon$ with a constant $C_A$ that does
not depend on $F_{n}$, $u$ or $g$ (Lemma \ref{lem:A_h3}), $\left|A_{h_{3,F_{n}}}(u,g)(\upsilon)\right|\leq\sqrt{T+1}M_{V}\big(\bar{B}\big)^{\frac{1}{2+\delta}}\left\Vert \upsilon\right\Vert $
(Lemma \ref{lem:Lip_pi}.\ref{enu:phi=000020bd}), and $\left\Vert h_{4,F_{n}}\right\Vert \leq c^{-2}\underline{e}^{-1}\bar{e}\bar{B}_{2}^{1/(2+\delta)}$
by Lemma \ref{lem:h5=000020bdd}. The denominators are bounded below
by $\varepsilon$. This verifies (\ref{eq:diff=000020T}) and completes
the proof.
\end{proof}
\begin{lem}
\label{lem:Tn*=000020-=000020Tnbar}Suppose Assumptions \ref{assu:F_U}--\ref{assu:fullrank=000020Lambda}
hold. Let $\left\{ F_{a_{n}}:n\geq1\right\} \in\text{SubSeq}(h_{2,0})$
for $h_{2,0}\in\mathcal{H}_{2}$. Let $\omega$ be a sample path satisfying
the hypotheses of Lemma \ref{lem:nu*=000020conv=000020d=000020PS5}.\ref{enu:v*}
along $\{a_{n}\}$ with the same $h_{2,0}$. Below we write $n$ for $a_{n}$.
For all sequences of real constants $\{x_{n}\}$ which may depend
on $\omega$, and for all $\epsilon>0$, we have 
\begin{align}
\limsup_{n\rightarrow\infty}\left[P^{*}\left(\left.\bar{T}_{n,F_{n}}^{*}>x_{n}\right|\omega\right)-P\left(\left.\bar{T}(\bar{\varphi}_{n},h_{-1,F_{n}})+\epsilon>x_{n}\right|\omega\right)\right] & \leq0,\nonumber \\
\limsup_{n\rightarrow\infty}\left[P^{*}\left(\left.\bar{T}_{n,F_{n}}^{*}\leq x_{n}\right|\omega\right)-P\left(\left.\bar{T}(\bar{\varphi}_{n},h_{-1,F_{n}})\le x_{n}+\epsilon\right|\omega\right)\right] & \leq0.\label{eq:Tn*=000020-=000020Tnbat}
\end{align}
The same conclusion holds if Assumption \ref{assu:F_U} is replaced
with \ref{assu:fV=LP}.
\end{lem}
\begin{proof}
All bootstrap laws below are conditional on $\omega$. By Lemma \ref{lem:nu*=000020conv=000020d=000020PS5}.\ref{enu:v*},
$\nu_{n}^{*}=(\nu_{I,n}^{*}(\cdot;\hat{\theta}),\nu_{E,n}^{*}(\hat{\theta}))\Rightarrow\nu_{h_{2,0}}$
conditional on $\omega$. In addition, since $\{F_{a_{n}}\}\in\text{SubSeq}(h_{2,0})$,
$d(h_{2,F_{n}},h_{2,0})\rightarrow0$, which implies that $\nu_{h_{2,F_{n}}}\Rightarrow\nu_{h_{2,0}}$
(see the proof of Lemma A5 in AS13, below their equation (12.32)).
Only the kernel $h_{2,F_{n}}$ is required to converge, while $h_{3,F_{n}}$,
$h_{4,F_{n}}$ and $\bar{\varphi}_{n}$ enter both statistics identically
and need no limit. Since the limit is tight, the almost-sure representation
theorem yields a probability space $(\tilde{\Omega},\tilde{\mathcal{A}},\tilde{P})$
carrying random elements $\tilde{\nu}_{n}^{*}$, $\tilde{\nu}_{n}$
and $\tilde{\nu}_{0}$ such that $\tilde{\nu}_{n}^{*}$ has the same
distribution as $\nu_{n}^{*}$ and $\tilde{\nu}_{n}$ has the same
distribution as $\nu_{h_{2,F_{n}}}$. In addition, 
\[
\left\Vert \tilde{\nu}_{n}^{*}-\tilde{\nu}_{0}\right\Vert \rightarrow0\text{ and }\left\Vert \tilde{\nu}_{n}-\tilde{\nu}_{0}\right\Vert \rightarrow0\text{ as }n\rightarrow\infty,\tilde{P}-\text{a.s.}
\]
where $\left\Vert \cdot\right\Vert $ takes the sup over $(u,g)\in\mathcal{U}\times\mathcal{G}$.
Let $\varphi\leq0$. For fixed $(u,g)$ put 
\begin{align*}
a & =\nu_{I}(u,g)+\varphi(u,g)+A_{h_{3,F_{n}}}(u,g;h_{4,F_{n}}\nu_{E}),\\
a^{\prime} & =\nu_{I}^{\prime}(u,g)+\varphi(u,g)+A_{h_{3,F_{n}}}(u,g;h_{4,F_{n}}\nu_{E}^{\prime}).
\end{align*}
Define 
\[
\Gamma_{n}(\nu;\varphi)=\sup_{u\in\mathcal{U}}\int_{\mathcal{G}}\frac{\left[\nu_{I}(u,g)+\varphi(u,g)+A_{h_{3,F_{n}}}(u,g;h_{4,F_{n}}\nu_{E})\right]_{+}^{2}}{\sigma_{h_{2,F_{n}}}^{2}(u,g)+\varepsilon}\text{d}Q(g).
\]
Since the denominator is bounded below by $\varepsilon>0$, 
\begin{align}
\left|\Gamma_{n}(\nu;\varphi)-\Gamma_{n}(\nu^{\prime};\varphi)\right| & \leq\sup_{u\in\mathcal{U}}\int_{\mathcal{G}}\frac{\left|[a]_{+}^{2}-[a^{\prime}]_{+}^{2}\right|}{\varepsilon}\text{d}Q(g)\leq\varepsilon^{-1}\sup_{(u,g)\in\mathcal{U}\times\mathcal{G}}\left|[a]_{+}^{2}-[a^{\prime}]_{+}^{2}\right|\nonumber \\
 & =\varepsilon^{-1}\sup_{(u,g)\in\mathcal{U}\times\mathcal{G}}\left|[a]_{+}+[a^{\prime}]_{+}\right|\left|[a]_{+}-[a^{\prime}]_{+}\right|\nonumber \\
 & \leq\varepsilon^{-1}\sup_{(u,g)\in\mathcal{U}\times\mathcal{G}}\left|[a]_{+}+[a^{\prime}]_{+}\right|\left|a-a^{\prime}\right|.\label{eq:Gamma=000020diff}
\end{align}
By Lemma \ref{lem:A_h3} and Lemma \ref{lem:h5=000020bdd}, 
\[
\left|a-a^{\prime}\right|\leq\left|\nu_{I}(u,g)-\nu_{I}^{\prime}(u,g)\right|+C_A\bar{h}_{4}\left\Vert \nu_{E}-\nu_{E}^{\prime}\right\Vert \leq\bar{C}\left\Vert \nu-\nu^{\prime}\right\Vert 
\]
where $\bar{h}_{4}=c^{-2}\underline{e}^{-1}\bar{e}\bar{B}_{2}^{1/(2+\delta)}$
is the upper bound of $\left\Vert h_{4,F_{n}}\right\Vert $, $\bar{C}=1+C_A\bar{h}_{4}$.
Because $\varphi\leq0$, 
\[
[a]_{+}\leq\left[\nu_{I}(u,g)+A_{h_{3,F_{n}}}(u,g;h_{4,F_{n}}\nu_{E})\right]_{+}\leq\left|\nu_{I}(u,g)\right|+\bar{h}_{3}\bar{h}_{4}\left\Vert \nu_{E}\right\Vert \leq C^{\prime}\left\Vert \nu\right\Vert 
\]
where $\bar{h}_{3}=\sqrt{T+1}M_{V}\bar{B}^{1/(2+\delta)}$ is the
upper bound of $h_{3,F_{n}}$ from Lemma \ref{lem:Lip_pi}.\ref{enu:phi=000020bd}.
Same for $a^{\prime}$. In sum, 
\[
\left|\Gamma_{n}(\nu;\varphi)-\Gamma_{n}(\nu^{\prime};\varphi)\right|\leq\varepsilon^{-1}\bar{C}C^{\prime}\left\Vert \nu-\nu^{\prime}\right\Vert \left(\left\Vert \nu\right\Vert +\left\Vert \nu^{\prime}\right\Vert \right).
\]

Set $\tilde{T}_{n}^{*}=\Gamma_{n}(\tilde{\nu}_{n}^{*};\bar{\varphi}_{n})$
and $\tilde{T}_{n}=\Gamma_{n}(\tilde{\nu}_{n};\bar{\varphi}_{n})$.
Then along $\omega$, $\left\Vert \tilde{\nu}_{n}^{*}-\tilde{\nu}_{n}\right\Vert \rightarrow0$
and $\left\Vert \tilde{\nu}_{n}^{*}\right\Vert +\left\Vert \tilde{\nu}_{n}\right\Vert \rightarrow2\left\Vert \tilde{\nu}_{0}\right\Vert <\infty$.
Hence, by (\ref{eq:Gamma=000020diff}), 
\[
\tilde{T}_{n}^{*}-\tilde{T}_{n}\rightarrow0,\quad\tilde{P}-\text{a.s.}
\]
Then 
\[
P^{*}\left(\left.\bar{T}_{n,F_{n}}^{*}>x_{n}\right|\omega\right)-P\left(\left.\bar{T}(\bar{\varphi}_{n},h_{-1,F_{n}})+\epsilon>x_{n}\right|\omega\right)\leq\tilde{P}\left(\left|\tilde{T}_{n}-\tilde{T}_{n}^{*}\right|>\epsilon\right)\rightarrow0,
\]
and the same applies to (\ref{eq:Tn*=000020-=000020Tnbat}). 
\end{proof}
\begin{lem}
\label{lem:Tn^*>=00003DTnbar*}Suppose Assumptions \ref{assu:F_U}--\ref{assu:fullrank=000020Lambda}
hold,   and let $\{F_{n}\}\in\text{SubSeq}(h_{2,0})$ with $F_{n}\in\mathcal{F}_{0}$ and $h_{2,0}\in\mathcal{H}_{2,cpt}$. Then under the joint law of the data and bootstrap draws,
\begin{equation}
\underline{T}_{n}^{*}=\bar{T}_{n,F_{n}}^{*}+o_{p}(1).\label{eq:Tb=000020>=00003D=000020Tbbar}
\end{equation}
If Assumption \ref{assu:F_U} is replaced with \ref{assu:fV=LP},
\begin{equation}
\left[\bar{T}_{n,F_{n}}^{*}-\underline{T}_{n}^{*}\right]_{+}=o_{p}(1)\label{eq:bar=00007BT=00007D*=000020-=000020Tn*}
\end{equation}
\end{lem}
\begin{proof}
We first prove (\ref{eq:Tb=000020>=00003D=000020Tbbar}) under Assumption
\ref{assu:F_U}. By Lemma \ref{lem:nu=000020conv=000020d}.\ref{enu:sigmahat=000020hat=000020conv},
\begin{equation}
\sup_{(u,g)\in\mathcal{U}\times\mathcal{G}}\left|\frac{\hat{\sigma}_n^{2}(u,g,\hat{\theta})+\varepsilon}{\sigma_{h_{2,F_{n}}}^{2}(u,g)+\varepsilon}-1\right|\xrightarrow{p}0.\label{eq:sigma}
\end{equation}
In addition, 
\begin{align}
 & \sup_{(u,g)\in\mathcal{U}\times\mathcal{G}}\left|\bar{A}^\star_{n}(u,g)\left(\sqrt{n}(\hat{\theta}-\hat{\theta}^{*})\right)-A_{h_{3,F_{n}}}(u,g)\left(h_{4,F_{n}}\nu_{E,n}^{*}\right)\right|\label{eq:An-Ah3}\\
\leq & \sup_{(u,g)\in\mathcal{U}\times\mathcal{G}}\left|A_{h_{3,F_{n}}}(u,g)\left(\sqrt{n}(\hat{\theta}-\hat{\theta}^{*})\right)-A_{h_{3,F_{n}}}(u,g)\left(h_{4,F_{n}}\nu_{E,n}^{*}\right)\right|\nonumber \\
 & +\sup_{(u,g)\in\mathcal{U}\times\mathcal{G}}\left|\bar{A}^\star_{n}(u,g)\left(\sqrt{n}(\hat{\theta}-\hat{\theta}^{*})\right)-A_{h_{3,F_{n}}}(u,g)\left(\sqrt{n}(\hat{\theta}-\hat{\theta}^{*})\right)\right|\nonumber \\
\leq & C_A\left\Vert \sqrt{n}(\hat{\theta}-\hat{\theta}^{*})-h_{4,F_{n}}\nu_{E,n}^{*}\right\Vert +o_{p}(1)\nonumber \\
= & o_{p}(1)\label{eq:A=000020conv}
\end{align}
where the second inequality follows from Lemma \ref{lem:A_h3} and
Lemma \ref{lem:main}.\ref{enu:An=000020-=000020A3F}. The last line
follows from Lemma \ref{lem:nu*}. Therefore, 
\begin{align}
 & \left|\underline{T}_{n}^{*}-\bar{T}_{n,F_{n}}^{*}\right|\label{eq:T_n^b-1}\\
\leq & \sup_{u\in\mathcal{U},g\in\mathcal{G}}\left|\frac{\left[\nu_{I,n}^{*}(u,g)+\bar{\varphi}_{n}(u,g)+\bar{A}^\star_{n}\left(u,g;\sqrt{n}(\hat{\theta}-\hat{\theta}^{*})\right)\right]_{+}^{2}}{\sigma_{h_{2,F_{n}}}^{2}(u,g)+\varepsilon}\right.\nonumber \\
 & \hfill\left.-\frac{\left[\nu_{I,n}^{*}(u,g)+\bar{\varphi}_{n}(u,g)+A_{h_{3,F_{n}}}(u,g)\left(h_{4,F_{n}}\nu_{E,n}^{*}\right)\right]_{+}^{2}}{\sigma_{h_{2,F_{n}}}^{2}(u,g)+\varepsilon}\right|+o_{p}(1)\nonumber \\
\leq & \sup_{u\in\mathcal{U},g\in\mathcal{G}}\frac{\left[\nu_{I,n}^{*}(u,g)+\bar{A}^\star_{n}(u,g)\left(\sqrt{n}(\hat{\theta}-\hat{\theta}^{*})\right)\right]_{+}+\left[\nu_{I,n}^{*}(u,g)+A_{h_{3,F_{n}}}(u,g)\left(h_{4,F_{n}}\nu_{E,n}^{*}\right)\right]_{+}}{\sigma_{h_{2,F_{n}}}^{2}(u,g)+\varepsilon}\label{eq:2=000020nu=000020*}\\
 & \hfill\times\left|\bar{A}^\star_{n}\left(u,g;\sqrt{n}(\hat{\theta}-\hat{\theta}^{*})\right)-A_{h_{3,F_{n}}}(u,g)\left(h_{4,F_{n}}\nu_{E,n}^{*}\right)\right|+o_{p}(1)\nonumber \\
= & o_{p}(1)\nonumber 
\end{align}
where the switch of denominator from $\hat{\sigma}^{2}+\varepsilon$
to $\sigma_{h_{2,F_{n}}}^{2}+\varepsilon$ follows from (\ref{eq:sigma})
and the numerator $\left[\nu^{*}_{I,n} +\bar{\varphi}_{n}+\bar{A}^\star_{n}\right]_{+}=O_{p}(1)$.
The latter holds because $\sup_{(u,g)}|\nu_{I,n}^{*}(u,g)|=O_{p}(1)$ under the joint law, by Lemma \ref{lem:nu*=000020conv=000020d=000020PS5}.\ref{enu:v*} together with the subsequence and bounded convergence argument used in Step 3 of the proof of Theorem \ref{thm:consistency}, and because $\sup_{(u,g)}|\bar{A}^\star_{n}(u,g;\upsilon)|\leq\lVert\upsilon\rVert\sqrt{T+1}M_{V}n^{-1}\sum_{i}\lVert X_{i}\rVert=O_{p}(1)$ for $\upsilon=\sqrt{n}(\hat{\theta}-\hat{\theta}^{*})=O_{p}(1)$.
The last line follows from (\ref{eq:2=000020nu=000020*})=$O_{p}(1)$
and (\ref{eq:A=000020conv}), and the $o_{p}(1)$ is under the joint
law of data and bootstrap draws.

Then we prove (\ref{eq:bar=00007BT=00007D*=000020-=000020Tn*}) under
Assumption \ref{assu:fV=LP}. The key difference is instead
of (\ref{eq:An-Ah3}), we now have 
\begin{align*}
 & \sup_{(u,g)\in\mathcal{U}\times\mathcal{G}}\left[A_{h_{3,F_{n}}}(u,g)\left(h_{4,F_{n}}\nu_{E,n}^{*}\right)-\bar{A}^\star_{n}(u,g)\left(\sqrt{n}(\hat{\theta}-\hat{\theta}^{*})\right)\right]_{+}\\
\leq & \sup_{(u,g)\in\mathcal{U}\times\mathcal{G}}\left|A_{h_{3,F_{n}}}(u,g)\left(h_{4,F_{n}}\nu_{E,n}^{*}\right)-A_{h_{3,F_{n}}}(u,g)\left(\sqrt{n}(\hat{\theta}-\hat{\theta}^{*})\right)\right|\\
 & +\sup_{(u,g)\in\mathcal{U}\times\mathcal{G}}\left[A_{h_{3,F_{n}}}(u,g)\left(\sqrt{n}(\hat{\theta}-\hat{\theta}^{*})\right)-\bar{A}^\star_{n}(u,g)\left(\sqrt{n}(\hat{\theta}-\hat{\theta}^{*})\right)\right]_{+}\\
\leq & C_A\left\Vert \sqrt{n}(\hat{\theta}-\hat{\theta}^{*})-h_{4,F_{n}}\nu_{E,n}^{*}\right\Vert +o_{p}(1)\leq o_{p}(1).
\end{align*}
where the second inequality follows from Lemma \ref{lem:A_h3} and
Lemma \ref{lem:main}.\ref{enu:An=000020-=000020A3F}. The last line
follows from Lemma \ref{lem:nu*}. Then similar to (\ref{eq:T_n^b-1}),
we have 
\begin{align*}
 & \left[\bar{T}_{n,F_{n}}^{*}-\underline{T}_{n}^{*}\right]_{+}\\
\leq & \sup_{(u,g)\in\mathcal{U}\times\mathcal{G}}\left[\frac{\left[\nu_{I,n}^{*}(\cdot)+\bar{\varphi}_{n}(\cdot)+A_{h_{3,F_{n}}}(\cdot)\left(h_{4,F_{n}}\nu_{E,n}^{*}\right)\right]_{+}^{2}}{\sigma_{h_{2,F_{n}}}^{2}(\cdot)+\varepsilon}\right.\\
 & \hfill\left.-\frac{\left[\nu_{I,n}^{*}(\cdot)+\bar{\varphi}_{n}(\cdot)+\bar{A}^\star_{n}\left(\cdot;\sqrt{n}(\hat{\theta}-\hat{\theta}^{*})\right)\right]_{+}^{2}}{\sigma_{h_{2,F_{n}}}^{2}(\cdot)+\varepsilon}\right]_{+}+o_{p}(1)\\
\leq & \sup_{(u,g)\in\mathcal{U}\times\mathcal{G}}\frac{\left[\nu_{I,n}^{*}(\cdot)+A_{h_{3,F_{n}}}(\cdot)\left(h_{4,F_{n}}\nu_{E,n}^{*}\right)\right]_{+}+\left[\nu_{I,n}^{*}(\cdot)+\bar{A}^\star_{n}\left(\cdot;\sqrt{n}(\hat{\theta}-\hat{\theta}^{*})\right)\right]_{+}}{\sigma_{h_{2,F_{n}}}^{2}(\cdot)+\varepsilon}\\
 & \hfill\times\left[A_{h_{3,F_{n}}}(\cdot)\left(h_{4,F_{n}}\nu_{E,n}^{*}\right)-\bar{A}^\star_{n}\left(\cdot;\sqrt{n}(\hat{\theta}-\hat{\theta}^{*})\right)\right]_{+}+o_{p}(1)=o_{p}(1).
\end{align*}
The invoked Lemmas are the same as (\ref{eq:T_n^b-1}). 
\end{proof}
\begin{lem}
\label{lem:Tn=000020bd}Suppose Assumption \ref{assu:F_U} or \ref{assu:fV=LP} and Assumption
\ref{assu:F_0}--\ref{assu:fullrank=000020Lambda}
hold. Then for any sequence $\{F_{n}\}\in\text{SubSeq}(h_{2,0})$
with $F_n\in\mathcal{F}_0$ for all $n$ and $h_{2,0}\in\mathcal{H}_{2,cpt}$, $
\left[T_{n}-\bar{T}_{n,F_{n}}\right]_{+}=o_{p}(1)$,
where $\bar{T}_{n,F_{n}}$ is given in (\ref{eq:T_n,F=000020bar}). 
\end{lem}
\begin{proof}
Part 1, suppose Assumption \ref{assu:F_U} holds. Note that 
\begin{align}
 & \sqrt{n}\bar{m}_{I}(u,g;\hat{\theta})\nonumber \\
= & \sqrt{n}\left(\bar{m}_{I}(u,g;\theta_{F_{n}})-E_{F_{n}}\left[m_{I}(W_{i},u,g;\theta_{F_{n}})\right]\right)+\sqrt{n}E_{F_{n}}\left[m_{I}(W_{i},u,g;\theta_{F_{n}})\right]\nonumber \\
 & +\sqrt{n}\left(\bar{m}_{I}(u,g;\hat{\theta})-\bar{m}_{I}(u,g;\theta_{F_{n}})\right)\label{eq:s-shat}\\
= & \nu_{I,n,F_{n}}(u,g)+h_{1,n,F_{n}}(u,g)+\frac{\sqrt{n}}{n}\sum_{i=1}^{n}\left(s(u,X_{i};\theta_{F_{n}})-s(u,X_{i};\hat{\theta})\right)g(X_{i}).\label{eq:three=000020elements}
\end{align}
To simplify the last term, let 
\[
c_{i}(u)=c(X_{i}\theta_{F_{n}},u),\;\hat{c}_{i}(u)=c(X_{i}\hat{\theta},u).
\]
Note that 
\begin{align}
 & \frac{\sqrt{n}}{n}\sum_{i=1}^{n}g(X_{i})\left(s(u,X_{i};\theta_{F_{n}})-s(u,X_{i};\hat{\theta})\right)\label{eq:s-shat-g}\\
= & \frac{\sqrt{n}}{n}\sum_{i=1}^{n}g(X_{i})\left(u^{\prime}\pi(X_{i}\theta_{F_{n}}+c_{i}(u) )-u^{\prime}\pi(X_{i}\hat{\theta}+\hat{c}_{i}(u) )\right)\nonumber \\
\leq & \frac{\sqrt{n}}{n}\sum_{i=1}^{n}g(X_{i})\left(u^{\prime}\pi(X_{i}\theta_{F_{n}}+c_{i}(u) )-u^{\prime}\pi(X_{i}\hat{\theta}+c_{i}(u) )\right)\label{eq:diffupi}\\
= & \frac{1}{n}\sum_{i=1}^{n}g(X_{i})u^{\prime}\nabla\pi(X_{i}\bar{\theta}_{i,u}+c_{i}(u) )X_{i}\sqrt{n}(\theta_{F_{n}}-\hat{\theta})\label{eq:mean=000020value}\\
= & \frac{1}{n}\sum_{i=1}^{n}g(X_{i})u^{\prime}\nabla\pi(X_{i}\theta_{F_{n}}+c_{i}(u) )X_{i}h_{4,F_{n}}\nu_{E,n,F_{n}}+o_{p}(1)\label{eq:sim=000020new=000020term}\\
\leq & \left\Vert h_{4,F_{n}}\nu_{E,n,F_{n}}\right\Vert \frac{1}{n}\sum_{i=1}^{n}g(X_{i})\overline{\psi}(X_{i},\xi_{n},u,\theta_{F_{n}})+o_{p}(1)\label{eq:varphi=000020term}\\
= & A_{h_{3,F_{n}}}(u,g;h_{4,F_{n}}\nu_{E,n,F_{n}})+o_{p}(1)\label{eq:A_3F}
\end{align}
The first equality is by definition. The first inequality follows
from 
\[
u^{\prime}\pi(X_{i}\hat{\theta}+c_{i}(u) )-u^{\prime}\pi(X_{i}\hat{\theta}+\hat{c}_{i}(u) )\leq0
\]
since $\hat{c}_{i}$ is the maximizer. (\ref{eq:mean=000020value})
follows from the mean value theorem, with $\bar{\theta}_{i,u}$ between
$\hat{\theta}$ and $\theta_{F_{n}}$ (which is in $\Theta$ by convexity).
(\ref{eq:sim=000020new=000020term}) follows from Lemma \ref{lem:hat=000020theta=000020dist}
and Lemma \ref{lem:Lip_pi}.\ref{enu:D=000020pi}, $\nabla\pi(X_{i}\theta+c_{i}(u) )$
Lipschitz continuous in $\theta$ and Assumption \ref{assu:F}.\ref{enu:Ex}.
The resulting $o_{p}(1)$ is bounded by 
\begin{align*}
 & n^{-1/2}\sqrt{TJ}(\sqrt{T-1}M_{V}^{2}+L_{V})n^{-1}\sum_{i=1}^{n}\left\Vert X_{i}\right\Vert ^{2}\left\Vert \sqrt{n}(\hat{\theta}-\theta_{F_{n}})\right\Vert ^{2}\\
 & \qquad+\sqrt{T+1}M_{V}n^{-1}\sum_{i=1}^{n}\left\Vert X_{i}\right\Vert \left\Vert \sqrt{n}(\hat{\theta}-\theta_{F_{n}})+h_{4,F_{n}}\nu_{E,n,F_{n}}\right\Vert 
\end{align*}
which does not depend on $(u,g)$. In (\ref{eq:varphi=000020term}),
$\xi_{n}=h_{4,F_{n}}\nu_{E,n,F_{n}}/\left\Vert h_{4,F_{n}}\nu_{E,n,F_{n}}\right\Vert $
(any fixed $\xi_{0}\in\Xi$ if $h_{4,F_{n}}\nu_{E,n,F_{n}}=0$,
in which case both sides are zero) and it follows from Lemma \ref{lem:penalized}.\ref{enu:(Sandwich)-},
since $c_{i}(u)$ is a maximizer and therefore lies in $\mathcal{C}_{\eta/2}(X_{i},u,\theta_{F_{n}})$,
and $g\in[0,1]$. Note that if $c_{i}(u)$ is infinite, the continuous
endpoint extension justifies the same inequality. The last line follows
from Lemma \ref{lem:main}.\ref{eq:ulln}, the supremum over $\xi\in\Xi$
in (\ref{eq:phi-h31}) covering the random direction $\xi_{n}$, together
with $\left\Vert h_{4,F_{n}}\nu_{E,n,F_{n}}\right\Vert =O_{p}(1)$.

Then we have 
\begin{align*}
T_{n} & =\sup_{u\in\mathcal{U}}\int_{\mathcal{G}}n\frac{\left[\bar{m}_{I}(u,g;\hat{\theta})\right]_{+}^{2}}{\hat{\sigma}_{n}^{2}(u,g;\hat{\theta})+\varepsilon}\text{d}Q(g)\\
 & \leq\sup_{u\in\mathcal{U}}\int_{\mathcal{G}}\frac{\left[\nu_{I,n,F_{n}}(u,g)+h_{1,n,F_{n}}(u,g)+A_{h_{3,F_{n}}}(u,g;h_{4,F_{n}}\nu_{E,n,F_{n}})\right]_{+}^{2}}{\hat{\sigma}_{n}^{2}(u,g;\hat{\theta})+\varepsilon}\text{d}Q(g)+o_{p}(1)\\
 & =\bar{T}_{n,F_{n}}+o_{p}(1)
\end{align*}
where the second line follows from (\ref{eq:three=000020elements}),
(\ref{eq:A_3F}), Lemma \ref{lem:nu=000020conv=000020d}.\ref{enu:sigmahat=000020hat=000020conv}
and 
\begin{align*}
 & \left[\nu_{I,n,F_{n}}(u,g)+h_{1,n,F_{n}}(u,g)+A_{h_{3,F_{n}}}(u,g;h_{4,F_{n}}\nu_{E,n,F_{n}})\right]_{+}^{2}\\
\leq & \left[\nu_{I,n,F_{n}}(u,g)+A_{h_{3,F_{n}}}(u,g;h_{4,F_{n}}\nu_{E,n,F_{n}})\right]_{+}^{2}=O_{p}(1)
\end{align*}
by Lemma \ref{lem:main}.\ref{enu:Ah3F=000020=00003D=000020Op1}.

Part 2, suppose Assumption \ref{assu:fV=LP} holds. We need
to revise (\ref{eq:diffupi})-(\ref{eq:A_3F}). Let $\upsilon_{n}=\sqrt{n}(\theta_{F_{n}}-\hat{\theta})$
and $\xi_{n}=\upsilon_{n}/\left\Vert \upsilon_{n}\right\Vert $ (a
fixed $\xi_{0}\in\Xi$ if $\upsilon_{n}=0$), and let $C_{\psi}$
be the constant in Lemma \ref{lem:phia-phib}. Let $\mathcal{E}_{n}$
be the event $\max_{i\leq n}\left\Vert X_{i}\right\Vert \left\Vert \hat{\theta}-\theta_{F_{n}}\right\Vert \leq\min\left\{ \eta/(4\sqrt{2T}),r/2\right\} $.
By Lemma \ref{lem:maxX}, $P_{F_{n}}(\mathcal{E}_{n})\rightarrow1$.
On $\mathcal{E}_{n}$, for every $i\leq n$ the hypothesis of Lemma
\ref{lem:LP=000020diff=000020bd} holds, since $2\sqrt{2T}\left\Vert X_{i}\right\Vert \left\Vert \theta_{F_{n}}-\hat{\theta}\right\Vert \leq\eta/2$,
and so does the hypothesis of Lemma \ref{lem:phia-phib} with $(\beta,b)=(0,r/2)$
at any point $\bar{\theta}_{i,u}$ of the segment between $\hat{\theta}$
and $\theta_{F_{n}}$, since $\left\Vert X_{i}\right\Vert \left\Vert \bar{\theta}_{i,u}-\theta_{F_{n}}\right\Vert \leq\left\Vert X_{i}\right\Vert \left\Vert \hat{\theta}-\theta_{F_{n}}\right\Vert \leq r/2$.
Hence, on $\mathcal{E}_{n}$, 
\begin{align*}
(\ref{eq:diffupi})\leq & \left\Vert \upsilon_{n}\right\Vert \frac{1}{n}\sum_{i=1}^{n}g(X_{i})\overline{\psi}_{0}(X_{i},\xi_{n},u,\bar{\theta}_{i,u})\\
\leq & \left\Vert \upsilon_{n}\right\Vert \frac{1}{n}\sum_{i=1}^{n}g(X_{i})\overline{\psi}_{r/2}(X_{i},\xi_{n},u,\theta_{F_{n}})+\left\Vert \upsilon_{n}\right\Vert C_{\psi}\frac{1}{n}\sum_{i=1}^{n}\left\Vert X_{i}\right\Vert ^{2}\left\Vert \hat{\theta}-\theta_{F_{n}}\right\Vert \\
= & \left\Vert \upsilon_{n}\right\Vert h_{3,F_{n}}(u,g)(\xi_{n})+o_{p}(1)=A_{h_{3,F_{n}}}(u,g;\upsilon_{n})+o_{p}(1)\\
= & A_{h_{3,F_{n}}}(u,g;h_{4,F_{n}}\nu_{E,n,F_{n}})+o_{p}(1),
\end{align*}
where the first inequality follows from Lemma \ref{lem:LP=000020diff=000020bd}
applied for each $i$ with $\theta=\theta_{F_{n}}$, $\tilde{\theta}=\hat{\theta}$
(the intermediate point $\bar{\theta}_{i,u}$ depends on $i$ and
$u$), the second inequality is Lemma \ref{lem:phia-phib} with $(\beta,b)=(0,r/2)$
and $g\leq1$. The first equality follows from $\left\Vert \upsilon_{n}\right\Vert =O_{p}(1)$
(Lemma \ref{lem:hat=000020theta=000020dist}), $n^{-1}\sum_{i}\left\Vert X_{i}\right\Vert ^{2}=O_{p}(1)$
(Assumption \ref{assu:F}.\ref{enu:Ex}), $\hat{\theta}-\theta_{F_{n}}=o_{p}(1)$,
and Lemma \ref{lem:main}.\ref{eq:ulln}, whose supremum over $\xi\in\Xi$
covers the random direction $\xi_{n}$. The second equality is the
definition of $A_{h_{3,F_{n}}}$, and the last equality follows from
Lemma \ref{lem:A_h3} and Lemma \ref{lem:hat=000020theta=000020dist}.
All $o_{P}(1)$ terms are uniform in $(u,g)$. The rest of the proof
is the same as Part 1. 
\end{proof}
\begin{lem}
\label{lem:main}Suppose Assumptions \ref{assu:F_0}--\ref{assu:fullrank=000020Lambda} hold, let $\{F_{n}\in\mathcal{F}_{0}:n\geq1\}$ be a sequence of distributions with $\{W_{n,i}:i\leq n\}$ row-wise i.i.d. and $W_{n,i}\sim F_{n}$, and let $\upsilon_{n}$ be random vectors in $\mathbb{R}^{K}$, possibly depending on the bootstrap draws, with $\upsilon_{n}=O_{P}(1)$ under the joint law of the data and the bootstrap draws. 
\begin{enumerate}
\item \label{eq:ulln}If Assumption \ref{assu:F_U} holds, then
\begin{equation}
\sup_{(u,g,\xi)\in\mathcal{U}\times\mathcal{G}\times\Xi}\left|\frac{1}{n}\sum_{i=1}^{n}g(X_{n,i})\overline{\psi}(X_{ni},\xi,u,\theta_{F_{n}})-h_{3,F_{n}}(u,g)(\xi)\right|\xrightarrow{p}0.\label{eq:phi-h31}
\end{equation}
If Assumption \ref{assu:fV=LP} holds, then 
\begin{equation}
\sup_{(u,g,\xi)\in\mathcal{U}\times\mathcal{G}\times\Xi}\left|\frac{1}{n}\sum_{i=1}^{n}g(X_{n,i})\overline{\psi}_{r/2}(X_{ni},\xi,u,\theta_{F_{n}})-h_{3,F_{n}}(u,g)(\xi)\right|\xrightarrow{p}0.\label{eq:phi-h32}
\end{equation}
\item \label{enu:An=000020-=000020A3F}If Assumption \ref{assu:F_U} holds,
then 
\begin{equation}
\sup_{(u,g)\in\mathcal{U}\times\mathcal{G}}\left|\bar{A}^\star_{n}(u,g;\upsilon_{n})-A_{h_{3,F_{n}}}(u,g;\upsilon_{n})\right|\xrightarrow{p}0.\label{eq:An-Ah3-1}
\end{equation}
If Assumption \ref{assu:fV=LP} holds, then 
\begin{equation}
\sup_{(u,g)\in\mathcal{U}\times\mathcal{G}}\left[A_{h_{3,F_{n}}}(u,g;\upsilon_{n})-\bar{A}^\star_{n}(u,g;\upsilon_{n})\right]_{+}\xrightarrow{p}0.\label{eq:An-Ah32}
\end{equation}
\item \label{enu:Ah3F=000020=00003D=000020Op1}If Assumption \ref{assu:F_U}
or \ref{assu:fV=LP} holds, $A_{h_{3,F_{n}}}(u,g;\upsilon_{n})=O_{P}(1)$. 
\end{enumerate}
\end{lem}
\begin{proof}
Part \ref{eq:ulln} (\ref{eq:phi-h31}). We first verify the manageability
of $g(X_{n,i})\overline{\psi}(x_{ni},\xi,u,\theta_{F_{n}})$. (a) Envelope
of $\overline{\psi}$. By Lemma \ref{lem:penalized}.\ref{enu:(Sandwich)-} (both
sides of the sandwich are bounded by $M(x,\xi)$ in absolute value)
and Lemma  \ref{enu:sqrt(T+1)bd}.\ref{enu:sqrt(T+1)2},
\begin{align*}
\left|\overline{\psi}(x_{ni},\xi,u,\theta_{F_{n}})\right| & \leq M(x_{n,i},\xi)\leq\sqrt{T+1}M_{V}\left\Vert x_{n,i}\right\Vert .
\end{align*}
(b) By Lemma \ref{lem:penalized}.\ref{enu:(Lipschitz)--is}, $\overline{\psi}$
is joint Lipschitz in $(\xi,u)$ with constant 
\[
\sqrt{2}\bigl(1+\tfrac{8}{\eta}\bigr)\sup_{q}\|\nabla\pi(q)\|\left\Vert x\right\Vert =:\bar F_\psi(x).
\]

\noindent Hence for any nonnegative weights $\alpha=(\alpha_{1},\dots,\alpha_{n})$
and any $(\xi,u),(\tilde{\xi},\tilde{u})\in\Xi\times\mathcal{U}$,
\begin{equation}
\sum_{i=1}^{n}\Big(\alpha_{i}\overline{\psi}(x_{ni},\xi,u,\theta_{F_{n}})-\alpha_{i}\overline{\psi}(x_{ni},\tilde{\xi},\tilde{u},\theta_{F_{n}})\Big)^{2}\le2\left\Vert \alpha\odot \bar F_{\psi,n}\right\Vert ^{2}\left\Vert (\xi,u)-(\tilde{\xi},\tilde{u})\right\Vert ^{2}.\label{eq:Lip=000020phi}
\end{equation}
where $\bar F_{\psi,n}=(\bar F_\psi(x_{n1}),\dots,\bar F_\psi(x_{nn}))$. Let $\Phi_{n(x_{1},...,x_{n})}=\left\{ \left(\overline{\psi}(x_{ni},\xi,u,\theta_{F_{n}})\right)_{i=1}^{n}:(\xi,u)\in\Xi\times\mathcal{U}\right\} $.
Then, (\ref{eq:Lip=000020phi}) implies that, for all $\zeta\in(0,1]$,
\[
D(\zeta\left\Vert \alpha\odot \bar F_{\psi,n}\right\Vert ,\alpha\odot\Phi_{n(x_{1},...,x_{n})})\le C/\zeta^{J+K}
\]
for some constant $C<\infty$, since $\Xi\times\mathcal{U}$ is a
compact subset of $\mathbb{R}^{K+J}$. Assumption PS2 in
AS17 holds because $\int_{0}^{1}\sqrt{\log C-(J+K)\log\zeta}d\zeta<\infty$,
so the array is manageable w.r.t. the envelopes $\{\bar F_\psi(x_{ni})\}$ (AS13, and the argument is as in AS17, Lemma 9.1). By Lemma 3
in AS13 (specifically, the verification of Assumption M(c)), 
\[
\left\{ g(X_{n,i}):g\in\mathcal{G}_{c-cube},i\leq n,n\geq1\right\} 
\]
 are manageable with respect to the constant envelope function $G=1$.
Together with Lemma D.5 in AS17, 
\[
\left\{ g(X_{n,i})\overline{\psi}(x_{ni},\xi,u,\theta_{F_{n}}):u\in\mathcal{U},g\in\mathcal{G},\xi\in\Xi,i\leq n,n\geq1\right\} 
\]
 is manageable with respect to $\left\{ \bar F_\psi(x_{ni}):i\leq n,n\geq1\right\} $. 

\noindent In addition, by Assumption \ref{assu:F}.\ref{enu:Ex},
for $\bar{\eta}\in(0,1)$ with $1+\bar{\eta}\le2+\delta$, 
\[
n^{-1}\sum_{i\le n}E_{F_{n}}\bar F_\psi(x_{ni})^{1+\bar{\eta}}=CE_{F_{n}}\left\Vert X\right\Vert ^{1+\bar{\eta}}\le C\big(\sup_{n}E_{F_{n}}\left\Vert X\right\Vert ^{2+\delta}\big)^{\frac{1+\bar{\eta}}{2+\delta}}<\infty.
\]
Therefore, AS13 Lemma E2 gives (\ref{eq:phi-h31}).

Part \ref{eq:ulln} (\ref{eq:phi-h32}). The proof is the same as
(\ref{eq:phi-h31}), with Lemma \ref{lem:LP}.\ref{enu:(Sandwich)LP}
and \ref{lem:LP}.\ref{enu:(Lipschitz)LP}, applied with $r/2$
in place of $r$, in place of Lemma \ref{lem:penalized}.\ref{enu:(Sandwich)-}
and \ref{lem:penalized}.\ref{enu:(Lipschitz)--is}.

Part \ref{enu:An=000020-=000020A3F} (\ref{eq:An-Ah3-1}). Let $\xi_{n}=\upsilon_{n}/\left\Vert \upsilon_{n}\right\Vert $
if $\left\Vert \upsilon_{n}\right\Vert \neq0$ and $\xi_{0}\in\Xi$
otherwise, then 
\begin{align*}
 & \sup_{(u,g)\in\mathcal{U}\times\mathcal{G}}\left|\bar{A}^\star_{n}(u,g;\upsilon_{n})-A_{h_{3,F_{n}}}(u,g;\upsilon_{n})\right|\\
= & \sup_{(u,g)\in\mathcal{U}\times\mathcal{G}}\left\Vert \upsilon_{n}\right\Vert \left|\frac{1}{n}\sum_{i=1}^{n}g(X_{i})\overline{\psi}(X_{i},\xi_{n},u,\hat{\theta})-h_{3,F_{n}}(u,g)(\xi_{n})\right|\\
\leq & \left\Vert \upsilon_{n}\right\Vert \sup_{(u,g)\in\mathcal{U}\times\mathcal{G}}\left|\frac{1}{n}\sum_{i=1}^{n}g(X_{i})\left(\overline{\psi}(X_{i},\xi_{n},u,\hat{\theta})-\overline{\psi}(X_{i},\xi_{n},u,\theta_{F_{n}})\right)\right|\\
 & +\left\Vert \upsilon_{n}\right\Vert \sup_{(u,g)\in\mathcal{U}\times\mathcal{G}}\left|\frac{1}{n}\sum_{i=1}^{n}g(X_{i})\overline{\psi}(X_{i},\xi_{n},u,\theta_{F_{n}})-h_{3,F_{n}}(u,g)(\xi_{n})\right|\\
\leq & \left\Vert \upsilon_{n}\right\Vert \frac{L}{n}\sum_{i=1}^{n}\left\Vert X_{i}\right\Vert ^{2}\left\Vert \hat{\theta}-\theta_{F_{n}}\right\Vert +\left\Vert \upsilon_{n}\right\Vert \sup_{(u,g,\xi)\in\mathcal{U}\times\mathcal{G}\times\Xi}\left|\frac{1}{n}\sum_{i=1}^{n}g(X_{i})\overline{\psi}(X_{i},\xi,u,\theta_{F_{n}})-h_{3,F_{n}}(u,g)(\xi)\right|\\
= & o_{p}(1)
\end{align*}
where the second inequality follows from Lemma \ref{lem:penalized}.\ref{enu:(Lipschitz-in-theta)}
and $g\in[0,1]$, and the last line follows from $\hat{\theta}=\theta_{F_{n}}+o_{p}(1)$,
$n^{-1}\sum_{i}\left\Vert X_{i}\right\Vert ^{2}=O_{p}(1)$ and (\ref{eq:ulln}). 

Part \ref{enu:An=000020-=000020A3F} (\ref{eq:An-Ah32}). Note that
\begin{align*}
 & \sup_{(u,g)\in\mathcal{U}\times\mathcal{G}}\left[A_{h_{3,F_{n}}}(u,g;\upsilon_{n})-\bar{A}^\star_{n}(u,g;\upsilon_{n})\right]_{+}\\
\leq & \left\Vert \upsilon_{n}\right\Vert \sup_{(u,g)\in\mathcal{U}\times\mathcal{G}}\left[h_{3,F_{n}}(u,g)(\xi_{n})-n^{-1}\sum_{i=1}^{n}g(X_{i})\overline{\psi}_{r/2}(X_{i},\xi_{n},u,\theta_{F_{n}})\right]_{+}\\
 & +\left\Vert \upsilon_{n}\right\Vert \sup_{(u,g)\in\mathcal{U}\times\mathcal{G}}\left[n^{-1}\sum_{i=1}^{n}g(X_{i})\left(\overline{\psi}_{r/2}(X_{i},\xi_{n},u,\theta_{F_{n}})-\overline{\psi}_{r}(X_{i},\xi_{n},u,\hat{\theta})\right)\right]_{+}\\
\leq & o_{p}(1)+\left\Vert \upsilon_{n}\right\Vert C_{\psi}\sup_{(u,g)\in\mathcal{U}\times\mathcal{G}}n^{-1}\sum_{i=1}^{n}g(X_{i})\left\Vert X_{i}\right\Vert ^{2}\left\Vert \theta_{F_{n}}-\hat{\theta}\right\Vert \text{ w.p.a. 1}=o_{p}(1)
\end{align*}
where the second inequality follows from (\ref{eq:phi-h32}) for the
first term, and for the second term from Lemma \ref{lem:phia-phib}
with $(\beta,b)=(r/2,r)$, $\theta=\theta_{F_{n}}$, $\tilde{\theta}=\hat{\theta}$,
whose hypothesis $\left\Vert X_{i}\right\Vert \left\Vert \theta_{F_{n}}-\hat{\theta}\right\Vert \leq r/2$
holds for all $i\leq n$ with probability approaching one by Lemma \ref{lem:maxX}, and
$C_{\psi}$ is the constant of Lemma \ref{lem:phia-phib}.

Part \ref{enu:Ah3F=000020=00003D=000020Op1}. Note that 
\begin{align*}
\sup_{(u,g)\in\mathcal{U}\times\mathcal{G}}\left|A_{h_{3,F_{n}}}(u,g;\upsilon_{n})\right| & \leq\left\Vert \upsilon_{n}\right\Vert \sup_{F\in\mathcal{F}}\sup_{(u,g,\xi)\in\mathcal{U}\times\mathcal{G}\times\Xi}\left|h_{3,F}(u,g)(\xi)\right| \\
&\leq\sqrt{T+1}M_{V}\big(\bar{B}\big)^{\frac{1}{2+\delta}}\left\Vert \upsilon_{n}\right\Vert =O_{p}(1)
\end{align*}
where the first inequality follows from the definition of $A_{h_{3,F_{n}}}$,
the second inequality follows from Lemma \ref{lem:Lip_pi}.\ref{enu:phi=000020bd}.
\end{proof}
In the following lemmas we use the covariance kernel at $\theta\in\Theta$
and its sample analogue, 
\begin{align*}
h_{2,F}(u,g,\tilde{u},\tilde{g};\theta) & =\text{cov}_{F}\left(m(W_{i},u,g;\theta),m(W_{i},\tilde{u},\tilde{g};\theta)\right)\\
\hat{h}_{2,n}(u,g,\tilde{u},\tilde{g};\theta) & =\frac{1}{n}\sum_{i\leq n}m(W_{i},u,g;\theta)m(W_{i},\tilde{u},\tilde{g};\theta)^{\prime}-\bar{m}(u,g;\theta)\bar{m}(\tilde{u},\tilde{g};\theta)^{\prime},
\end{align*}
so that $h_{2,F}(u,g,\tilde{u},\tilde{g})=h_{2,F}(u,g,\tilde{u},\tilde{g};\theta_{F})$
is the kernel in (\ref{eq:h=0000202,F}), $\hat{\sigma}_{n}^{2}(u,g,\theta)=[\hat{h}_{2,n}(u,g,u,g;\theta)]_{11}$
and $\sigma_{F}^{2}(u,g)=[h_{2,F}(u,g,u,g)]_{11}$. We write $\hat{h}_{2,n}(\cdot;\theta)$
and $h_{2,F}(\cdot;\theta)$ for the kernels $(u,g,\tilde{u},\tilde{g})\mapsto\hat{h}_{2,n}(u,g,\tilde{u},\tilde{g};\theta)$
and $(u,g,\tilde{u},\tilde{g})\mapsto h_{2,F}(u,g,\tilde{u},\tilde{g};\theta)$. 
\begin{lem}
\label{lem:nu=000020conv=000020d}Suppose Assumption \ref{assu:F_U}
or \ref{assu:fV=LP}, \ref{assu:F}, \ref{assu:m_theta}, and \ref{assu:fullrank=000020Lambda} hold. Let $\{W_{n,i}:i\leq n,n\geq1\}$
be a row-wise i.i.d. triangular array with $W_{n,i}\sim F_{n}\in\mathcal{F}$. Then:
\begin{enumerate}
\item \label{enu:nu=000020conv}For any $\left\{ F_{a_{n}}:n\geq1\right\} \in\text{SubSeq}(h_{2,0})$,
$(\nu_{I,a_{n},F_{a_{n}}}(\cdot),\nu_{E,a_{n},F_{a_{n}}})\Rightarrow\nu_{h_{2,0}}(\cdot)$
as $\mathbb{R}^{d+1}$-valued stochastic processes on $\mathcal{U}\times\mathcal{G}$,
where the left-hand side is defined in (\ref{eq:nu=000020def}) with
the moment functions evaluated at $\theta_{F_{a_{n}}}$.
\item \label{enu:signahat=000020conv}For any sequence $\left\{ F_{n}\in\mathcal{F}:n\geq1\right\} $,
$\sup_{\theta\in\Theta}d\left(\hat{h}_{2,n}(\cdot;\theta),h_{2,F_{n}}(\cdot;\theta)\right)\xrightarrow{p}0$
as $n\rightarrow\infty$.
\item \label{enu:sigmahat=000020hat=000020conv}For any sequence $\left\{ F_{n}\in\mathcal{F}:n\geq1\right\} $, such that $F_n\in\mathcal{F}_0$ for all $n$ or $F_n=F$ for all $n$,
$d\left(\hat{h}_{2,n}(\cdot;\hat{\theta}),h_{2,F_{n}}(\cdot;\theta_{F_{n}})\right)\xrightarrow{p}0$
as $n\rightarrow\infty$. In particular, for any $\left\{ F_{a_{n}}:n\geq1\right\} \in\text{SubSeq}(h_{2,0})$,
with $F_{a_n}\in\mathcal{F}_0$ for all $n$ or $F_{a_n}=F$ for all $n$,
$d\left(\hat{h}_{2,a_{n}}(\cdot;\hat{\theta}),h_{2,0}\right)\xrightarrow{p}0$. 
\end{enumerate}
\end{lem}
\begin{proof}
Note that Part \ref{enu:nu=000020conv} is AS17 Assumption PS4(i)
with $\theta_{a_{n}}=\theta_{F_{a_{n}}}$, thus by AS17 Lemma D.2
(a), it suffices to verify AS17 Assumption M, PS1 and PS2. We verify
them for the larger index set $\mathcal{U}\times\mathcal{G}\times\Theta$,
which implies the conditions for the index set $\mathcal{U}\times\mathcal{G}$
at any fixed $\theta$ with the same envelope, and can be used in the
proof of Part \ref{enu:signahat=000020conv}. For $X$ with finite
support, Assumption M holds trivially as it contains finitely many
$g$ functions. Otherwise $\mathcal{G}=\mathcal{G}_{c-cube}$, and
Assumption M holds by AS13 Lemma 3. Assumption PS1(a) and (b) follow
from Assumption \ref{assu:F}.\ref{enu:cpt=000020Theta} and \ref{assu:F}.\ref{enu:i.i.d.},
(c) holds trivially with $\sigma_{F}\equiv1$, since the moment functions are not normalized by their standard deviations. As for Assumption PS1 (d) (e), for $m_E$,
it follows from Assumption \ref{assu:m_theta}.\ref{enu:m=000020bdd},
and for $m_{I}(W,u,1;\theta)$, it follows from $\left|m_{I}(W,u,1;\theta)\right|\leq2$.
Thus 
\begin{equation}
B_{1}(W)+B_{2}(W)+\sqrt{8+2TJM_{V}^{2}\left\Vert X\right\Vert ^{2}}\label{eq:envelop}
\end{equation}
is a valid envelope, where $M_{V}$ is defined in Assumption \ref{assu:F_U}
and $B_{1}$ and $B_{2}$ are defined in Assumption \ref{assu:m_theta}.\ref{enu:m=000020bdd}
and \ref{assu:m_theta}.\ref{enu:derivative}. In addition, $\sup_{F\in\mathcal{F}}E_{F}\left[\left(B_{1}(W)+B_{2}(W)+\sqrt{8+2TJM_{V}^{2}\left\Vert X\right\Vert ^{2}}\right)^{2+\delta}\right]<\infty$.

Then we show that Assumption PS2 holds with envelopes (\ref{eq:envelop}).
First, we show that the triangular array of $\left\{ m_{I}(W_{n,i},u,1;\theta):u\in\mathcal{U},\theta\in\Theta,i\leq n,n\geq1\right\} $
is manageable with respect to the envelope function $\left\{ \sqrt{8+2TJM_{V}^{2}\left\Vert X_{n,i}\right\Vert ^{2}}:i\leq n,n\geq1\right\} $.
To see this, for any non-negative $n$-vector $\alpha:=(\alpha_{1},...,\alpha_{n})$,
any $u,\tilde{u}\in\mathcal{U}$, and any $n$ realizations $(W_{1},...,W_{n})$
of $W$ under $F_{n}$, we have 
\begin{align}
 & \sum_{i=1}^{n}\left(\alpha_{i}m_{I}(W_{n,i},u;\theta)-\alpha_{i}m_{I}(W_{n,i},\tilde{u};\tilde{\theta})\right)^{2}\nonumber \\
\leq & \sum_{i=1}^{n}\alpha_{i}^{2}\left(2\left\Vert u-\tilde{u}\right\Vert +\sqrt{TJ}M_{V}\left\Vert X_{n,i}\right\Vert \left\Vert \theta-\tilde{\theta}\right\Vert \right)^{2}\nonumber \\
\leq & \sum_{i=1}^{n}\left(8\left\Vert u-\tilde{u}\right\Vert ^{2}+2TJM_{V}^{2}\left\Vert X_{n,i}\right\Vert ^{2}\left\Vert \theta-\tilde{\theta}\right\Vert ^{2}\right)\alpha_{i}^{2}\nonumber \\
\leq & \sum_{i=1}^{n}\left(\sqrt{8+2TJM_{V}^{2}\left\Vert X_{n,i}\right\Vert ^{2}}\alpha_{i}\right)^{2}\left(\left\Vert u-\tilde{u}\right\Vert ^{2}+\left\Vert \theta-\tilde{\theta}\right\Vert ^{2}\right)\label{eq:Lip}
\end{align}
where the first inequality follows from Lemma \ref{lem:Lip_pi}.\ref{enu:mDelta=000020-=000020mDelta}.
Let 
\[
\mathcal{F}_{n(W_{1},...,W_{n})}=\left\{ (m_{I}(W_{i},u,1;\theta))_{i=1}^{n}:u\in\mathcal{U},\theta\in\Theta\right\} 
\]
 and let 
\begin{equation}
\overrightarrow{M}_{n}(W_{1},...,W_{n})=\left(\sqrt{2TJM_{V}^{2}\left\Vert X_{n,1}\right\Vert ^{2}+8},...,\sqrt{2TJM_{V}^{2}\left\Vert X_{n,n}\right\Vert ^{2}+8}\right)^{\prime}.\label{eq:M_n}
\end{equation}
Then, (\ref{eq:Lip}) implies that, for all $\zeta\in(0,1]$, 
\[
D\left(\zeta\left\Vert \alpha\odot\overrightarrow{M}_{n}(W_{n,1},...,W_{n,n})\right\Vert ,\alpha\odot\mathcal{F}_{n(W_{1},...,W_{n})}\right)\leq D\left(\zeta,\mathcal{U}\times\Theta\right)\leq C/\zeta^{K+J},
\]
for some constant $C<\infty$. Assumption PS2 holds because 
\[
\int_{0}^{1}\sqrt{\log C-(K+J)\log\zeta}\text{d}\zeta=2C^{1/(K+J)}(K+J)^{-1}\int_{\sqrt{\log C}}^{\infty}x^{2}e^{-x^{2}/(K+J)}\text{d}x<\infty.
\]
Finally, by AS17 Lemma D.5 the products $\left\{ m_{I}(W_{n,i},u;\theta)g(X_{n,i}):(u,g,\theta)\in\mathcal{U}\times\mathcal{G}\times\Theta,i\leq n,n\geq1\right\} $
are manageable with respect to the envelope (\ref{eq:M_n}).

Second, $m_E(W_{n,i};\theta)$ does not depend on $(u,g)$,
and by Lemma \ref{lem:manageability} the triangular array $\left\{ m_E(W_{n,i};\theta):u\in\mathcal{U},\theta\in\Theta,i\leq n,n\geq1\right\} $
is manageable with respect to the envelopes $\left(B_{1}+B_{2}\right)(W_{n,i})$.
In sum, for all sequences $\left\{ F_{n}\in\mathcal{F}:n\geq1\right\} $,
the triangular array of processes 
\[
\left\{ m_{E,j}(W_{n,i};\theta):u\in\mathcal{U},g\in\mathcal{G},\theta\in\Theta,i\leq n,n\geq1\right\} ,\left\{ m_{I}(W_{n,i},u,g;\theta):u\in\mathcal{U},g\in\mathcal{G},\theta\in\Theta,i\leq n,n\geq1\right\} 
\]
 are manageable with respect to the envelopes 
\[
\left\{ B_{1}(W_{n,i})+B_{2}(W_{n,i})+\sqrt{2TJM_{V}^{2}\left\Vert X_{n,i}\right\Vert ^{2}+8}:i\leq n,n\geq1\right\} .
\]

Part \ref{enu:signahat=000020conv} is a uniform law of large numbers
centered at $F_{n}$. Note that each entry of $\hat{h}_{2,n}(u,g,\tilde{u},\tilde{g};\theta)$
is a sample second moment $n^{-1}\sum_{i}m_{j}(W_{n,i},u,g;\theta)m_{l}(W_{n,i},\tilde{u},\tilde{g};\theta)$,
$j,l=1,...,(d+1)$, minus a product of two sample means. The triangular
arrays $\left\{ m_{j}(W_{n,i},u,g;\theta):(u,g,\theta)\in\mathcal{U}\times\mathcal{G}\times\Theta\right\} $
are manageable with respect to the envelope (\ref{eq:envelop}) by
the argument above, so by AS17 Lemma D.5 the products $\left\{ m_{j}(W_{n,i},u,g;\theta)m_{l}(W_{n,i},\tilde{u},\tilde{g};\theta):(u,g,\tilde{u},\tilde{g},\theta)\right\} $
are manageable with respect to the squared envelope, which has a finite
$(1+\delta/2)$ moment uniformly in $F\in\mathcal{F}$. Then, by AS13
Lemma E2, we have the uniform convergence of the sample second moments
to $E_{F_{n}}[m_{j}m_{l}]$ and of the sample means to $E_{F_{n}}[m_{j}]$,
uniformly over $(u,g,\tilde{u},\tilde{g},\theta)$, which implies
Part \ref{enu:signahat=000020conv}.

To show Part \ref{enu:sigmahat=000020hat=000020conv}, 
\begin{align*}
d\left(\hat{h}_{2,n}(\cdot;\hat{\theta}),h_{2,F_{n}}(\cdot;\theta_{F_{n}})\right) & \leq d\left(\hat{h}_{2,n}(\cdot;\hat{\theta}),h_{2,F_{n}}(\cdot;\hat{\theta})\right)+d\left(h_{2,F_{n}}(\cdot;\hat{\theta}),h_{2,F_{n}}(\cdot;\theta_{F_{n}})\right)\\
 & \leq\sup_{\theta\in\Theta}d\left(\hat{h}_{2,n}(\cdot;\theta),h_{2,F_{n}}(\cdot;\theta)\right)+C_h\left\Vert \hat{\theta}-\theta_{F_{n}}\right\Vert =o_{p}(1)
\end{align*}
where the $o_{p}(1)$ follows from (1) Part \ref{enu:signahat=000020conv}
and (2) Lemma \ref{lem:Lip_pi}.\ref{enu:h2=000020-=000020h2} and
Lemma \ref{lem:hat=000020theta=000020dist}, $\hat{\theta}-\theta_{F_{n}}=o_{p}(1)$.
The last claim of Part \ref{enu:sigmahat=000020hat=000020conv} follows
from $d(h_{2,F_{a_{n}}},h_{2,0})\rightarrow0$ along $\{F_{a_{n}}\}\in\text{SubSeq}(h_{2,0})$. 
\end{proof}
\begin{lem}
\label{lem:nu*=000020conv=000020d=000020PS5}Suppose   Assumptions \ref{assu:F}, \ref{assu:m_theta}, \ref{assu:fullrank=000020Lambda}
hold. Let $\{W_{n,i}:i\leq n,n\geq1\}$ be a row-wise i.i.d. triangular
array with $W_{n,i}\sim F_{n}\in\mathcal{F}$, let $\{W_{n,i}^{*}:i\leq n\}$
be an i.i.d. bootstrap sample from the empirical distribution $\hat{F}_{n}$
of $\{W_{n,i}:i\leq n\}$. For $\theta\in\Theta$ define 
\begin{align*}
\nu_{I,n}^{*}(u,g,\theta) & =\sqrt{n}\left(\bar{m}_{I}^{*}(u,g;\theta)-\bar{m}_{I}(u,g;\theta)\right)\\
\nu_{E,n}^{*}(u,g,\theta) & =\sqrt{n}\left(\bar{m}_{E}^{*}(\theta)-\bar{m}_{E}(\theta)\right)
\end{align*}
so that $\nu_{I,n}^{*}(u,g)$ in (\ref{eq:v^n}) is $\nu_{I,n}^{*}(u,g;\hat{\theta})$
and $\nu_{E,n}^{*}$ in (\ref{eq:v^*=000020theta}) is $\nu_{E,n}^{*}(\hat{\theta})$.
\begin{enumerate}
\item \label{enu:v*} Suppose in addition that Assumption   \ref{assu:F_U}
or \ref{assu:fV=LP} holds. Let $\{a_{n}\}$ be a subsequence of $\{n\}$ and let
$\omega$ be a sample path for which 
\begin{enumerate}
\item $d\left(\hat{h}_{2,a_{n}}(\cdot;\hat{\theta})(\omega),h_{2,0}\right)\rightarrow0$
as $n\rightarrow\infty$ for some covariance kernel $h_{2,0}$ on
$(\mathcal{U}\times\mathcal{G})^{2}$, and
\item Let $\Psi(W)$ denote the envelope in (\ref{eq:envelop}), 
\begin{equation}
\frac{1}{a_{n}}\sum_{i\leq a_{n}}\Psi(W_{a_{n},i})^{2+\delta/2}-E_{F_{a_{n}}}\left[\Psi(W)^{2+\delta/2}\right]\rightarrow0.\label{eq:Psi=000020conv}
\end{equation}
\end{enumerate}
Then, conditional on $\omega$, $\left(\nu_{I,a_{n}}^{*}(\cdot;\hat{\theta}),\nu_{E,a_{n}}^{*}(\hat{\theta})\right)\Rightarrow\nu_{h_{2,0}}(\cdot)$
as stochastic processes on $\mathcal{U}\times\mathcal{G}$. 
\item \label{enu:v*=000020at=000020thetahat}Under the joint law of the
data and the bootstrap draws, for any sequence $\{F_{n}\in\mathcal{F}:n\geq1\}$,
\begin{align}
\sup_{\theta\in\Theta}\left\Vert \frac{1}{n}\sum_{i=1}^{n}m_E(W_{n,i}^{*};\theta)-\frac{1}{n}\sum_{i=1}^{n}m_E(W_{n,i};\theta)\right\Vert  & \xrightarrow{p}0,\nonumber \\
\sup_{\theta\in\Theta}\left\Vert \frac{1}{n}\sum_{i=1}^{n}\frac{\partial m_E(W_{n,i}^{*};\theta)}{\partial\theta^{\prime}}-\frac{1}{n}\sum_{i=1}^{n}\frac{\partial m_E(W_{n,i};\theta)}{\partial\theta^{\prime}}\right\Vert  & \xrightarrow{p}0.\label{eq:Jacobina=000020conv}
\end{align}
\end{enumerate}
\end{lem}
\begin{proof}
Part \ref{enu:v*}. Conditional on $\omega$, $\hat{\theta}=\hat{\theta}(\omega)$
is a fixed element of $\Theta$ and the bootstrap draws are i.i.d.
from $\hat{F}_{a_{n}}$. Hence, $\left\{ m(W_{a_{n},i}^{*},u,g;\hat{\theta}):(u,g)\in\mathcal{U}\times\mathcal{G},i\leq a_{n}\right\} $
is a row-wise i.i.d. triangular array indexed by $(u,g)$ only, whose
conditional covariance kernel is $\hat{h}_{2,a_{n}}(\cdot;\hat{\theta})$.
This is a setting of AS17 Assumption PS5 with $\theta_{a_{n}}=\hat{\theta}(\omega)$,
thus it suffices to verify the condition for AS17 Lemma D.2(b). The
proof is very similar to the proof of Lemma \ref{lem:nu=000020conv=000020d}.\ref{enu:nu=000020conv},
except that (1) we now consider the index set at fixed $\theta$,
while Lemma \ref{lem:nu=000020conv=000020d} is uniform over $\theta\in\Theta$, and 
(2) Assumptions PS1 and PS2 of AS17 hold conditional on $\omega$
for the bootstrap sampling distribution $\hat{F}_{a_{n}}$, with $\delta$
replaced with $\delta/2$. Assumption PS1(d) holds with the envelope
$\Psi$ in (\ref{eq:envelop}). For Assumption PS1(e), let $\hat{M}_{n}=a_{n}^{-1}\sum_{i\leq a_{n}}\Psi(W_{a_{n},i})^{2+\delta/2}$
denote the $(2+\delta/2)$th moment of $\Psi$ under $\hat{F}_{a_{n}}$.
By Jensen's inequality, $E_{F}\left[\Psi(W)^{2+\delta/2}\right]\leq\left(E_{F}\left[\Psi(W)^{2+\delta}\right]\right)^{\frac{2+\delta/2}{2+\delta}}$
is bounded uniformly in $F\in\mathcal{F}$ by Assumption \ref{assu:F}.\ref{enu:Ex}
and \ref{assu:m_theta}, so hypothesis (b) gives $\sup_{n}\hat{M}_{n}<\infty$
along $\omega$. Assumption PS2 holds because the manageability argument
in the proof of Lemma \ref{lem:nu=000020conv=000020d}.\ref{enu:nu=000020conv}
(and Lemma \ref{lem:manageability}) applies to any realization, in
particular to the realized sample, with packing bound that does not
depend on the realization. Then the verification of Assumption PS5
in AS17 Lemma D.2(b), which is that proof carried out conditional
on $\omega$, applies with $\delta/2$ in place of $\delta$. 

Part \ref{enu:v*=000020at=000020thetahat}. Let 
\[
A_{n}=\left\{ \sup_{\theta\in\Theta}\|n^{-1}\sum_{i}m_E(W_{n,i}^{*};\theta)-n^{-1}\sum_{i}m_E(W_{n,i};\theta)\|>\epsilon\right\} .
\]
It suffices to show that every subsequence of $\{n\}$ has a further
subsequence $\{a_{n}\}$ along which $P(A_{a_{n}})\rightarrow0$. 

Let $\Psi_{E}(W)=B_{1}(W)+B_{2}(W)$ and $\bar{\eta}=\min\{\delta,1\}/3$,
and note that $(1+\bar{\eta})(1+\bar{\eta})\leq2+\delta$, so by Jensen's
inequality and Assumption \ref{assu:m_theta},
\begin{equation}
E_{F}\big[\big(\Psi_{E}^{1+\bar{\eta}}\big)^{1+\bar{\eta}}\big]\leq\big(E_{F}\Psi_{E}^{2+\delta}\big)^{(1+\bar{\eta})^{2}/(2+\delta)}\leq C_{\Psi}\label{eq:Psi=000020bd}
\end{equation}
uniformly in $F\in\mathcal{F}$, where $C_{\Psi}$ depends only on
$\bar{B}_{1},\bar{B}_{2},\delta$. By AS13 Lemma E2 with a trivial
index set and envelope $\Psi_{E}^{1+\bar{\eta}}$, 
\[
n^{-1}\sum_{i\leq n}\Psi_{E}(W_{n,i})^{1+\bar{\eta}}-E_{F_{n}}\Psi_{E}^{1+\bar{\eta}}\xrightarrow{p}0
\]
and $E_{F_{n}}\Psi_{E}^{1+\bar{\eta}}\leq C_{\Psi}^{1/(1+\bar{\eta})}$.
Hence, given any subsequence, there is a further subsequence $\{a_{n}\}$
along which $a_{n}^{-1}\sum_{i\leq a_{n}}\Psi_{E}(W_{a_{n},i})^{1+\bar{\eta}}-E_{F_{a_{n}}}\Psi_{E}^{1+\bar{\eta}}\rightarrow0$
almost surely. Let $\bar{\Omega}$ be the set of sample paths $\omega$
for which there exists $N(\omega)<\infty$ such that $a_{n}^{-1}\sum_{i\leq a_{n}}\Psi_{E}(W_{a_{n},i})^{1+\bar{\eta}}\leq C_{\Psi}^{1/(1+\bar{\eta})}+1$
for all $n\geq N(\omega)$. By construction, $P(\bar{\Omega})=1$.

Fix $\omega\in\bar{\Omega}$. Conditional on $\omega$, $\{m_E(W_{a_{n},i}^{*};\theta):\theta\in\Theta,i\leq a_{n},n\geq N(\omega)\}$
is a row-wise i.i.d. triangular array drawn from $\hat{F}_{a_{n}}$,
 with conditional mean $a_{n}^{-1}\sum_{j}m_E(W_{a_{n},j};\theta)$
and conditional envelope moment 
\[
a_{n}^{-1}\sum_{i\leq a_{n}}E^{*}\Psi_{E}(W_{a_{n},i}^{*})^{1+\bar{\eta}}=a_{n}^{-1}\sum_{i\leq a_{n}}\Psi_{E}(W_{a_{n},i})^{1+\bar{\eta}}(\omega)\leq C_{\Psi}^{1/(1+\bar{\eta})}+1
\]
for all $n\geq N(\omega)$. 
In addition, the sequence $\{m_E(W_{a_{n},i}^{*};\theta)\}$ is manageable with respect to the envelope $\Psi_{E}(W_{a_{n},i}^{*})$
by Lemma \ref{lem:manageability}.
Then by AS13 Lemma E2, $P^{*}(A_{a_{n}}\mid\omega)\rightarrow0$.
Since $P^{*}(A_{a_{n}}\mid\omega)\in[0,1]$ and $P(\bar{\Omega})=1$,
 $P(A_{a_{n}})=E\big[P^{*}(A_{a_{n}}\mid\omega)\big]\rightarrow0$ by the bounded convergence theorem,
which proves the first display. The same argument with envelope $B_{2}+B_{3}$
and Assumption \ref{assu:m_theta}.\ref{enu:m_theta_theta-Lipschitz}
gives (\ref{eq:Jacobina=000020conv}).
\end{proof}
\begin{lem}
\label{lem:A_h3}Suppose Assumption \ref{assu:F_U} or \ref{assu:fV=LP} and Assumptions
\ref{assu:F}, \ref{assu:m_theta}, \ref{assu:fullrank=000020Lambda}
hold. For all $F\in\mathcal{F}$, $A_{h_{3,F}}(u,g)$ is Lipschitz
in $\upsilon\in\mathbb{R}^{K}$ with constant $C_A$ and $C_A$
only depends on $\eta,T,J,M_{V}, \bar{B},\delta$.
\end{lem}
\begin{proof}
Let $\upsilon,\tilde{\upsilon}\in\mathbb{R}^{K}$, $Z=\left\Vert \upsilon\right\Vert $,
$\tilde{Z}=\left\Vert \tilde{\upsilon}\right\Vert $, $\xi=\upsilon/Z$
if $Z\neq0$, otherwise $\xi=\xi_{0}\in\Xi$, and $\tilde{\xi}=\tilde{\upsilon}/\tilde{Z}$
if $\tilde{Z}\neq0$, otherwise $\tilde{\xi}=\xi_{0}\in\Xi$. First,
\begin{align}
\left|h_{3,F}(u,g)(\xi)-h_{3,F}(u,g)(\tilde{\xi})\right|\leq & E_{F}\left[\left|\overline{\psi}(X,\xi,u,\theta_{F})-\overline{\psi}(X,\tilde{\xi},u,\theta_{F})\right|\right]\leq L\left\Vert \xi-\tilde{\xi}\right\Vert \label{eq:h3-h3}
\end{align}
where $L=\sqrt{2}(1+\frac{8}{\eta})\sqrt{T+1}M_{V}\bar{B}^{\frac{1}{2+\delta}}$
follows from Lemma \ref{lem:penalized}.\ref{enu:(Lipschitz)--is}
or Lemma \ref{lem:LP}.\ref{enu:(Lipschitz)LP}. Under Assumption
\ref{assu:fV=LP}, we have $\overline{\psi}_{r/2}$ in the place of $\overline{\psi}$
in (\ref{eq:h3-h3}). If $\tilde{Z}\neq0$, then 
\begin{align*}
 & \left|A_{h_{3,F}}(u,g)(\upsilon)-A_{h_{3,F}}(u,g)(\tilde{\upsilon})\right|=\left|Zh_{3,F}(u,g)(\xi)-\tilde{Z}h_{3,F}(u,g)(\tilde{\xi})\right|\\
 & \hfill\leq Z\left|h_{3,F}(u,g)(\xi)-h_{3,F}(u,g)(\tilde{\xi})\right|+\left|Z-\tilde{Z}\right|\left|h_{3,F}(u,g)(\tilde{\xi})\right|\\
 & \hfill\leq LZ\left\Vert \xi-\tilde{\xi}\right\Vert +C\left|Z-\tilde{Z}\right|\\
 & \hfill=L\left\Vert \upsilon-\frac{Z}{\tilde{Z}}\tilde{\upsilon}\right\Vert +C\left|Z-\tilde{Z}\right|\\
 & \hfill\leq L\left\Vert \upsilon-\tilde{\upsilon}\right\Vert +L\left\Vert \tilde{\upsilon}-\frac{Z}{\tilde{Z}}\tilde{\upsilon}\right\Vert +C\left|Z-\tilde{Z}\right|\\
 & \hfill=L\left\Vert \upsilon-\tilde{\upsilon}\right\Vert +L\left|1-\frac{Z}{\tilde{Z}}\right|\left\Vert \tilde{\upsilon}\right\Vert +C\left|Z-\tilde{Z}\right|\\
 & \hfill=L\left\Vert \upsilon-\tilde{\upsilon}\right\Vert +L\left|\tilde{Z}-Z\right|+C\left|Z-\tilde{Z}\right|\\
 & \hfill\leq(2L+C)\left\Vert \upsilon-\tilde{\upsilon}\right\Vert 
\end{align*}
where $C=\sqrt{T+1}M_{V}\big(\bar{B}\big)^{\frac{1}{2+\delta}}$ follows
from Lemma \ref{lem:Lip_pi}.\ref{enu:phi=000020bd}, the last line
follows from $\left|\tilde{Z}-Z\right|=\left|\left\Vert \upsilon\right\Vert -\left\Vert \tilde{\upsilon}\right\Vert \right|\leq\left\Vert \upsilon-\tilde{\upsilon}\right\Vert $.
If $\tilde{Z}=0$, then 
\[
\left|A_{h_{3,F}}(u,g)(\upsilon)-A_{h_{3,F}}(u,g)(\tilde{\upsilon})\right|\leq\left|A_{h_{3,F}}(u,g)(\upsilon)\right|\leq C\left\Vert \upsilon\right\Vert \leq(2L+C)\left\Vert \upsilon-\tilde{\upsilon}\right\Vert ,
\]
where the last inequality follows from $\tilde{\upsilon}=0$.
\end{proof}
\begin{lem}
\label{lem:manageability}Suppose Assumptions \ref{assu:F} and \ref{assu:m_theta}
hold. For any sequence $\{F_{n}\in\mathcal{F}\}$ the row-wise i.i.d.
triangular arrays $\{m_E(W_{n,i};\theta):\theta\in\Theta,i\leq n,n\geq1\}$
and $\left\{ (\partial m_E(W_{n,i};\theta)/\partial\theta^{\prime})_{i\leq n}:\theta\in\Theta,i\leq n,n\geq1\right\} $
are manageable, in the sense of \cite{Pollard:90} Definition 7.9 and
AS13, with respect to the envelopes $((B_{1}+B_{2})(W_{n,i}))_{i\leq n}$
and $((B_{2}+B_{3})(W_{n,i}))_{i\leq n}$, respectively. The same
holds for bootstrap draws $W_{n,i}^{*}$ from the empirical distribution,
conditional on any sample path.
\end{lem}
\begin{proof}
Fix $n$, a realization $(w_{1},...,w_{n})$ of $(W_{n,i})_{i\leq n}$, a non-negative vector $\alpha=(\alpha_{1},...,\alpha_{n})$
and $\theta$, $\tilde{\theta}\in\Theta$. Let $\Psi_{E}=((B_{1}+B_{2})(w_{i}))_{i\leq n}$, and this is an envelope of $m_E$ because $\left\Vert m_E(w;\theta)\right\Vert \leq B_{1}(w)$
by Assumption \ref{assu:m_theta}.\ref{enu:m=000020bdd}. 
By Assumption \ref{assu:m_theta}.\ref{enu:derivative}
and the mean value theorem, 
\[
\sum_{i=1}^{n}\left\Vert \alpha_{i}m_E(w_{i};\theta)-\alpha_{i}m_E(w_{i};\tilde{\theta})\right\Vert ^{2}\leq\sum_{i=1}^{n}\alpha_{i}^{2}B_{2}(w_{i})^{2}\left\Vert \theta-\tilde{\theta}\right\Vert ^{2}\leq\left\Vert \alpha\odot\Psi_{E}\right\Vert ^{2}\left\Vert \theta-\tilde{\theta}\right\Vert ^{2},
\]
Hence, for $\zeta\in(0,1]$, the packing
numbers satisfy 
\[
D\left(\zeta\left\Vert \alpha\odot\Psi_{E}\right\Vert ,\alpha\odot\left\{ (m_E(w_{i};\theta))_{i\leq n}:\theta\in\Theta\right\} \right)\leq D(\zeta,\Theta)\leq C\zeta^{-K},
\]
for some constant $C$. Since $\int_{0}^{1}\sqrt{\log C-K\log\zeta}\text{d}\zeta<\infty$,
the class is manageable with respect to $\Psi_{E}$.   

The proof 
for the derivative class is identical, using the Lipschitz constant
$B_{3}$ from Assumption \ref{assu:m_theta}.\ref{enu:m_theta_theta-Lipschitz}
for the packing bound.
\end{proof}
\begin{lem}
\label{lem:hat=000020theta=000020dist}Let $\{W_{n,i}:i\leq n,n\geq1\}$
be a row-wise i.i.d. triangular array with $W_{n,i}\sim F_{n}$. 
Suppose either $F_n\in\mathcal{F}_0$ for all $n$, or $F_n=F\in\mathcal{F}$ for all $n$ for fixed $F$.
Under Assumptions \ref{assu:F_0}--\ref{assu:fullrank=000020Lambda},
it holds that 
\begin{equation}
\hat{\theta}-\theta_{F_{n}}\xrightarrow{p}0.\label{eq:thetahat=000020consist}
\end{equation}
If $F_n\in\mathcal{F}_0$ for all $n$, then in addition,
\[
\sqrt{n}(\hat{\theta}-\theta_{F_{n}})+h_{4,F_{n}}\nu_{E,n,F_{n}}\xrightarrow{p}0.
\]
\end{lem}
\begin{proof}
By Lemma \ref{lem:manageability}, the triangular array   $\left\{ m_E(W_{n,i};\theta):i\leq n,n\geq1\right\} $
is manageable with respect to the envelope  $\left\{ B_{1}(W_{n,i})+B_{2}(W_{n,i}):i\leq n,n\geq1\right\} $,
whose $(1+\delta)$-th moments are bounded uniformly in $F\in\mathcal{F}$
by Assumption \ref{assu:m_theta}. Then by AS13 Lemma E2:\footnote{Lemma E2 applies with $\theta$ in the place of $g$.}
\begin{equation}
\sup_{\theta\in\Theta}\left|\frac{1}{n}\sum m_E(W_{n,i};\theta)-E_{F_{n}}\left[m_E(W_{n,i};\theta)\right]\right|\xrightarrow{p}0.\label{eq:ULLN=000020mtheta}
\end{equation}
Similarly, by Lemma \ref{lem:manageability} for the derivative array
with envelope $B_{2}+B_{3}$ and Assumption \ref{assu:m_theta}.\ref{enu:m_theta_theta-Lipschitz},
\begin{equation}
\sup_{\theta\in\Theta}\left|\frac{1}{n}\sum\frac{\partial m_E(W_{n,i};\theta)}{\partial\theta^{\prime}}-E_{F_{n}}\left[\frac{\partial m_E(W_{n,i};\theta)}{\partial\theta^{\prime}}\right]\right|\xrightarrow{p}0.\label{eq:ULLN=000020derivative}
\end{equation}
Let $\bar{m}_{E}(\theta)=\frac{1}{n}\sum_{i=1}^{n}m_E(W_{n,i};\theta)$
and $Q_{F}(\theta)=E_{F}\left[m_E(W;\theta)^{\prime}\right]\Lambda_{F}E_{F}\left[m_E(W;\theta)\right]$.
For $\zeta>0$ let 
\[
\delta_{\zeta}=\frac{1}{3}\inf_{n\geq1} \underset{\theta\in\Theta,||\theta-\theta_{F_n}||\geq\zeta}{\min}[Q_{F_n}(\theta)-Q_{F_n}(\theta_{F_n})]>0.
\]
If $F_n\in\mathcal{F}_0$, the positivity follows from Assumption \ref{assu:m_theta}.\ref{enu:unique=000020theta0} and \ref{assu:fullrank=000020Lambda}.\ref{enu:Lambda=000020eig}. If $F_n=F$ for all $n$, the infimum over $n$ is over the single distribution $F$. The positivity then follows from (i) $E_F[m_E(W;\theta)]$ is continuous on $\Theta$ by Assumption \ref{assu:m_theta} and the dominated convergence, so $Q_F$ is continuous; (ii) the set $\{\theta\in\Theta:\left\Vert \theta-\theta_F\right\Vert\geq\zeta \}$ is compact; (iii) $Q_F (\theta)>Q_F(\theta_F)$ for all $\theta$ on this compact set since $\theta_F$ is the unique minimizer of $Q_F$.
By (\ref{eq:ULLN=000020mtheta}), Assumption \ref{assu:fullrank=000020Lambda}.\ref{enu:Lambdaconv}
and $\sup_{\theta}\left\Vert E_{F_{n}}\left[m_E(W;\theta)\right]\right\Vert \leq\bar{B}_{1}^{1/(2+\delta)}$,
\[
\sup_{\theta\in\Theta}\left|\bar{m}_{E}(\theta)^{\prime}\hat{\Lambda}_{n}\bar{m}_{E}(\theta)-Q_{F_{n}}(\theta)\right|\xrightarrow{p}0.
\]
Hence, for all $\zeta>0$,
\begin{align*}
 & \limsup_{n\rightarrow\infty}P_{F_{n}}\left(\left\Vert \hat{\theta}_{n}-\theta_{F_{n}}\right\Vert \geq\zeta\right)\\
\leq & \limsup_{n\rightarrow\infty}P_{F_{n}}\left(\bar{m}_{E}(\theta_{F_{n}})^{\prime}\hat{\Lambda}_{n}\bar{m}_{E}(\theta_{F_{n}})\geq\underset{\theta\in\Theta,||\theta-\theta_{F_{n}}||\geq\zeta}{\min}\bar{m}_{E}(\theta)^{\prime}\hat{\Lambda}_{n}\bar{m}_{E}(\theta)\right)\\
\leq & \limsup_{n\rightarrow\infty}P_{F_{n}}\left(Q_{F_{n}}(\theta_{F_{n}})+\delta_{\zeta}\geq\underset{\theta\in\Theta,||\theta-\theta_{F_{n}}||\geq\zeta}{\min}Q_{F_{n}}(\theta)-\delta_{\zeta}\right)\\
 & \qquad+\limsup_{n\rightarrow\infty}P_{F_{n}}\left(\sup_{\theta\in\Theta}\left|\bar{m}_{E}(\theta)^{\prime}\hat{\Lambda}_{n}\bar{m}_{E}(\theta)-Q_{F_{n}}(\theta)\right|>\delta_{\zeta}\right)\\
= & \limsup_{n\rightarrow\infty}P_{F_{n}}\left(2\delta_{\zeta}\geq\underset{\theta\in\Theta,||\theta-\theta_{F_{n}}||\geq\zeta}{\min}[Q_{F_{n}}(\theta)-Q_{F_{n}}(\theta_{F_n})]\right)=0,
\end{align*}
where the first inequality uses that $\hat{\theta}$ minimizes the
sample objective, the equality  the uniform convergence just established, and the last equality
holds because the minimum in the display is at least $3\delta_{\zeta}>2\delta_{\zeta}$
for every $n$ by the definition of $\delta_{\zeta}$. Therefore,
$\hat{\theta}-\theta_{F_{n}}\xrightarrow{p}0$.

For the second part, suppose $F_n\in\mathcal{F}_0$ for all $n$. By definition, $\hat{\theta}$ solves 
\[
\hat{\theta}=\underset{\theta\in\Theta}{\arg\min}\;\bar{m}_{E}(\theta)^{\prime}\hat{\Lambda}_{n}\bar{m}_{E}(\theta)
\]
Note that $\hat{\theta}$ is interior with probability approaching
one, from $\theta_{F}\in\Theta^{-\epsilon_\Theta}$ and consistency. The
first order condition gives 
\[
0=\frac{\partial\bar{m}_{E}^{\prime}(\hat{\theta})}{\partial\theta}\hat{\Lambda}_{n}\bar{m}_{E}(\hat{\theta})=\frac{\partial\bar{m}_{E}^{\prime}(\hat{\theta})}{\partial\theta}\hat{\Lambda}_{n}\left(\bar{m}_{E}(\theta_{F_{n}})+\frac{\partial\bar{m}_{E}(\bar{\theta}_{n})}{\partial\theta^{\prime}}(\hat{\theta}-\theta_{F_{n}})\right)
\]
\begin{equation}
\Rightarrow\sqrt{n}(\hat{\theta}-\theta_{F_{n}})=-\left[\frac{\partial\bar{m}_{E}^{\prime}(\hat{\theta})}{\partial\theta}\hat{\Lambda}_{n}\frac{\partial\bar{m}_{E}(\bar{\theta})}{\partial\theta^{\prime}}\right]^{-1}\frac{\partial\bar{m}_{E}^{\prime}(\hat{\theta})}{\partial\theta}\hat{\Lambda}_{n}\sqrt{n}\bar{m}_{E}(\theta_{F_{n}}).\label{eq:sqrtn=000020hat=000020theta}
\end{equation}
where $\bar{\theta}$ is between $\hat{\theta}$and $\theta_{F_{n}}$
and, with slight abuse of notation, it may have different values for
different rows of $m_E$. In addition, 
\begin{align}
 & \left[\frac{\partial\bar{m}_{E}^{\prime}(\hat{\theta})}{\partial\theta}\hat{\Lambda}_{n}\frac{\partial\bar{m}_{E}(\bar{\theta})}{\partial\theta^{\prime}}\right]^{-1}\frac{\partial\bar{m}_{E}^{\prime}(\hat{\theta})}{\partial\theta}\hat{\Lambda}_{n}-\left[M_{E,F_{n}}^{\prime}\Lambda_{F_{n}}M_{E,F_{n}}\right]^{-1}M_{E,F_{n}}^{\prime}\Lambda_{F_{n}}\label{eq:h5}\\
= & \left[\frac{\partial\bar{m}_{E}^{\prime}(\hat{\theta})}{\partial\theta}\hat{\Lambda}_{n}\frac{\partial\bar{m}_{E}(\bar{\theta})}{\partial\theta^{\prime}}\right]^{-1}\frac{\partial\bar{m}_{E}^{\prime}(\hat{\theta})}{\partial\theta}\hat{\Lambda}_{n}-\left[\frac{\partial\bar{m}_{E}^{\prime}(\theta_{F_{n}})}{\partial\theta}\hat{\Lambda}_{n}\frac{\partial\bar{m}_{E}(\theta_{F_{n}})}{\partial\theta^{\prime}}\right]^{-1}\frac{\partial\bar{m}_{E}^{\prime}(\theta_{F_{n}})}{\partial\theta}\hat{\Lambda}_{n}\label{eq:h5_1}\\
 & +\left[\frac{\partial\bar{m}_{E}^{\prime}(\theta_{F_{n}})}{\partial\theta}\hat{\Lambda}_{n}\frac{\partial\bar{m}_{E}(\theta_{F_{n}})}{\partial\theta^{\prime}}\right]^{-1}\frac{\partial\bar{m}_{E}^{\prime}(\theta_{F_{n}})}{\partial\theta}\hat{\Lambda}_{n}-\left[M_{E,F_{n}}^{\prime}\Lambda_{F_{n}}M_{E,F_{n}}\right]^{-1}M_{E,F_{n}}^{\prime}\Lambda_{F_{n}}\label{eq:h5_2}\\
\xrightarrow{p} & 0\nonumber 
\end{align}
where (\ref{eq:h5_1}) is $o_{p}(1)$ by Assumptions \ref{assu:m_theta}.\ref{enu:m_theta_theta-Lipschitz},
\ref{assu:m_theta}.\ref{enu:unique=000020theta0}, \ref{assu:fullrank=000020Lambda}
and (\ref{eq:thetahat=000020consist}), and (\ref{eq:h5_2}) is $o_{p}(1)$
by (\ref{eq:ULLN=000020derivative}) and Assumptions \ref{assu:m_theta}.\ref{enu:unique=000020theta0}
and \ref{assu:fullrank=000020Lambda}. By Assumption \ref{assu:F_0}, \ref{assu:m_theta}.\ref{enu:m=000020bdd}
and \ref{assu:m_theta}.\ref{enu:unique=000020theta0}, 
\begin{equation}
\sqrt{n}\bar{m}_{E}(\theta_{F_{n}})=\nu_{E,n,F_n}= O_{p}(1).\label{eq:sqrt=000020m=000020theta}
\end{equation}
Thus by (\ref{eq:sqrtn=000020hat=000020theta}), (\ref{eq:h5}) and
(\ref{eq:sqrt=000020m=000020theta}), 
\[
\sqrt{n}(\hat{\theta}_{n}-\theta_{F_{n}})+h_{4,F_{n}}\nu_{E,n,F_{n}}\xrightarrow{p}0.
\]
\end{proof}
\begin{lem}
\label{lem:nu*}Suppose Assumptions \ref{assu:F_0}--\ref{assu:fullrank=000020Lambda} hold. Suppose sequence $\{F_{n}\in\mathcal{F}:n\geq1\}$ satisfies either $F_n\in\mathcal{F}_0$  for all $n$ or $F_n=F$ for all $n$ for some fixed $F\in\mathcal{F}$. Then
under the joint law of the data and the bootstrap draws, $\hat{\theta}^*-\hat{\theta}=o_p(1)$. If $F_n\in\mathcal{F}_0$ for all $n$, then in addition,
\[
\sqrt{n}(\hat{\theta}^{*}-\hat{\theta})+h_{4,F_{n}}\nu_{E,n}^{*}=o_{p}(1)
\]
where $\nu_{E,n}^{*}=\sqrt{n}\left(\bar{m}_{E}^{*}(\hat{\theta})-\bar{m}_{E}(\hat{\theta})\right)$
is defined in (\ref{eq:v^*=000020theta}).
\end{lem}
\begin{proof}
This proof is similar to the proof of Lemma \ref{lem:hat=000020theta=000020dist}. 

\noindent\underline{Step 1} (Consistency of $\hat{\theta}^{*}$): By Lemma \ref{lem:nu*=000020conv=000020d=000020PS5}.\ref{enu:v*=000020at=000020thetahat}
and (\ref{eq:ULLN=000020mtheta}), it holds that 
\begin{align*}
\sup_{\theta\in\Theta}\left|\frac{1}{n}\sum_{i=1}^{n}m_E(W_{n,i}^{*};\theta)-E_{F_{n}}\left[m_E(W_{n,i};\theta)\right]\right|\leq & \sup_{\theta\in\Theta}\left|\frac{1}{n}\sum_{i=1}^{n}m_E(W_{n,i}^{*};\theta)-\frac{1}{n}\sum_{i=1}^{n}m_E(W_{n,i};\theta)\right|\\
 & +\sup_{\theta\in\Theta}\left|\frac{1}{n}\sum_{i=1}^{n}m_E(W_{n,i};\theta)-E_{F_{n}}\left[m_E(W_{n,i};\theta)\right]\right|\xrightarrow{p}0
\end{align*}
Similarly, we can verify that 
\begin{align*}
\sup_{\theta\in\Theta}\left|\frac{1}{n}\sum_{i=1}^{n}\frac{\partial m_E(W_{n,i}^{*};\theta)}{\partial\theta^{\prime}}-E_{F_{n}}\left[\frac{\partial m_E(W_{n,i};\theta)}{\partial\theta^{\prime}}\right]\right| & \xrightarrow{p}0
\end{align*}
By the same argument as in Lemma \ref{lem:hat=000020theta=000020dist},
we have $\hat{\theta}^{*}-\theta_{F_{n}}\xrightarrow{p}0$, hence
\begin{equation}
\hat{\theta}^{*}-\hat{\theta}\xrightarrow{p}0,\label{eq:thetahat=000020consist-1}
\end{equation}
and $\hat{\theta}^{*}$ is an interior point of $\Theta$ with probability
approaching one by Assumption \ref{assu:m_theta}.\ref{enu:unique=000020theta0}. This proves the first part. For the rest of the proof, suppose $F_n\in\mathcal{F}_0$ for all $n$.

\noindent\underline {Step 2} (Expansion around $\hat{\theta}$): The first order condition
for $\hat{\theta}^{*}$ and a mean value expansion of $\bar{m}_{E}^{*}(\hat{\theta}^{*})$
around $\hat{\theta}$ gives 
\begin{equation}
\sqrt{n}(\hat{\theta}^{*}-\hat{\theta})+\left[\frac{\partial\bar{m}_{E}^{*\prime}(\hat{\theta}^{*})}{\partial\theta}\hat{\Lambda}_{n}\frac{\partial\bar{m}_{E}^{*}(\bar{\theta})}{\partial\theta^{\prime}}\right]^{-1}\frac{\partial\bar{m}_{E}^{*\prime}(\hat{\theta}^{*})}{\partial\theta}\hat{\Lambda}_{n}\sqrt{n}\bar{m}_{E}^{*}(\hat{\theta})=0,\label{eq:sqrtn=000020hat=000020theta-1}
\end{equation}
where $\bar{\theta}$ is between $\hat{\theta}^{*}$ and $\hat{\theta}$
(component-wise). 
In addition, note that 
\[
\sqrt{n}\bar{m}_{E}^{*}(\hat{\theta})=\nu_{E,n}^{*}+\sqrt{n}\bar{m}_{E}(\hat{\theta})=\nu_{E,n}^{*}+\sqrt{n}\bar{m}_{E}(\theta_{F_{n}})+\frac{\partial\bar{m}_{E}(\tilde{\theta})}{\partial\theta^{\prime}}\sqrt{n}(\hat{\theta}-\theta_{F_{n}})=O_{p}(1),
\]
where $\tilde{\theta}$ is between $\hat\theta$ and $\theta_{F_n}$. Here $\nu_{E,n}^*=O_p (1)$ since $E^*\left\Vert \nu_{E,n}^*(\hat{\theta})\right\Vert ^2  \leq\frac{1}{n}\sum_{i=1}^n B_1(W_{n,i})^2=O_p(1).$
By Step 1, Assumptions \ref{assu:m_theta}.\ref{enu:m_theta_theta-Lipschitz}
and \ref{assu:fullrank=000020Lambda}, Lemma \ref{lem:h5=000020bdd},
we have 
\[
\sqrt{n}(\hat{\theta}^{*}-\hat{\theta})+\left[M_{E,F_{n}}^{\prime}\Lambda_{F_{n}}M_{E,F_{n}}\right]^{-1}M_{E,F_{n}}^{\prime}\Lambda_{F_{n}}\sqrt{n}\bar{m}_{E}^{*}(\hat{\theta})\xrightarrow{p}0.
\]
as in (\ref{eq:sqrtn=000020hat=000020theta}). 

\noindent\underline{Step 3}: By the first order condition $\frac{\partial\bar{m}_{E}^{\prime}(\hat{\theta})}{\partial\theta}\hat{\Lambda}_{n}\sqrt{n}\bar{m}_{E}(\hat{\theta})=0$,
together with $\frac{\partial\bar{m}_{E}^{\prime}(\hat{\theta})}{\partial\theta}-M_{E,F_{n}}^{\prime}\xrightarrow{p}0$
(by (\ref{eq:ULLN=000020derivative}), Assumption \ref{assu:m_theta}.\ref{enu:m_theta_theta-Lipschitz}
and (\ref{eq:thetahat=000020consist})) and $\hat{\Lambda}_{n}-\Lambda_{F_{n}}\xrightarrow{p}0$,
\[
M_{E,F_{n}}^{\prime}\Lambda_{F_{n}}\sqrt{n}\bar{m}_{E}(\hat{\theta})=\left(M_{E,F_{n}}^{\prime}\Lambda_{F_{n}}-\frac{\partial\bar{m}_{E}^{\prime}(\hat{\theta})}{\partial\theta}\hat{\Lambda}_{n}\right)\sqrt{n}\bar{m}_{E}(\hat{\theta})=o_{p}(1)O_{p}(1)=o_{p}(1),
\]
and therefore 
\begin{equation}
h_{4,F_{n}}\sqrt{n}\bar{m}_{E}(\hat{\theta})=\left[M_{E,F_{n}}^{\prime}\Lambda_{F_{n}}M_{E,F_{n}}\right]^{-1}o_{p}(1)=o_{p}(1)\label{eq:h5=000020mtheta}
\end{equation}
by Lemma \ref{lem:h5=000020bdd}. By (\ref{eq:sqrtn=000020hat=000020theta-1})
and (\ref{eq:h5=000020mtheta}), we have 
\begin{align*}
\sqrt{n}(\hat{\theta}^{*}-\hat{\theta}) & =-h_{4,F_{n}}\left(\nu_{E,n}^{*}+\sqrt{n}\bar{m}_{E}(\hat{\theta})\right)+o_{p}(1)=-h_{4,F_{n}}\nu_{E,n}^{*}+o_{p}(1).
\end{align*}
\end{proof}

\begin{lem}
\label{lem:Lip_pi} Suppose Assumption \ref{assu:F_U} or \ref{assu:fV=LP} and Assumptions
\ref{assu:F}--\ref{assu:fullrank=000020Lambda}
hold. Under Assumption \ref{assu:fV=LP}, let $M_{V}=1$ and
$L_{V}=0$.
\begin{enumerate}
\item \label{enu:D=000020pi}Let $q,\tilde{q}\in\mathbb{R}^{T}$, under
Assumption \ref{assu:F_U},
\[
\left\Vert \nabla\pi(q)-\nabla\pi(\tilde{q})\right\Vert \leq\sqrt{TJ}(\sqrt{T-1}M_{V}^{2}+L_{V})\left\Vert q-\tilde{q}\right\Vert ;
\]
Under Assumption \ref{assu:fV=LP}, the same bound applies
to $\left\Vert \Pi_{a}(q)-\Pi_{a}(\tilde{q})\right\Vert $ for all
$a\in\{0,1\}^{T}$.
\item \label{enu:diff}For $\theta,\tilde{\theta}\in\Theta$,$\left|s(u,X;\theta)-s(u,X;\tilde{\theta})\right|\leq\sqrt{TJ}M_{V}\left\Vert X\right\Vert \left\Vert \theta-\tilde{\theta}\right\Vert $.
\item \label{enu:mDelta=000020-=000020mDelta}For $u,\tilde{u}\in\mathcal{U}$
and $\theta,\tilde{\theta}\in\Theta$,
\[
\left|m_{I}(W,u,\theta)-m_{I}(W,\tilde{u},\tilde{\theta})\right|\leq2\left\Vert u-\tilde{u}\right\Vert +\sqrt{TJ}M_{V}\left\Vert X\right\Vert \left\Vert \theta-\tilde{\theta}\right\Vert .
\]
\item \label{enu:h2=000020-=000020h2}For all $\theta,\tilde{\theta}\in\Theta$,
\begin{align}
 & \sup_{F\in\mathcal{F}}d\left(h_{2,F}(\cdot,\theta),h_{2,F}(\cdot,\tilde{\theta})\right)\label{eq:h2=000020=00003D=000020h2-1}\\
 & =\sup_{F\in\mathcal{F}}\sup_{(u,g),(\tilde{u},\tilde{g})\in\mathcal{U}\times\mathcal{G}}\left\Vert h_{2,F}(u,g,\tilde{u},\tilde{g},\theta)-h_{2,F}(u,g,\tilde{u},\tilde{g},\tilde{\theta})\right\Vert \leq C_h\left\Vert \theta-\tilde{\theta}\right\Vert \nonumber 
\end{align}
where $h_{2,F}(\cdot,\theta)$ is the full $(d+1)\times(d+1)$ covariance
kernel at $\theta$ defined before Lemma \ref{lem:nu=000020conv=000020d},
and $C_h$ depends only on $T,J,M_{V},\bar{B}_{1},\bar{B}_{2},\bar{B}$,
$\delta$.
\item \label{enu:phi=000020bd}$\sup_{F\in\mathcal{F}}\sup_{(u,g,\xi)\in\mathcal{U}\times\mathcal{G}\times\Xi}\left|h_{3,F}(u,g)(\xi)\right|\leq\sqrt{T+1}M_{V}\big(\bar{B}\big)^{\frac{1}{2+\delta}}.$
\end{enumerate}
\end{lem}
\begin{proof}
To prove \ref{enu:D=000020pi}, we treat both cases at once. Let $w_{t}:\mathbb{R}\rightarrow[0,M_{w}]$,
be $L_{w}$-Lipschitz functions and let $\Pi^{w}(q)$ be the $J\times T$
matrix with entries 
\[
\Pi_{jt}^{w}(q)=w_{t}(q_{t})(2y_{t}^{j}-1)\pi_{j,-t}(q),\quad\pi_{j,-t}(q)=\prod_{s\neq t}F_{V}(q_{s})^{y_{s}^{j}}\left(1-F_{V}(q_{s})\right)^{1-y_{s}^{j}}.
\]
Under Assumption \ref{assu:F_U}, $\nabla\pi(q)=\Pi^{w}(q)$ with
$w_{t}=f_{V}$, $M_{w}=M_{V}$ and $L_{w}=L_{V}$. Under Assumption
\ref{assu:fV=LP}, $\Pi_{a}(q)=\Pi^{w}(q)$ with the constant
functions $w_{t}=a_{t}\in\{0,1\}$, so $M_{w}=1$, $L_{w}=0$,
and $M_{V}=1$. In both cases, for each $(j,t)$,
\begin{align*}
\left|\Pi_{jt}^{w}(q)-\Pi_{jt}^{w}(\tilde{q})\right|\leq & w_{t}(q_{t})\left|\pi_{j,-t}(q)-\pi_{j,-t}(\tilde{q})\right|+\left|w_{t}(q_{t})-w_{t}(\tilde{q}_{t})\right|\pi_{j,-t}(\tilde{q})\\
\leq & M_{w}\sum_{s\neq t}\left|F_{V}(q_{s})-F_{V}(\tilde{q}_{s})\right|+L_{w}\left|q_{t}-\tilde{q}_{t}\right|\\
\leq & (\sqrt{T-1}M_{w}M_{V}+L_{w})\left\Vert q-\tilde{q}\right\Vert.
\end{align*}
For the second inequality, in the first part, we change the coordinates of $q$ into those of $\tilde{q}$ one at a time and note that every factor of $\pi_{j,-t}$
lies in $[0,1]$; the second part follows from the Lipschitz continuity of $w_t$.  The third line follows from the assumption that $F_{V}$ is $M_{V}$-Lipschitz
and $\sum_{s\neq t}\left|q_{s}-\tilde{q}_{s}\right|\leq\sqrt{T-1}\left\Vert q-\tilde{q}\right\Vert $.
Bounding the spectral norm by the Frobenius norm over the $TJ$ entries
gives the claimed bound.

To prove \ref{enu:diff}, let $q=X\theta+c $, $\tilde{q}=X\tilde{\theta}+c $,
and $\bar{q}^{t}=\left(q_{1},...,q_{t},\tilde{q}_{t+1},...,\tilde{q}_{T}\right)$.
Then 
\begin{align}
 & \left|s(u,X;\theta)-s(u,X;\tilde{\theta})\right|\nonumber \\
= & \left|\sup_{c\in\mathbb{R}}u^{\prime}\pi(X\theta+ c)-\sup_{c\in\mathbb{R}}u^{\prime}\pi(X\tilde{\theta}+ c)\right|\nonumber \\
\leq & \sup_{c\in\mathbb{R}}\left|u^{\prime}\left(\pi(X\theta+ c)-\pi(X\tilde{\theta}+ c)\right)\right|\nonumber \\
= & \sup_{c\in\mathbb{R}}\left|\sum_{t=1}^{T}\sum_{j=1}^{J}u_{j}\prod_{\tau\neq t}F_{V}(\bar{q}_{\tau}^{t})^{y_{\tau}^{j}}\left(1-F_{V}(\bar{q}_{\tau}^{t})\right)^{1-y_{\tau}^{j}}(2y_{t}^{j}-1)\left(F_{V}(q_{t})-F_{V}(\tilde{q}_{t})\right)\right|\label{eq:decom}\\
\leq & \sup_{c\in\mathbb{R}}\sum_{j=1}^{J}\left|u_{j}\right|\sum_{t=1}^{T}\left|F_{V}(X_{t}\theta+c)-F_{V}(X_{t}\tilde{\theta}+c)\right|\nonumber \\
\leq & \sqrt{TJ}M_{V}\left\Vert X\right\Vert \left\Vert \theta-\tilde{\theta}\right\Vert \nonumber 
\end{align}
where (\ref{eq:decom}) follows from 
\begin{align*}
u^{\prime}\left(\pi(q)-\pi(\tilde{q})\right)=\sum_{t=1}^{T}u^{\prime}\left(\pi(\bar{q}^{t})-\pi(\bar{q}^{t-1})\right).
\end{align*}

To prove \ref{enu:mDelta=000020-=000020mDelta},
\[
\left|m_{I}(W,u;\theta)-m_{I}(W,\tilde{u};\tilde{\theta})\right|\leq\left|m_{I}(W,u;\theta)-m_{I}(W,\tilde{u};\theta)\right|+\left|m_{I}(W,\tilde{u};\theta)-m_{I}(W,\tilde{u};\tilde{\theta})\right|.
\]
For the first term, we have 
\begin{align*}
 & \left|m_{I}(W,u;\theta)-m_{I}(W,\tilde{u};\theta)\right|\\
\leq & \left|(u-\tilde{u})^{\prime}\left(\mathbf{1}[Y=y^{1}],...,\mathbf{1}[Y=y^{J}]\right)^{\prime}\right|+\left|\sup_{c\in\mathbb{R}}u^{\prime}\pi(X\theta+ c)-\sup_{c\in\mathbb{R}}\tilde{u}^{\prime}\pi(X\theta+ c)\right|\\
\leq & \left\Vert u-\tilde{u}\right\Vert \left\Vert \left(\mathbf{1}[Y=y^{1}],...,\mathbf{1}[Y=y^{J}]\right)^{\prime}\right\Vert +\sup_{c\in\mathbb{R}}\left|\left(u-\tilde{u}\right)^{\prime}\pi(X\theta+ c)\right|\\
\leq & \left\Vert u-\tilde{u}\right\Vert \left\Vert \left(\mathbf{1}[Y=y^{1}],...,\mathbf{1}[Y=y^{J}]\right)^{\prime}\right\Vert +\sup_{c\in\mathbb{R}}\left\Vert u-\tilde{u}\right\Vert \left\Vert \pi(X\theta+ c)\right\Vert \\
\leq & 2\left\Vert u-\tilde{u}\right\Vert 
\end{align*}
where the last line follows from $\left(\mathbf{1}[Y=y^{1}],...,\mathbf{1}[Y=y^{J}]\right)\iota_{J}\leq1,\;\iota_{J}^{\prime}\pi(\cdot)\leq1$.
For the second term, 
\begin{align*}
\left|m_{I}(W_{i},\tilde{u};\theta)-m_{I}(W_{i},\tilde{u};\tilde{\theta})\right|\leq\left|s(\tilde{u},X;\theta)-s(\tilde{u},X;\tilde{\theta})\right|\leq\sqrt{TJ}M_{V}\left\Vert X\right\Vert \left\Vert \theta-\tilde{\theta}\right\Vert 
\end{align*}
where the last inequality follows from Part \ref{enu:diff}. In
sum, we have 
\begin{align*}
\left|m_{I}(W,u;\theta)-m_{I}(W,\tilde{u};\tilde{\theta})\right| & \leq2\left\Vert u-\tilde{u}\right\Vert +\sqrt{TJ}M_{V}\left\Vert X\right\Vert \left\Vert \theta-\tilde{\theta}\right\Vert .
\end{align*}

To prove \ref{enu:h2=000020-=000020h2}, fix $(u,g),(\tilde{u},\tilde{g})\in\mathcal{U}\times\mathcal{G}$
and $j,l\in\{1,...,d+1\}$. Let 
\[
a=m_{j}(W,u,g;\theta),\;b=m_{l}(W,\tilde{u},\tilde{g};\theta),\;\tilde{a}=m_{j}(W,u,g;\tilde{\theta}),\;\tilde{b}=m_{l}(W,\tilde{u},\tilde{g};\tilde{\theta})
\]
where $m_{1}=m_{I}$ and $(m_{2},...,m_{d+1})=m_E.$ Then
\begin{align}
 & \left|\text{cov}_{F}(a,b)-\text{cov}_{F}(\tilde{a},\tilde{b})\right|\nonumber \\
\leq & \left|\text{cov}_{F}\left(a-\tilde{a},b\right)\right|+\left|\text{cov}_{F}\left(\tilde{a},b-\tilde{b}\right)\right|\nonumber \\
\leq & 2E_{F}[(a-\tilde{a})^{2}]^{1/2}E_{F}[b^{2}]^{1/2}+2E_{F}[\tilde{a}^{2}]^{1/2}E_{F}[(b-\tilde{b})^{2}]^{1/2}\label{eq:covdiff}
\end{align}
by the Cauchy-Schwarz inequality. By Part \ref{enu:mDelta=000020-=000020mDelta}
and $g\in[0,1]$, 
\[
\left|m_{I}(W,u,g;\theta)-m_{I}(W,u,g;\tilde{\theta})\right|\leq\sqrt{TJ}M_{V}\left\Vert X\right\Vert \left\Vert \theta-\tilde{\theta}\right\Vert ,
\]
and by Assumption \ref{assu:m_theta}.\ref{enu:derivative}, 
\[
\left|m_E(W;\theta)-m_E(W;\tilde{\theta})\right|\leq B_{2}(W)\left\Vert \theta-\tilde{\theta}\right\Vert .
\]
Moreover, $\left|m_{I}(W,u,g;\theta)\right|\leq2$ and $\left\Vert m_E(W;\theta)\right\Vert \leq B_{1}(W)$.
Hence each second moment in (\ref{eq:covdiff}) is bounded either
by a constant times $\left\Vert \tilde{\theta}-\theta\right\Vert ^{2}$
or by a constant, where the constants involve only $T,J,M_{V},\bar{B}_{1},\bar{B}_{2},\bar{B}$,
$\delta$. Taking the supremum over $(u,g)$, $(\tilde{u},\tilde{g})$,
over the $(d+1)^{2}$ entries and over $F\in\mathcal{F}$ gives (\ref{eq:h2=000020=00003D=000020h2-1}). 

To prove \ref{enu:phi=000020bd}, under Assumption \ref{assu:F_U},
\begin{align}
\left|h_{3,F}(u,g)(\xi)\right| & \leq E_{F}\left[\left|\overline{\psi}(X,\xi,u,\theta_{F})\right|\right]\leq E_{F}\left[\sup_{c\in\mathbb{R}}\left|u^{\prime}\nabla\pi(X\theta_{F}+ c)X\xi\right|\right]\nonumber \\
 & \leq\sqrt{T+1}M_{V}E_{F}\left[\left\Vert X\right\Vert \right]\leq\sqrt{T+1}M_{V}\big(\bar{B}\big)^{\frac{1}{2+\delta}}\label{eq:phi=000020bd-1}
\end{align}
where the second inequality follows from Lemma \ref{lem:penalized}.\ref{enu:(Sandwich)-},
the third one from Lemma \ref{enu:sqrt(T+1)bd}, and the last one
by Assumption \ref{assu:F}.\ref{enu:Ex}. Under Assumption \ref{assu:fV=LP},
choose a finite maximizer $c_{0}$ of $c\mapsto u^{\prime}\pi(x\theta+ c)$,
at which the penalty vanishes. By the definition of $\overline{\psi}_{r/2}$,
it holds that 
\[
D_{r/2}^{\circ}(c_{0},x,\xi,u,\theta)\leq\overline{\psi}_{r/2}(x,\xi,u,\theta)\leq\sup_{c\in\mathbb{R}}D_{r/2}^{\circ}(c,x,\xi,u,\theta).
\]
Then by Lemma \ref{enu:sqrt(T+1)bd}.\ref{enu:sqrt(T+1)1}, we have
$\left|\overline{\psi}_{r/2}(x,\xi,u,\theta)\right|\leq\sqrt{T+1}\left\Vert x\right\Vert .$
The rest of the proof is the same as in (\ref{eq:phi=000020bd-1}).
\end{proof}
\begin{lem}
\label{enu:sqrt(T+1)bd}Let $T\geq2$. 
\begin{enumerate}
\item \label{enu:sqrt(T+1)1}Under Assumption \ref{assu:fV=LP},
\begin{equation}
     \sup_{q\in\mathbb{R}^{T}}\max_{\Pi\in\partial\pi(q)}\left\Vert \Pi\right\Vert =\sqrt{T+1},\qquad
    \sup_{q\in\mathbb{R}^{T}}\max_{a\in[0,1]^{T}}\left\Vert \Pi_{a}(q)\right\Vert =\sqrt{T+1}. \label{Pisup}
\end{equation}
\item \label{enu:sqrt(T+1)2}Under Assumption \ref{assu:F_U}, $\sup_{q\in\mathbb{R}^{T}}\left\Vert \nabla\pi(q)\right\Vert \leq\sqrt{T+1}M_{V}$.
\end{enumerate}
\end{lem}
\begin{proof}
\hfill \break
\noindent\underline{Part \ref{enu:sqrt(T+1)1}, Step 1}: The spectral norm
is convex, so the maximum over $\partial\pi(q)=\text{conv}\{\Pi_{\sigma}:\sigma\in\Sigma\}$
is attained at a vertex $\Pi_{\sigma}$. Let $F_{t}=F_{V}(q_{t})$
and $A(F)$ be the $J\times T$ matrix with   $A_{jt}=(2y_{t}^{j}-1)\pi_{j,-t}$, where $\pi_{j,-t}$ is defined in (\ref{pij-t}),
we have 
\[
\Pi_{\sigma}=A(F)D_{\sigma},\quad\text{ with }\ensuremath{D_{\sigma}=\mathrm{diag}(\sigma)\in\left\{ 0,1\right\} ^{T\times T}},
\]
hence$\left\Vert \Pi_{\sigma}\right\Vert \le\left\Vert A(F)\right\Vert $.
Similarly, $\Pi_{a}(q)=A(F)\mathrm{diag}(a)$ with $\left\Vert \mathrm{diag}(a)\right\Vert \leq1$ gives $\left\Vert \Pi_{a}(q)\right\Vert \leq\left\Vert A(F)\right\Vert $ for all $a\in[0,1]^{T}$.
Conversely, for $q\in[0,1]^{T}$ every coordinate is interior or active,
so $\iota_{T}\in\Sigma$, and the vertex with $\sigma=\iota_{T}$
is $A(F)$ itself. So both suprema in   (\ref{Pisup}) equals $\ensuremath{\sup_{F\in[0,1]^{T}}\left\Vert A(F)\right\Vert }$. 

\noindent\underline{Part \ref{enu:sqrt(T+1)1}, Step 2}: 
Let $\bar{A}(F)$ be the $2^T\times T$ matrix with entries
$\bar{A}_{yt}=(2y_t-1)\pi_{y,-t}$ for all $y\in\{0,1\}^T$.
Then $A(F)$ is obtained from $\bar{A}(F)$ by deleting one row.  
Let
\[
c_{r}=F_{r}^{2}+(1-F_{r})^{2},\quad d_{r}=2F_{r}-1,\quad C=\prod_{r=1}^{T}c_{r}.
\]
By construction, $2c_{r}=1+d_{r}^{2}$. Let $G:=\bar{A}^{\prime}\bar{A}$,
then 
\begin{align*}
G_{tt} & =\bar{A}_{\cdot t}^{\prime}\bar{A}_{\cdot t}=\sum_{y\in\{0,1\}^{T}}(2y_{t}-1)^{2}\pi_{y,-t}^{2}=\sum_{y_{t}\in\{0,1\}}\sum_{y_{-t}\in\{0,1\}^{T-1}}\prod_{s\neq t}F_{s}^{2y_{s}}(1-F_{s})^{2(1-y_{s})}\\
 & =2\prod_{s\neq t}\left(F_{s}^{2}+(1-F_{s})^{2}\right)=2C/c_{t}\\
G_{ts} & =\bar{A}_{\cdot s}^{\prime}\bar{A}_{\cdot t}=\sum_{y\in\{0,1\}^{T}}(2y_{t}-1)(2y_{s}-1)\pi_{y,-t}\pi_{y,-s}\\
 & =\sum_{y_{t,s}\in\{0,1\}^{2}}(2y_{t}-1)(2y_{s}-1)F_{t}^{y_{t}}(1-F_{t})^{(1-y_{t})}F_{s}^{y_{s}}(1-F_{s})^{(1-y_{s})}\prod_{k\neq t,s}\left(F_{k}^{2}+(1-F_{k})^{2}\right)\\
 & =d_{t}d_{s}C/(c_{t}c_{s})\qquad t\neq s.
\end{align*}
Then, let $w_{t}=\sqrt{C}d_{t}/c_{t}$ and 
\[
\alpha_{t}=G_{tt}-w_{t}^{2}=2C/c_{t}-Cd_{t}^{2}/c_{t}^{2}=C\frac{2F_{t}^{2}+2(1-F_{t})^{2}-(2F_{t}-1)^{2}}{c_{t}^{2}}=\frac{C}{c_{t}^{2}},
\]
and we can write 
\[
G=\text{diag}(\alpha_{t})+ww^{\prime}
\]
Since deleting a row cannot increase the spectral norm, we get
\[
\left\Vert A(F)\right\Vert^2
\leq \left\Vert\bar{A}(F)\right\Vert^2
=\lambda_{\max}(G).
\]

\noindent\underline{Part \ref{enu:sqrt(T+1)1}, Step 3}: Let $P_{-t}=\prod_{s\neq t}c_{s}\in(0,1]$. Note that $c_{t}\in[1/2,1]$,
thus 
\[
\alpha_{t}=\frac{C}{c_{t}^{2}}=\frac{P_{-t}}{c_{t}}\leq2<T+1,
\]
which implies that $M:=(T+1)I-\text{diag}(\alpha)\succ0$. The Schur-complement
criterion gives $M-ww^{\prime}\succeq0$ iff $w^{\prime}M^{-1}w\leq1$,
i.e. 
\begin{equation}
1\geq\sum_{t}\frac{Cd_{t}^{2}}{c_{t}^{2}\left(T+1-\frac{P_{-t}}{c_{t}}\right)}=\sum_{t}\frac{2P_{-t}d_{t}^{2}}{(T+1)(d_{t}^{2}+1)-2P_{-t}}=:f(F).\label{eq:>=00003D1}
\end{equation}
Note that $f(F)$ is non-decreasing in $P_{-t}$ and $d_{t}^{2}$
while $P_{-t}$ is non-decreasing in the other $d_{s}^{2}$, thus
$f(F)\leq f(\iota_{T})=1$ and (\ref{eq:>=00003D1}) holds. Hence
\[
\lambda_{\max}(G)=\lambda_{\max}(\text{diag}(\alpha_{t})+ww^{\prime})\leq\lambda_{\max}((T+1)I)=T+1.
\]
This implies that $\sup_{q\in\mathbb{R}^{T}}\max_{\Pi\in\partial\pi(q)}\left\Vert \Pi\right\Vert \leq\sqrt{T+1}$. 

\noindent\underline{Part \ref{enu:sqrt(T+1)1}, Step 4}:
We show that the upper bound is attainable. At every vertex
$F\in\{0,1\}^T$,  
\[
G=I+ss',\qquad s=2F-\iota_T,
\]
with largest eigenvalue  $1+\|s\|^2=T+1$.
Each row of $\bar{A}(F)$ is nonzero at exactly $T+1$ vertices:
the vertex corresponding to that outcome and the vertices
differing from it in exactly one coordinate.
Since $2^T>T+1$ for $T\geq2$, there exists a vertex at which
the deleted row is zero. At that vertex,
$A(F)'A(F)=G$, so $\|A(F)\|=\sqrt{T+1}$.

\noindent\underline{Part \ref{enu:sqrt(T+1)2}}: Under Assumption \ref{assu:F_U},
we have $\nabla\pi(q)=A(F)\text{diag}\left(f_{V}(q_{1}),...,f_{V}(q_{T})\right)$
with $F_{t}=F_{V}(q_{t})$, so $\left\Vert \nabla\pi(q)\right\Vert \leq\left\Vert A(F)\right\Vert M_{V}\leq\sqrt{T+1}M_{V}$
by Steps 2 and 3.
\end{proof}
\begin{lem}
\label{lem:h5=000020bdd}Suppose Assumptions \ref{assu:F}--\ref{assu:fullrank=000020Lambda} hold. $\sup_{F\in\mathcal{F}}\left\Vert h_{4,F}\right\Vert \leq c^{-2}\underline{e}^{-1}\bar{e}\bar{B}_{2}^{1/(2+\delta)}<\infty$. 
\end{lem}
\begin{proof}
By Assumption \ref{assu:m_theta}.\ref{enu:derivative}
the derivative is dominated by $B_{2}(W)$ with $E_{F}B_{2}(W)<\infty$,
so $\theta\mapsto E_{F}m_E(W;\theta)$ is differentiable with
derivative $E_{F}[\partial m_E(W;\theta)/\partial\theta^{\prime}]$
by dominated convergence, and $E_{F}m_E(W;\theta_{F}+t\upsilon) - E_{F}m_E(W;\theta_{F})=tM_{E,F}\upsilon+o(t)$
for unit $\upsilon$. Together with Assumption \ref{assu:m_theta}.\ref{enu:unique=000020theta0}, 
\[
\left\Vert M_{E,F}\upsilon\right\Vert =\lim_{t\rightarrow0}\frac{\left\Vert E_{F}m_E(W;\theta_{F}+t\upsilon)-E_{F}m_E(W;\theta_{F})\right\Vert }{|t|}\geq c.
\]
Therefore, 
\[
\left\Vert h_{4,F}\right\Vert \leq\left\Vert \left[M_{E,F}^{\prime}\Lambda_{F}M_{E,F}\right]^{-1}\right\Vert \left\Vert M_{E,F}^{\prime}\Lambda_{F}\right\Vert \leq c^{-2}\underline{e}^{-1}\bar{e}\bar{B}_{2}^{1/(2+\delta)}<\infty.
\]
where $\underline{e},\bar{e}$ are defined in Assumption \ref{assu:fullrank=000020Lambda}.\ref{enu:Lambda=000020eig}
and $B_{2}(W)$ is defined in Assumption \ref{assu:m_theta}.\ref{enu:derivative}. 
\end{proof}
\begin{lem}
\label{lem:s=000020theta=000020-=000020s=000020thetahat}Suppose Assumption
\ref{assu:F_U} or \ref{assu:fV=LP} and Assumptions \ref{assu:F_0}--\ref{assu:fullrank=000020Lambda} hold. Then for $\{F_{n}\}\in\text{SubSeq}(h_{2,0})$ and $\{F_{n}\}\subseteq\mathcal{F}_{0}$
with $h_{2,0}\in\mathcal{H}_{2,cpt}$
\[
\frac{\sqrt{n}}{n}\sup_{u\in\mathcal{U}}\sum_{i=1}^{n}\left|s(u,X_{i};\theta_{F_{n}})-s(u,X_{i};\hat{\theta})\right|=O_{p}(1)\text{.}
\]
\end{lem}
\begin{proof}
This follows from Lemma \ref{lem:Lip_pi}.\ref{enu:diff} and Lemma \ref{lem:hat=000020theta=000020dist},
$\hat{\theta}-\theta_{F_{n}}=O_{p}(\frac{1}{\sqrt{n}})$. 
\end{proof}
\begin{lem}
\label{lem:maxX}Suppose Assumptions \ref{assu:F_0}--\ref{assu:fullrank=000020Lambda} hold. For any sequence $\left\{ F_{n}\in\mathcal{F}_0:n\geq1\right\} $,
\[
\max_{1\le i\le n}\left\Vert X_{i}\right\Vert \left\Vert \hat{\theta}-\theta_{F_{n}}\right\Vert \xrightarrow{p}0.
\]
\end{lem}
\begin{proof}
For every $z>0$, 
\[
P_{F_{n}}\left(\max_{1\le i\le n}\left\Vert X_{i}\right\Vert >z\sqrt{n}\right)\leq 
nP_{F_{n}}\left(\left\Vert X\right\Vert >z\sqrt{n}\right)
\leq n\frac{E_{F_{n}}\left[\left\Vert X\right\Vert ^{2+\delta}\right]}{(z\sqrt{n})^{2+\delta}}\leq\bar{B}z^{-(2+\delta)}n^{-\delta/2}\rightarrow0,
\]
where the second inequality follows from Markov's inequality, and the third follows from Assumption \ref{assu:F}.
The conclusion follows from  $\max_{i}\left\Vert X_{i}\right\Vert /\sqrt{n}=o_{p}(1)$
and $\sqrt{n}\left\Vert \hat{\theta}-\theta_{F_{n}}\right\Vert =O_{p}(1)$
(Lemma \ref{lem:hat=000020theta=000020dist}, which applies because $F_n\in\mathcal{F}_0$). 
\end{proof}
\begin{lem}
\label{lem:phia-phib}Suppose Assumption \ref{assu:fV=LP}
holds,   $0\leq\beta<b<\frac{1}{2}$, and $\theta,\tilde{\theta}\in\Theta$
with $\left\Vert x\right\Vert \left\Vert \theta-\tilde{\theta}\right\Vert \leq b-\beta$.
Then for all $(\xi,u)\in\Xi\times\mathcal{U}$, 
\[
\overline{\psi}_{\beta}(x,\xi,u,\theta)\leq\overline{\psi}_{b}(x,\xi,u,\tilde{\theta})+C_{\psi}\left\Vert x\right\Vert ^{2}\left\Vert \theta-\tilde{\theta}\right\Vert ,\qquad C_{\psi}=\sqrt{T(T-1)J}+\frac{8}{\eta}\sqrt{T(T+1)J}.
\]
\end{lem}
\begin{proof}
Recall from Section \ref{Section: LP Test} that $D_{r}^{\circ}(c,x,\xi,u,\theta)=\max\left\{ u^{\prime}\Pi_{a}(x\theta+ c)x\xi:a_{t}\in I_{r}(x_{t}\theta+c),t\leq T\right\} $.

Fix $c$ and $t$, and let $z=x_{t}\theta+c$ and $\tilde{z}=x_{t}\tilde{\theta}+c$,
so that $\left|z-\tilde{z}\right|\leq\left\Vert x_{t}\right\Vert \left\Vert \theta-\tilde{\theta}\right\Vert \leq b-\beta$.
We claim that 
\begin{equation}
I_{\beta}(z)\subseteq I_{b}(\tilde{z}).\label{eq:IbetaIb}
\end{equation}
If $z\in(\beta,1-\beta)$, then $\tilde{z}\in(2\beta-b,1-2\beta+b)\subseteq[-b,1+b]$,
so $1\in I_{b}(\tilde{z})$. If $z\in[-\beta,\beta]\cup[1-\beta,1+\beta]$,
then $\tilde{z}\in[-b,b]\cup[1-b,1+b]$, so $I_{b}(\tilde{z})=\{0,1\}$.
If $z<-\beta$ or $z>1+\beta$, then $\tilde{z}<b-2\beta\leq b$ or
$\tilde{z}>1+2\beta-b\geq1-b$, so $0\in I_{b}(\tilde{z})$. 

By (\ref{eq:IbetaIb}), the feasible set for $D_{\beta}^{\circ}(c,x,\xi,u,\theta)$
is contained in the feasible set for $D_{b}^{\circ}(c,x,\xi,u,\tilde{\theta})$,
hence 
\begin{align}
D_{\beta}^{\circ}(c,x,\xi,u,\theta)\leq & \max_{a_{t}\in I_{b}(x_{t}\tilde{\theta}+c)}u^{\prime}\Pi_{a}(x\theta+ c)x\xi\nonumber \\
\leq & D_{b}^{\circ}(c,x,\xi,u,\tilde{\theta})+\max_{a\in\{0,1\}^{T}}\left|u^{\prime}\left(\Pi_{a}(x\theta+ c)-\Pi_{a}(x\tilde{\theta}+ c)\right)x\xi\right|\nonumber \\
\leq & D_{b}^{\circ}(c,x,\xi,u,\tilde{\theta})+\sqrt{TJ(T-1)}\left\Vert x\right\Vert ^{2}\left\Vert \theta-\tilde{\theta}\right\Vert \label{eq:D_beta}
\end{align}
where the last inequality follows from Lemma \ref{lem:Lip_pi}.\ref{enu:D=000020pi}.

Since $t\mapsto[t]_{+}$ is 1-Lipschitz, by Lemma \ref{lem:Lip_pi}.\ref{enu:diff}
and its proof for the support-function and probability-vector bounds,
with $M_{V}=1$ and $M(x,\xi)\leq\sqrt{T+1}\left\Vert x\right\Vert $,
\begin{align}
 & \lambda_{\eta}(c,x,\xi,u,\tilde{\theta})-\lambda_{\eta}(c,x,\xi,u,\theta)\nonumber \\
\leq & \frac{4M(x,\xi)}{\eta}\sup_{c}\left|s(u,x;\tilde{\theta})-u^{\prime}\pi(x\tilde{\theta}+ c)-s(u,x;\theta)+u^{\prime}\pi(x\theta+ c)\right|\nonumber \\
\leq & \frac{8M(x,\xi)}{\eta}\sqrt{TJ}\left\Vert x\right\Vert \left\Vert \tilde{\theta}-\theta\right\Vert \leq\frac{8}{\eta}\sqrt{T(T+1)J}\left\Vert x\right\Vert ^{2}\left\Vert \tilde{\theta}-\theta\right\Vert \label{eq:lambdadiff}
\end{align}
uniformly in $c$.  Combining (\ref{eq:D_beta}) and (\ref{eq:lambdadiff}), we have 
\begin{align*}
 & \overline{\psi}_{\beta}(x,\xi,u,\theta)-\overline{\psi}_{b}(x,\xi,u,\tilde{\theta})\\
\leq & \sup_{c\in\mathbb{R}}\left[D_{\beta}^{\circ}(c,x,\xi,u,\theta)-\lambda_{\eta}(c,x,\xi,u,\theta)-D_{b}^{\circ}(c,x,\xi,u,\tilde{\theta})+\lambda_{\eta}(c,x,\xi,u,\tilde{\theta})\right]\\
\leq & \left(\sqrt{T-1}+\frac{8}{\eta}\sqrt{T+1}\right)\sqrt{TJ}\left\Vert x\right\Vert ^{2}\left\Vert \theta-\tilde{\theta}\right\Vert .
\end{align*}
\end{proof}

\begin{lem}
\label{lem:LP=000020diff=000020bd}Under Assumption \ref{assu:fV=LP},
fix $u\in\mathcal{U}$ and $x_{i}$. Let $c_{i}\in\mathbb{R}$ maximize
$u^{\prime}\pi(x_{i}\theta+ c)$ over $c$, which exists because under Assumption \ref{assu:fV=LP} the map $c\mapsto u^{\prime}\pi(x_{i}\theta+c)$ is continuous and constant for $c\geq1-\min_{t}x_{it}\theta$ and for $c\leq-\max_{t}x_{it}\theta$. If $2\sqrt{2T}\left\Vert x_{i}\right\Vert \left\Vert \theta-\tilde{\theta}\right\Vert \le\eta/2$,
then
\[
\sqrt{n}\left[u^{\prime}\pi(x_{i}\theta+c_{i} )-u^{\prime}\pi(x_{i}\tilde{\theta}+c_{i} )\right]\leq\left\Vert \sqrt{n}(\theta-\tilde{\theta})\right\Vert \overline{\psi}_{0}(x_{i},\xi_{n},u,\bar{\theta})
\]
 for some $\bar{\theta}$ on the segment between $\tilde{\theta}$
and $\theta$, where $\xi_{n}=(\theta-\tilde{\theta})/\left\Vert \theta-\tilde{\theta}\right\Vert $
when the difference is nonzero and $\xi_{n}=\xi_{0}\in\Xi$ otherwise. 
\end{lem}
\begin{proof}
Let $h(\vartheta)=u^{\prime}\pi(x_{i}\vartheta+c_{i} )$,
since the map $\vartheta\mapsto h(\vartheta)$ is Lipschitz,   by
Lebourg's mean value theorem (\cite{Lebourg:75}), there are $\bar{\theta}$ on the segment
between $\tilde{\theta}$ and $\theta$, and $g\in\partial h(\bar{\theta})$
with $h(\theta)-h(\tilde{\theta})=g(\theta-\tilde{\theta})$. Since
\[
\partial h(\bar{\theta})\subseteq\left\{ u^{\prime}\Pi x_{i}:\Pi\in\partial\pi(x_{i}\bar{\theta}+c_{i} )\right\} ,
\]
we get 
\begin{align*}
\sqrt{n}\left[u^{\prime}\pi(x_{i}\theta+c_{i} )-u^{\prime}\pi(x_{i}\tilde{\theta}+c_{i} )\right] & \leq\sqrt{n}D^{\circ}(c_{i},x_{i},(\theta-\tilde{\theta}),u,\bar{\theta})\\
 & =\left\Vert \sqrt{n}(\theta-\tilde{\theta})\right\Vert D^{\circ}(c_{i},x_{i},\xi_{n},u,\bar{\theta}).
\end{align*}
It remains to show that $c_{i}$ carries no penalty in the $\bar{\theta}$
problem. For all $q$, $\tilde{q}\in\mathbb{R}^{T}$, changing $q$
into $\tilde{q}$ one coordinate at a time, the $t$th step changes
$\pi$ by a vector with entries $\pm\pi_{j,-t}(F_{V}(q_{t})-F_{V}(\tilde{q}_{t}))$,
whose norm is at most $\sqrt{2}|q_{t}-\tilde{q}_{t}|$ because $\sum_{j}\pi_{j,-t}^{2}\leq\sum_{j}\pi_{j,-t}\leq2$
and $F_{V}$ is 1-Lipschitz. Hence, for all $c$, using $\left\Vert u\right\Vert \leq1$,
\[
\left|u^{\prime}\pi(x_{i}\bar{\theta}+ c)-u^{\prime}\pi(x_{i}\theta+ c)\right|\leq\sqrt{2T}\left\Vert x_{i}\right\Vert \left\Vert \bar{\theta}-\theta\right\Vert \leq\sqrt{2T}\left\Vert x_{i}\right\Vert \left\Vert \tilde{\theta}-\theta\right\Vert \leq\eta/4,
\]
so 
\[
\sup_{c}u^{\prime}\pi(x_{i}\bar{\theta}+ c)\leq\sup_{c}u^{\prime}\pi(x_{i}\theta+ c)+\eta/4.
\]
In addition, 
\begin{align*}
u^{\prime}\pi(x_{i}\bar{\theta}+c_{i} ) & \geq u^{\prime}\pi(x_{i}\theta+c_{i} )-\eta/4\geq\sup_{c}u^{\prime}\pi(x_{i}\bar{\theta}+ c)-\eta/2.
\end{align*}
Therefore, the depth of $c_{i}$ in the $\bar{\theta}$ problem is
at most $\eta/2$ and $\lambda_{\eta}(c_{i},x_{i},\xi_{n},u,\bar{\theta})=0$,
giving $\overline{\psi}_{0}(x_{i},\xi_{n},u,\bar{\theta})\geq D^{\circ}(c_{i},x_{i},\xi_{n},u,\bar{\theta})$. 
\end{proof}
\end{document}